\documentclass[11pt]{article}
\usepackage[a4paper,margin=2.6cm]{geometry}
\usepackage{amsmath,amssymb,amsthm}
\usepackage{booktabs}
\usepackage{array}
\usepackage{graphicx}
\usepackage[T1]{fontenc}\usepackage{lmodern}\usepackage{microtype}
\usepackage[colorlinks=true,linkcolor=blue,citecolor=blue,urlcolor=blue]{hyperref}
\newtheorem{theorem}{Theorem}[section]
\newtheorem{lemma}[theorem]{Lemma}
\newtheorem{proposition}[theorem]{Proposition}
\newtheorem{corollary}[theorem]{Corollary}
\theoremstyle{definition}
\newtheorem{definition}[theorem]{Definition}
\newtheorem{fact}{Fact}
\newtheorem*{remarkU}{Remark}

\theoremstyle{remark}
\newtheorem{remark}[theorem]{Remark}
\newcommand{\R}{\mathbb{R}}
\newcommand{\dd}{\,\mathrm{d}}
\newcommand{\e}{\mathrm{e}}
\newcommand{\ii}{\mathrm{i}}
\newcommand{\sh}{\sinh}
\newcommand{\ch}{\cosh}
\newcommand{\et}{\hat e_\theta}

\newcommand{\norm}[1]{\left\|#1\right\|}
\newcommand{\ip}[2]{\langle #1,#2\rangle}
\newcommand{\cc}{^{*}}
\newcommand{\GD}{G^{\mathrm D}}
\newcommand{\dlmf}[2]{\href{https://dlmf.nist.gov/#1}{#2}}
\hypersetup{pdftitle={The fundamental solution of Laplace's equation in confocal paraboloidal coordinates},pdfauthor={L. D. Musa}}
\title{The fundamental solution of Laplace's equation\\ in confocal paraboloidal coordinates}
\author{L.~D.~Musa\\[0.3em]{\normalsize ORCID \href{https://orcid.org/0009-0000-1545-8573}{0009-0000-1545-8573}}\\[0.2em]{\normalsize DOI \href{https://doi.org/10.5281/zenodo.25213201}{10.5281/zenodo.25213201}}}
\date{Preprint, 14 December 2026}
\begin{document}
\maketitle
\begin{abstract}
We prove an expansion of the fundamental solution $1/|\mathbf r-\mathbf r'|$ of Laplace's equation in confocal paraboloidal coordinates with unequal parameters $b>c$. The expansion (Theorem~\ref{thm:main}, displayed in full in the introduction) is an integral over a continuous wavenumber and a sum over the periodic Mathieu functions of all four symmetry classes. Every function in it is a standard, uniquely defined Mathieu function of the DLMF evaluated at Arscott's paraboloidal angles: a periodic Mathieu function of one angle, a radial Mathieu function of the first kind of the second, and a product of the modified Mathieu functions $\mathrm{Ie}_n$ and $\mathrm{Ke}_n$ (or $\mathrm{Io}_n$ and $\mathrm{Ko}_n$) of the third, which play the role of $I_m$ and $K_m$ in the cylindrical expansion. The result holds for every pair of points on different paraboloids $\mu=\mathrm{const}$ of the downward family, and the integral and sum converge absolutely, with an explicit bound. The case of two points on the same paraboloid is not covered and is left open. The proof rests on a single smooth map from $\R\times\R^2$ onto space that folds two sheets onto the degenerate plate of the coordinate system, so that the plate is not a boundary; completeness of the Mathieu functions comes from four regular Sturm--Liouville problems. As a consequence we obtain the Dirichlet Green's function and the Poisson kernel of the region outside a grounded conducting paraboloid, for continuous boundary data tending to zero at infinity and with no symmetry assumption, and we show that the surface charge induced on the paraboloid by a unit point charge produces outside the conductor the potential that the conductor adds to that of the point charge. Combining the kernel with the classical uniqueness theorem, we also show that the total induced charge is $-1$, as classical potential theory predicts. These grounded-paraboloid results use the classical uniqueness and existence theorems for the Dirichlet problem outside the paraboloid; the author's earlier paper on these coordinates proves uniqueness for this region and states existence, which is the classical Perron--Wiener--Brelot solution. Numerical checks, with the scripts that produce them, are reported.
\end{abstract}

\tableofcontents
\section{Introduction}\label{sec:intro}

\paragraph{The question.} The function $1/|\mathbf r-\mathbf r'|$ is the potential at $\mathbf r$ of a unit point charge at $\mathbf r'$ (in Gaussian units). It is the \emph{fundamental solution} of Laplace's equation: up to the factor $-4\pi$, its Laplacian in $\mathbf r$ is a point source at $\mathbf r'$. In each coordinate system in which Laplace's equation separates, one may ask for an expansion of this function in the separated solutions of that system. Such expansions are the working tool for boundary-value problems whose boundaries are coordinate surfaces: once $1/|\mathbf r-\mathbf r'|$ is written in separated form, the Green's function of a grounded coordinate surface follows by adjusting one radial factor. Cohl and Volkmer list the systems for which, to their knowledge, such expansions were known in 2013 (spherical, circular, parabolic and elliptic cylinder, oblate and prolate spheroidal, parabolic, bispherical, toroidal and confocal ellipsoidal coordinates; the parabolic and elliptic cylinder cases are their own earlier work~\cite{CV2012}), and they name ``paraboloidal'' coordinates among the systems for which it was not known~\cite[pp.~2--3]{CV2014}. Expansions of this kind continue to be derived for further systems, for example in flat-ring cyclide coordinates~\cite{BCV2022}.

In this paper we give that expansion for confocal paraboloidal coordinates with unequal parameters $b>c$, prove it, and use it to obtain the Green's function of a grounded paraboloid.

\paragraph{The main result.} Write $d=b-c>0$, and label a point by Arscott's angles~\cite{Arscott1963} (the coordinates are described in the next paragraph and in Section~\ref{sec:coords}) $\alpha\ge0$, $\gamma\ge0$ and $\eta=\tfrac12\pi-\beta\in[0,2\pi)$, so that
\[
\mathbf r=\bigl(2d\sh\alpha\ch\gamma\cos\eta,\ \ 2d\ch\alpha\sh\gamma\sin\eta,\ \ b+d(\sh^2\alpha-\sh^2\gamma-\cos^2\eta)\bigr).
\]
Each point lies on exactly one paraboloid $\mu=b+d\sh^2\alpha$ of the downward family. The paraboloid with $\alpha=0$ is degenerate: it is a flat region of the plane $x=0$, which we call the \emph{plate}, bounded by one of the two focal parabolas. Our main result, Theorem~\ref{thm:main} in Section~\ref{sec:theorem}, says that for two points on different paraboloids, $\alpha\neq\alpha'$,
\begin{equation}\label{eq:intro-main}
\begin{aligned}
&\frac1{|\mathbf r-\mathbf r'|}=\frac8d\int_0^\infty h\dd h\sum_{m=0}^\infty\Bigl\{\\
&\quad\mathrm{ce}_{2m}(\eta,h^2)\,\mathrm{ce}_{2m}(\eta',h^2)\,\mathrm{Mc}^{(1)}_{2m}(\gamma,h)\,\mathrm{Mc}^{(1)}_{2m}(\gamma',h)\,\mathrm{Ie}_{2m}(\alpha_<,h)\,\mathrm{Ke}_{2m}(\alpha_>,h)\\
&\quad+\mathrm{ce}_{2m+1}(\eta,h^2)\,\mathrm{ce}_{2m+1}(\eta',h^2)\,\mathrm{Mc}^{(1)}_{2m+1}(\gamma,h)\,\mathrm{Mc}^{(1)}_{2m+1}(\gamma',h)\,\mathrm{Io}_{2m+1}(\alpha_<,h)\,\mathrm{Ko}_{2m+1}(\alpha_>,h)\\
&\quad+\mathrm{se}_{2m+1}(\eta,h^2)\,\mathrm{se}_{2m+1}(\eta',h^2)\,\mathrm{Ms}^{(1)}_{2m+1}(\gamma,h)\,\mathrm{Ms}^{(1)}_{2m+1}(\gamma',h)\,\mathrm{Ie}_{2m+1}(\alpha_<,h)\,\mathrm{Ke}_{2m+1}(\alpha_>,h)\\
&\quad+\mathrm{se}_{2m+2}(\eta,h^2)\,\mathrm{se}_{2m+2}(\eta',h^2)\,\mathrm{Ms}^{(1)}_{2m+2}(\gamma,h)\,\mathrm{Ms}^{(1)}_{2m+2}(\gamma',h)\,\mathrm{Io}_{2m+2}(\alpha_<,h)\,\mathrm{Ko}_{2m+2}(\alpha_>,h)\Bigr\},
\end{aligned}
\end{equation}
with $\alpha_<=\min(\alpha,\alpha')$ and $\alpha_>=\max(\alpha,\alpha')$. Note that the periodic functions $\mathrm{ce}_n$, $\mathrm{se}_n$ take the Mathieu parameter $q=h^2$ as their second argument, while the other functions take $h$ itself, as in the DLMF's notation for them. Every function here is a standard Mathieu function as defined in the DLMF~\cite{DLMF}, evaluated at the coordinates of the two points: the periodic Mathieu functions $\mathrm{ce}_n$, $\mathrm{se}_n$ of the angle $\eta$ (DLMF \dlmf{28.2.vi}{\S28.2(vi)}), the radial Mathieu functions of the first kind $\mathrm{Mc}^{(1)}_n$, $\mathrm{Ms}^{(1)}_n$ of $\gamma$ (DLMF \dlmf{28.20.iv}{\S28.20(iv)}), and the modified Mathieu functions $\mathrm{Ie}_n$, $\mathrm{Io}_n$, $\mathrm{Ke}_n$, $\mathrm{Ko}_n$ of $\alpha$ (DLMF \dlmf{28.20.v}{\S28.20(v)}). All of them are uniquely defined there, so the formula involves no choice of sign or normalisation. The four lines correspond to the four symmetry classes of periodic Mathieu functions. The integral and the sum converge absolutely, with an explicit bound. The formula is the analogue, for paraboloids, of the familiar expansion of $1/|\mathbf r-\mathbf r'|$ in cylindrical coordinates as an integral over a wavenumber and a sum of products of trigonometric and modified Bessel functions $I_m(k\rho_<)K_m(k\rho_>)$. The functions $\mathrm{Ie}_n$ (even in $\alpha$) go with the two classes that are even under $\eta\mapsto\pi-\eta$, and $\mathrm{Io}_n$ (odd in $\alpha$) with the two odd classes; because the parities match, each term continues smoothly across the plate. The functions $\mathrm{Ke}_n$ and $\mathrm{Ko}_n$ decay away from the plate.

\paragraph{The coordinates.} Confocal paraboloidal coordinates $(\mu,\lambda,\nu)$ are one of the eleven coordinate systems in which the three-dimensional Helmholtz equation, and with it Laplace's equation, separates in simple product form~\cite{Eisenhart1934,MS}. Their coordinate surfaces are two families of elliptic paraboloids, one opening downward and one opening upward, and one family of hyperbolic paraboloids (Figure~\ref{fig:families}). The coordinates, their metric tensor and the separation of Laplace's equation into three Mathieu-type equations are classical: see Moon and Spencer~\cite{MS}, Morse and Feshbach~\cite{MF}, Arscott~\cite{Arscott1963}, and the symmetry-operator treatment of Boyer, Kalnins and Miller~\cite{BKM} and Miller~\cite{Miller1977}. An expository account, with the separation written out in full and a grounded-paraboloid boundary-value problem solved for data with two mirror symmetries, is the author's earlier paper~\cite{Musa2026}, which we cite as~v10 below. When $b=c$ the system becomes the rotationally symmetric parabolic system, and the expansion of $1/|\mathbf r-\mathbf r'|$ in it is printed in Morse and Feshbach~\cite[Part~II, p.~1298, eq.~(10.3.68)]{MF2}. Nothing in the present paper is new about the coordinates or the separation.

\paragraph{How the proof works.} The main technical point is a single smooth map $\Phi_d$ from $\R\times\R^2$ onto space (Section~\ref{sec:coords}). It sends the half-space $\alpha>0$ one-to-one onto space minus the plate, and it folds the plane $\alpha=0$ twice onto the plate. In the variables $(\alpha,X,Y)$ the Laplacian becomes, up to a positive factor, the operator $\partial_\alpha^2+\ch2\alpha\,P+Q$, in which $P$ and $Q$ act on $(X,Y)$ only and do not depend on $\alpha$. So the plate is not a boundary in these variables, and the point source at $\mathbf r'$ becomes a pair of point sources at the two preimages of $\mathbf r'$. A Fourier transform in $(X,Y)$, followed by an expansion in Mathieu functions on the circle of directions, turns the problem into a family of one-dimensional problems on the whole line in $\alpha$, which we solve exactly. In these intermediate steps the expansion takes the form $\frac1{2\pi d}\int_0^\infty k\dd k\sum_n\Psi_n\Psi_n'{}\cc g_n$, with transverse factors $\Psi_n$ (superpositions of plane waves in the $(X,Y)$ plane) and radial Green's functions $g_n$; Proposition~\ref{prop:explicit} identifies these with the standard functions in~\eqref{eq:intro-main}. The symmetry of the fold then turns each whole-line problem into a half-line problem, with a Neumann or a Dirichlet condition at $\alpha=0$ according to the class of the Mathieu function.

\paragraph{The grounded paraboloid.} As a consequence we construct the Dirichlet Green's function $\GD$ of the region outside a grounded paraboloid $\alpha=\alpha_0>0$ (Section~\ref{sec:grounded}). We show that its normal derivative on the paraboloid gives a Poisson kernel that solves the Dirichlet problem for all continuous boundary data tending to zero at infinity, with no symmetry assumption, and we show that the total charge induced on the grounded paraboloid by a unit point charge is $-1$. That value is what classical potential theory predicts: the total induced charge is minus the harmonic measure of the paraboloid seen from the charge, and this is $1$ because the solid paraboloid is not thin at infinity (Wiener's criterion; v10, Lemma~E.6). Our proof combines the explicit Poisson kernel with the classical uniqueness theorem for this region, and the value $1$ comes from that theorem, that is, from the same thickness at infinity. So the proof is not an independent check of the kernel; the check of the kernel's normalisation is that it reproduces the boundary data (Lemma~\ref{lem:C10}). We also show that the induced charge, as a surface charge on the paraboloid, produces outside the conductor the potential $-H$ that the conductor adds to that of the point charge, and cancels the potential of the point charge inside the conductor (Corollary~\ref{cor:single-layer}). This extends the grounded-paraboloid result of v10~\cite[App.~E, Prop.~E.3]{Musa2026}, which covered data even in both auxiliary variables and used only one of the four Mathieu classes.

\paragraph{What is new, and what is not.} To our knowledge the following results are new: the expansion of $1/|\mathbf r-\mathbf r'|$ for $b\neq c$ with all four Mathieu classes (Theorem~\ref{thm:main}), and, for the grounded paraboloid, the explicit Dirichlet Green's function and Poisson kernel (Section~\ref{sec:grounded}). The value $-1$ of the total induced charge (Theorem~\ref{thm:charge}) is not new; it follows from classical potential theory, and we include a proof from the explicit kernel for completeness. The tools used in the proof are the following. The map $\Phi_d$ agrees, for $\alpha\ge0$, with Arscott's parametrisation written in the auxiliary variables of v10; what we add is its extension to $\alpha<0$ and the fold lemma (Lemma~\ref{lem:fold}), so we call it the whole-line extension of Arscott's chart. Writing the Laplacian on this chart as $\partial_\alpha^2+\ch2\alpha\,P+Q$, with $\alpha$-independent $P$ and $Q$, is a reformulation of the classical separation of Laplace's equation in these coordinates; the operators $P$ and $Q$ themselves are, up to scale, the commuting symmetry operators of Boyer, Kalnins and Miller~\cite{BKM} (see Remark~\ref{rem:bkm}). The reflection argument that removes the plate as a boundary is part of the proof of Theorem~\ref{thm:main}. Close prior work is the following. Arscott~\cite{Arscott1963} solved a bounded boundary-value problem in these coordinates as a formal double series with discrete parameters. Darai~\cite{Darai1985} and Darai and Arscott~\cite{Darai1990} wrote the solution of a punch problem in elasticity as an integral over a continuous parameter and a sum over Mathieu functions, using the same auxiliary plane on the plate, for the even class only and as a formal solution whose validity is outlined. Boyer, Kalnins and Miller~\cite{BKM} and Miller~\cite{Miller1977} give the separated product solutions and the commuting pair of symmetry operators of the system. We have read the full text of Arscott~\cite{Arscott1963} and of Darai and Arscott~\cite{Darai1990}, and the text of Darai~\cite{Darai1985} and of Boyer, Kalnins and Miller~\cite{BKM}; of Miller~\cite{Miller1977} we have read the front matter, the table of contents and the whole of Chapter~3 (pp.~160--222, with the first page of Chapter~4, p.~223). For the paraboloidal system, Chapter~3 gives the coordinates and the commuting pair of operators (Table~14, p.~164), the separated equations and product solutions for the Helmholtz equation in terms of Whittaker--Hill functions (p.~167), the corresponding eigenfunctions in a Hilbert-space model on the sphere (pp.~181--182), and the product solutions for Laplace's equation in terms of Mathieu functions (p.~208). Chapter~3 contains no expansion of $1/|\mathbf r-\mathbf r'|$ and no Green's function for Laplace's equation in any coordinate system. It does contain one statement about the regular spherical wave: on p.~193 it observes that $4\pi\sin(\omega R)/(\omega R)$, with $R=|\mathbf x-\mathbf x'|$, is a bilinear generating function for each of the eleven bases of solutions of the Helmholtz equation $(\Delta_3+\omega^2)\Psi=0$. This function is $4\pi/\omega$ times the imaginary part of $e^{i\omega R}/R$, an outgoing fundamental solution of that equation; it is regular at $R=0$, it tends to $4\pi$ as $\omega\to0$, and its coefficients are not written out for any coordinate system. Levinson, Bogert and Redheffer~\cite{LBR1949} treat the classification of coordinate systems in which Laplace's equation separates; a detailed comparison with their paper is left for later work. The plane-wave identity behind our transverse factors is McLachlan's~\cite[\S\S10.50--10.52]{McLachlan1947}. Writing the theorem in standard functions uses only formulas of the DLMF's chapter on Mathieu functions~\cite[Ch.~28]{DLMF}: the plane-wave integrals (\dlmf{28.28.E2}{28.28.2})--(\dlmf{28.28.E3}{28.28.3}), the relations between the characteristic values at $q$ and $-q$ (\dlmf{28.2.E26}{28.2.26})--(\dlmf{28.2.E28}{28.2.28}), and the definitions and Wronskians of the modified Mathieu functions in \S\dlmf{28.20}{28.20}.

\paragraph{What is open.} The case of two points on the same paraboloid, $\alpha=\alpha'$, is not proved here. In that case our bounds give no decay in $k$ and the integral is expected to converge only conditionally; we discuss it in Section~\ref{sec:open}. Nor do we prove that the expansion tends to the Morse--Feshbach formula as $d\to0$; we report only a numerical comparison (Remark~\ref{rem:dlimit}).

\paragraph{How to read this paper.} Sections~\ref{sec:coords} and~\ref{sec:separation} set up the coordinates, the map $\Phi_d$ and the separated functions, with every term explained. Section~\ref{sec:theorem} states the theorem, shows that it is the same statement as the form used in the proof (Proposition~\ref{prop:explicit}), and outlines the proof in plain words. Section~\ref{sec:proofs} gives the proof in full; a reader who only wants to use the formula may skip it. Section~\ref{sec:constants} gives a second product form of the transverse factors, with the modified Mathieu functions $\mathrm{Ce}_n$, $\mathrm{Se}_n$ and explicit constants. Section~\ref{sec:grounded} treats the grounded paraboloid, Section~\ref{sec:numerics} the numerical checks, and Section~\ref{sec:open} the open questions. Appendix~\ref{app:facts} lists the textbook facts used, with references checked against the editions named.

\section{Coordinates and the whole-line chart}\label{sec:coords}

\subsection{Confocal paraboloidal coordinates}
Fix parameters $b>c$ and put $d=b-c>0$. Following Moon and Spencer~\cite[Table~1.11]{MS} and v10~\cite[Sec.~2]{Musa2026}, the confocal paraboloidal coordinates $(\mu,\lambda,\nu)$ of a point $\mathbf r=(x,y,z)$ are the three roots $\sigma$ of
\begin{equation}\label{eq:cubic}
\frac{x^2}{b-\sigma}+\frac{y^2}{c-\sigma}=4(z-\sigma),
\end{equation}
one in each of the intervals $\mu\in(b,\infty)$, $\lambda\in(c,b)$, $\nu\in(-\infty,c)$. Conversely
\[
x^2=\frac{4(\mu-b)(b-\lambda)(b-\nu)}{d},\qquad y^2=\frac{4(\mu-c)(\lambda-c)(c-\nu)}{d},\qquad z=\mu+\lambda+\nu-b-c .
\]
Holding $\mu$ fixed gives a downward-opening elliptic paraboloid, holding $\nu$ fixed an upward-opening one, and holding $\lambda$ fixed a hyperbolic paraboloid (a saddle). Moon and Spencer restrict $\nu$ to $(0,c)$; the formulas hold for all $\nu<c$, and with that range the coordinates cover all of space, which we call $\Omega=\R^3$ (v10, footnote to Table~1.11). In every plane $y=0$ section all the coordinate curves are parabolas with the same focus $(0,0,b)$, and in every plane $x=0$ section they share the focus $(0,0,c)$; this is the meaning of \emph{confocal}.

\begin{figure}[t]\centering
\includegraphics[width=\textwidth]{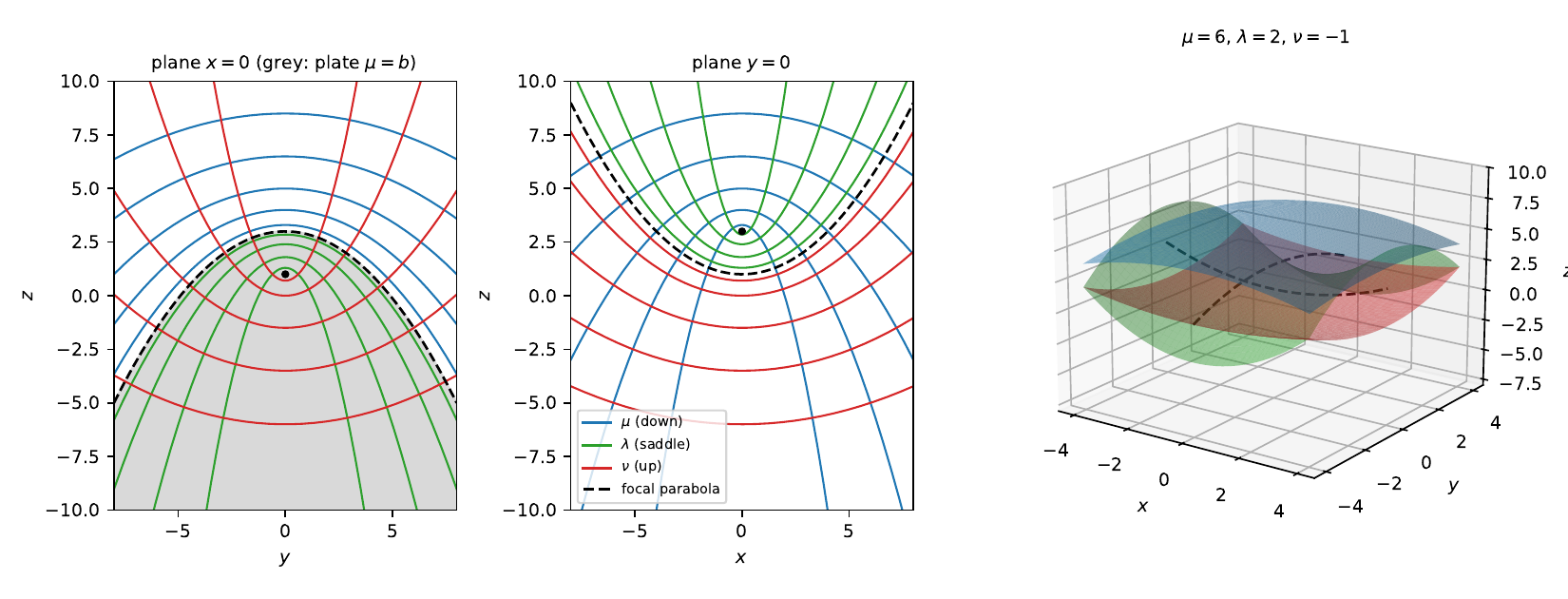}
\caption{The three families of coordinate surfaces for $b=3$, $c=1$. Left and middle: sections by the planes $x=0$ and $y=0$, with the downward paraboloids ($\mu$, blue), the upward paraboloids ($\nu$, red) and the saddles ($\lambda$, green). The dashed black curves are the two focal parabolas; the grey shaded region on the left, below the focal parabola, is the plate $\mu=b$, the flat limit of the downward family. The two black dots are the common foci of the coordinate curves in each section: $(0,0,c)$ in the plane $x=0$ and $(0,0,b)$ in the plane $y=0$. Right: one surface of each family, cut off at a finite size. All curves are computed from the formulas of Section~\ref{sec:coords}.}\label{fig:families}
\end{figure}

Two curves play a special role. As $\mu$ decreases to $b$, the paraboloid $\mu=\mathrm{const}$ flattens onto the region
\begin{equation}\label{eq:plate}
\mathcal P_d=\{x=0,\ z\le b-y^2/(4d)\}
\end{equation}
of the plane $x=0$, which we call the \emph{plate}. Its edge, the parabola $x=0$, $z=b-y^2/(4d)$, is one of the two \emph{focal parabolas} of the system; the other is $y=0$, $x^2=4d(z-c)$, the edge of the region $\{y=0,\ x^2\le4d(z-c)\}$ of the plane $y=0$ onto which the $\nu$-family flattens as $\nu\to c$ (v10, Sec.~2). On the plate the coordinate $\mu$ takes its smallest value $b$, and the coordinates are not regular there: the plate is a two-sided surface across which $x$ changes sign while $\mu$ does not. Figure~\ref{fig:families} shows the three families and the two focal parabolas.

\paragraph{Arscott's angles and the auxiliary plane.} Arscott~\cite{Arscott1963} introduced angles $\alpha\ge0$, $\beta$, $\gamma$ by
\[
\mu=b+d\sh^2\alpha,\qquad \lambda=c+d\cos^2\beta,\qquad \nu=c-d\sh^2\gamma .
\]
Only $\beta$ is an angle in the usual sense; $\alpha$ and $\gamma$ run from $0$ to $\infty$, like the radial variable of elliptic coordinates, and the name ``angle'' is kept only by custom. We combine $\beta$ and $\gamma$ into a point of an \emph{auxiliary plane},
\begin{equation}\label{eq:aux}
X=\ch\gamma\,\sin\beta,\qquad Y=\sh\gamma\,\cos\beta,\qquad \xi=(X,Y)=\rho(\cos\varphi,\sin\varphi).
\end{equation}
With $\eta=\pi/2-\beta$ this reads $X+\ii Y=\ch(\gamma+\ii\eta)$, so $(\gamma,\eta)$ are ordinary elliptic coordinates in the $(X,Y)$ plane, with foci at $(\pm1,0)$. On a fixed paraboloid $\mu=\mu_0$ the variables $(X,Y)$ are exactly the auxiliary variables of v10~\cite[eq.~(41)]{Musa2026}, rescaled Cartesian coordinates $x/(2\sqrt{d(\mu_0-b)})$ and $y/(2\sqrt{d(\mu_0-c)})$ (Lemma~\ref{lem:C0}(b) below).

\paragraph{The metric tensor.} The metric tensor in $(\alpha,\beta,\gamma)$ is diagonal,
\[
\mathrm{diag}\bigl(d^2BC,\ d^2CA,\ d^2AB\bigr),\]
where
\[A=\cos2\beta+\ch2\gamma,\ B=\ch2\alpha+\ch2\gamma,\ C=\ch2\alpha-\cos2\beta .
\]
This is classical (it is the metric tensor of~\cite{MS,Arscott1963} written in Arscott's angles); we recheck it symbolically (Section~\ref{sec:numerics}). Its diagonal entries are the squares of the \emph{scale factors} $h_\alpha,h_\beta,h_\gamma$, the factors that turn a small change of a coordinate into a physical length.

\subsection{One map for all of space}
The Cartesian formulas above determine $x$ and $y$ only up to sign, so each choice of signs gives a separate chart, and the plate is a boundary of each. We avoid this by writing the position directly in terms of $(\alpha,X,Y)$, with $\alpha$ allowed to be negative.

\begin{definition}[the map $\Phi_d$]\label{def:Phi}
For $\zeta=(\alpha,\xi)=(\alpha,X,Y)\in\R\times\R^2$ let
\[
\Phi_d(\alpha,X,Y)=\bigl(2d\sh\alpha\,X,\ 2d\ch\alpha\,Y,\ b+d\sh^2\alpha-d(X^2+Y^2)\bigr).
\]
Then $\Phi_d=d\,\tilde\Phi+(0,0,b)$, with the parameter-free map
\[
\tilde\Phi(\alpha,X,Y)=\bigl(2\sh\alpha\,X,\ 2\ch\alpha\,Y,\ \sh^2\alpha-X^2-Y^2\bigr).
\]
We also use the reflections $\iota(\alpha,X,Y)=(-\alpha,-X,Y)$ and $\iota_2(X,Y)=(-X,Y)$, and the line $E=\{\alpha=0,\ X=0\}$ in $(\alpha,X,Y)$-space.
\end{definition}
For $\alpha\ge0$, substituting~\eqref{eq:aux} shows that $\Phi_d(\alpha,X,Y)$ is the point with confocal paraboloidal coordinates $(\mu,\lambda,\nu)$ given by Arscott's formulas, with the signs of $x$ and $y$ carried by $\sin\beta$ and $\cos\beta$ (this was checked symbolically; Section~\ref{sec:numerics}). The map is smooth, and $\Phi_d\circ\iota=\Phi_d$: changing the sign of both $\alpha$ and $X$ does not move the point. The image of $E$ is the focal parabola that bounds the plate.

The next lemma says precisely how $\Phi_d$ covers space. It is a statement about a specific smooth map, not a coordinate identity, so we prove it. Because $\Phi_d$ is $\tilde\Phi$ scaled by $d$ and shifted along $z$, it suffices to treat $\tilde\Phi$, whose plate is $\mathcal P=\{x=0,\ z\le-y^2/4\}$ (the case $d=1$, $b=0$ of~\eqref{eq:plate}).

\begin{lemma}[the map is a two-sheeted fold]\label{lem:fold}
\begin{enumerate}
\item[(a)] $\tilde\Phi$ maps the half-space $(0,\infty)\times\R^2$ one-to-one onto $\R^3\setminus\mathcal P$.
\item[(b)] $\tilde\Phi(\{0\}\times\R^2)=\mathcal P$. A plate point $(0,y,z)$ with $z<-y^2/4$ has exactly the two preimages $(0,\pm X,y/2)$ in the plane $\alpha=0$, where $X=\sqrt{-z-y^2/4}>0$; a point of the focal parabola has the single preimage $(0,0,y/2)\in E$; and $\tilde\Phi(E)$ is the focal parabola.
\item[(c)] Consequently every point not on the focal parabola has exactly two preimages in $\R\times\R^2$, of the form $\zeta$ and $\iota\zeta$, with $\zeta=(\alpha,\xi)$, $\alpha\ge0$, and $\zeta\ne\iota\zeta$.
\end{enumerate}
\end{lemma}
\begin{proof}
For $\mathbf r=(x,y,z)$ let $F(s)=x^2/s+y^2/(s+1)-4(s-z)$ for $s>0$. (This is~\eqref{eq:cubic} for $d=1$, $b=0$, $c=-1$, rearranged.)
\emph{Step 1: points with $\alpha>0$ give roots.} If $\mathbf r=\tilde\Phi(\alpha,X,Y)$ with $\alpha>0$ and $\mu:=\sh^2\alpha$, then $x^2/\mu=4X^2$, $y^2/(\mu+1)=4Y^2$ (as $\ch^2\alpha=\mu+1$) and $4(\mu-z)=4(X^2+Y^2)$, so $F(\mu)=0$.
\emph{Step 2: at most one root, and none on the plate.} $F'(s)=-x^2/s^2-y^2/(s+1)^2-4<0$, so $F$ is strictly decreasing, and $F(s)\to-\infty$ as $s\to\infty$. If $x\ne0$, $F(0+)=+\infty$. If $x=0$, $F(0+)=y^2+4z$, which is positive exactly when $z>-y^2/4$. So for $\mathbf r\notin\mathcal P$ there is exactly one root $\mu(\mathbf r)>0$, and for $\mathbf r\in\mathcal P$ there is none ($F<F(0+)\le0$).
\emph{Step 3: (a).} By Steps 1--2, no point with $\alpha>0$ is mapped into $\mathcal P$. Injectivity: if $\tilde\Phi(\alpha,X,Y)=\mathbf r$ with $\alpha>0$, then $\sh^2\alpha=\mu(\mathbf r)$ determines $\alpha$, and then $X=x/(2\sh\alpha)$, $Y=y/(2\ch\alpha)$. Surjectivity: for $\mathbf r\notin\mathcal P$ put $\alpha=\operatorname{arsinh}\sqrt{\mu(\mathbf r)}>0$, $X=x/(2\sh\alpha)$, $Y=y/(2\ch\alpha)$. The first two components of $\tilde\Phi(\alpha,X,Y)$ are $x,y$, and $X^2+Y^2=x^2/(4\mu)+y^2/(4(\mu+1))=\mu-z$ by $F(\mu)=0$, so the third is $\sh^2\alpha-X^2-Y^2=z$.
\emph{Step 4: (b).} $\tilde\Phi(0,X,Y)=(0,2Y,-X^2-Y^2)$, so $x=0$ and $z+y^2/4=-X^2\le0$; solving for $(X,Y)$ gives the stated preimages, and every point of $\mathcal P$ is attained.
\emph{Step 5: (c).} Since $\tilde\Phi\circ\iota=\tilde\Phi$, the preimages with $\alpha<0$ are the $\iota$-images of those with $\alpha>0$. So a point off $\mathcal P$ has exactly the preimages $\zeta$ (with $\alpha>0$, from (a)) and $\iota\zeta$; a plate point off the focal parabola has exactly $(0,\pm X,Y)$, which are exchanged by $\iota$ and distinct since $X\ne0$.
\end{proof}

\begin{figure}[t]\centering
\includegraphics[width=\textwidth]{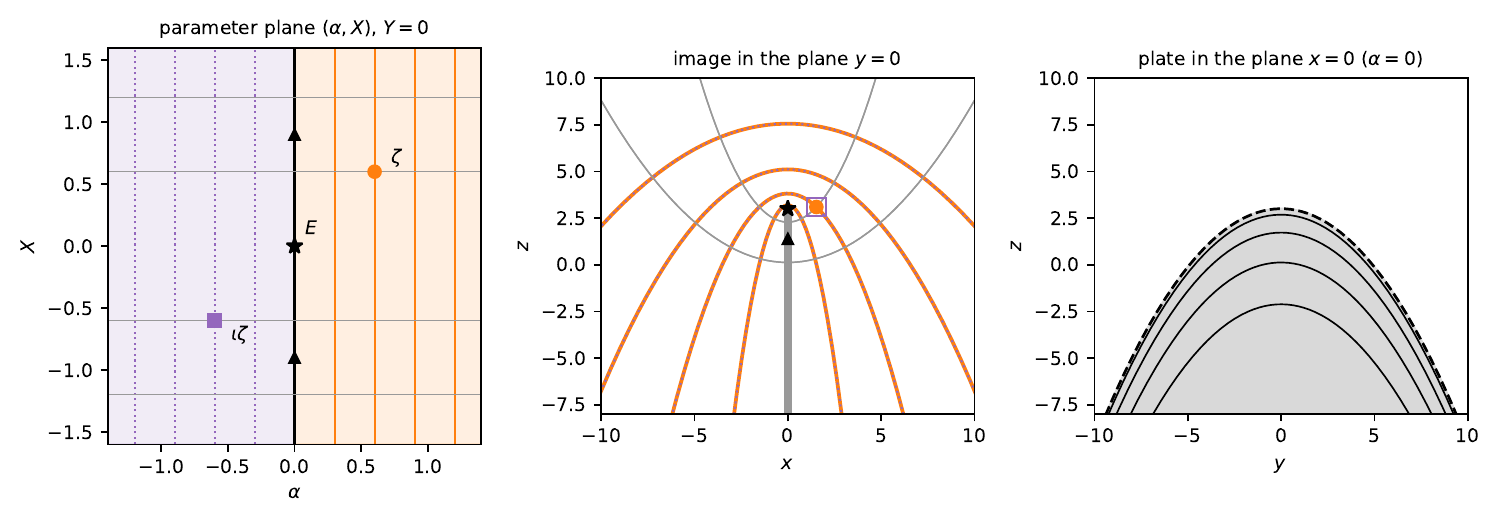}
\caption{How the whole-line map $\Phi_d$ covers space ($b=3$, $c=1$). Left: part of the parameter plane $Y=0$, with the sheet $\alpha>0$ (orange) and the sheet $\alpha<0$ (purple). The reflection $\iota$ sends a point $\zeta$ to $\iota\zeta$. Middle: the images in the plane $y=0$. Each line $\alpha=\pm a$ goes to the same parabola, a section of the paraboloid $\mu=b+d\sh^2a$ (the dotted purple lines lie under the orange ones), and $\zeta$ and $\iota\zeta$ go to the same point (dot in square). The line $\alpha=0$ goes to the grey half-line $x=0$, $z\le b$, which is the section of the plate; the two triangles $(0,\pm0.9,0)$ go to one point, and the star, a point of $E$, goes to the vertex of the focal parabola. Grey curves are images of the lines $X=\mathrm{const}$. Right: the plate (grey) in the plane $x=0$, swept by the images of the lines $\alpha=0$, $X=\mathrm{const}$, for $X=0.4,\dots,1.6$; the dashed edge is the focal parabola, the image of $E$. All curves are computed from Definition~\ref{def:Phi}.}\label{fig:fold}
\end{figure}

So $\Phi_d$ restricted to the open half-space $\alpha>0$ is a \emph{chart} in the strict sense, a one-to-one labelling of the open set $\Omega\setminus\mathcal P_d$ (Lemma~\ref{lem:C0}(a) below shows that its inverse is smooth). On all of $\R\times\R^2$ the map is not one-to-one: it is a two-to-one \emph{fold}, and we call it the \emph{whole-line map}. Figure~\ref{fig:fold} shows how the two sheets $\alpha>0$ and $\alpha<0$ cover space and how they meet on the plate.

\paragraph{The Laplacian in the whole-line variables.} On functions of $(X,Y)$ define
\[
\Delta=\partial_X^2+\partial_Y^2,\qquad L_z=X\partial_Y-Y\partial_X,\qquad P=\tfrac12\Delta,\qquad Q=L_z^2+\tfrac12(\partial_X^2-\partial_Y^2),
\]
and on functions of $(\alpha,X,Y)$
\[
L=\partial_\alpha^2+\ch2\alpha\,P+Q .
\]
Here $L_z$ is the derivative along circles about the origin of the auxiliary plane. The operators $P$ and $Q$ do not involve $\alpha$. The following identities between explicit expressions were verified by exact symbolic computation (Section~\ref{sec:numerics}).
\begin{description}
\item[(S1)] $d^2BC\,\nabla^2=L$ when written in $(\alpha,\beta,\gamma)$ and $(X,Y)$ of~\eqref{eq:aux}: up to the positive factor $d^2BC$, the Laplacian is $L$.
\item[(S2)] For every smooth $f$ on $\R^3$: $L(f\circ\tilde\Phi)=W\cdot(\nabla^2f)\circ\tilde\Phi$, with
\[
W=4\bigl(\ch^2\!\alpha\,X^2+\sh^2\!\alpha\,Y^2+\sh^2\!\alpha\ch^2\!\alpha\bigr);
\]
moreover $\det D\tilde\Phi=2W$ and $\tilde\Phi\circ\iota=\tilde\Phi$. For $\Phi_d$: $L(f\circ\Phi_d)=d^2W\,(\nabla^2f)\circ\Phi_d$ and $\det D\Phi_d=2d^3W$.
\item[(S3)] For a plane wave $e=\exp[\ii k(X\cos\theta+Y\sin\theta)]$ of wavenumber $k$ and direction $\theta$: $Pe=-\tfrac{k^2}{2}e$ and $Qe=(\partial_\theta^2-\tfrac{k^2}{2}\cos2\theta)e$.
\end{description}
$W$ is a sum of three non-negative terms; the last vanishes only for $\alpha=0$, and then $W=4X^2$. So $W$ vanishes exactly on $E$, and $D\tilde\Phi$ is invertible off $E$. Identity (S2) is the key to the whole paper: a function is harmonic in space exactly when, written in $(\alpha,X,Y)$, it is annihilated by $L$, and this holds on both sheets and across the plate. The operator $L$ is formally self-adjoint for the volume element $\dd\alpha\dd X\dd Y$: $\partial_\alpha^2$, $\ch2\alpha\,\Delta$ and $\partial_X^2-\partial_Y^2$ obviously are, and $L_z$ is a divergence-free vector field, so $\int(L_za)b=-\int a\,L_zb$.

\begin{remark}[relation to the symmetry operators of Boyer, Kalnins and Miller]\label{rem:bkm}
Boyer, Kalnins and Miller~\cite[Table~1, no.~9]{BKM} list, for this system, a pair of second-order operators $S_1,S_2$ that commute with the Laplacian, and Miller~\cite[Table~14, no.~9, p.~164]{Miller1977} prints the same pair. Their conventions~\cite[eq.~(1.2)]{BKM} are $P_j=\partial_j$, $J_1=x_3\partial_2-x_2\partial_3$, $J_2=x_1\partial_3-x_3\partial_1$, $J_3=x_2\partial_1-x_1\partial_2$, with $(x_1,x_2,x_3)=(x,y,z)$ and $\{A,B\}=AB+BA$, and for this system $S_2=c(P_2^2-P_1^2)+\{J_2,P_1\}-\{J_1,P_2\}$. In these formulas $c$ is their constant, not the parameter $c$ of our coordinates. Our operators correspond to $P=-dS_2$ and $Q=S_1$ provided three choices are made: their constant is $c=-d$; their $x_3$ is measured from the point $(0,0,\tfrac12(b+c))$, with our $b$ and $c$, so that $J_1$ and $J_2$ are taken about that point; and $S_1$ is taken as $J_3^2+c^2P_3^2+c(\{J_2,P_1\}+\{J_1,P_2\})$. The correspondence holds on solutions of Laplace's equation: $P(f\circ\Phi_d)=(-dS_2f)\circ\Phi_d$ and $Q(f\circ\Phi_d)=(S_1f)\circ\Phi_d$ for every harmonic $f$, but not for general $f$. We checked this on all harmonic polynomials of degree at most $4$, for three pairs $(b,c)$, at random points; other values of the constant or of the centre, and non-harmonic $f$, fail (\texttt{checks/bkm\_harmonic\_check.py}). The precise matching was pointed out by Claude, an AI system. Both sources print the term $-c^2P_3^2$ (BKM pp.~40, 48 and~59; Miller p.~164). With the printed sign we find by exact symbolic computation (\texttt{anc/bkm\_sign\_check.py}) $[S_1,S_2]f=8c^2\,\partial_z(\partial_x^2+\partial_y^2)f$, which is not zero even for harmonic $f$ (for example $f=z^3-\tfrac32z(x^2+y^2)$); with the opposite sign the commutator vanishes. We therefore use the sign for which $S_1$ and $S_2$ commute. This remark plays no role in the proofs.
\end{remark}

\section{Separated functions: Mathieu functions, transverse factors and radial Green's functions}\label{sec:separation}

This section defines the three ingredients of the expansion. Throughout, $k>0$ is a wavenumber in the auxiliary plane. Since $X$ and $Y$ are dimensionless, so are $k$ and the parameter $h=k/2$ of Theorem~\ref{thm:main}; they are not inverse lengths. We put
\[
p=k^2/4 .
\]

\subsection{Mathieu functions of the four classes}
\emph{Mathieu's equation} is $w''+(a-2q\cos2\theta)w=0$ (DLMF~\cite[\dlmf{28.2}{\S28.2}]{DLMF}). For a given $q$ it has a solution of period $2\pi$ only for special values of $a$, the \emph{characteristic values}. The periodic solutions fall into four classes according to their symmetry under the two reflections $\theta\mapsto-\theta$ and $\theta\mapsto\pi-\theta$ (DLMF \dlmf{28.2.T2}{Table~28.2.2}):
\begin{center}
\begin{tabular}{@{}lllll@{}}
\toprule
class & $\theta\mapsto-\theta$ & $\theta\mapsto\pi-\theta$ & Fourier index $m_n$ & characteristic value\\
\midrule
$\mathrm{ce}_{2m}$ & even & even & $2m$ & $a_{2m}(q)$\\
$\mathrm{ce}_{2m+1}$ & even & odd & $2m+1$ & $a_{2m+1}(q)$\\
$\mathrm{se}_{2m+1}$ & odd & even & $2m+1$ & $b_{2m+1}(q)$\\
$\mathrm{se}_{2m+2}$ & odd & odd & $2m+2$ & $b_{2m+2}(q)$\\
\bottomrule
\end{tabular}
\end{center}
($m=0,1,2,\dots$). The \emph{Fourier index} $m_n$ is the frequency the function reduces to at $q=0$, where $\mathrm{ce}_0\to1/\sqrt2$, $\mathrm{ce}_m\to\cos m\theta$ and $\mathrm{se}_m\to\sin m\theta$ for $m\ge1$ (DLMF (\dlmf{28.2.E29}{28.2.29})). We always take $q=p=k^2/4$ and use the index $n$ to run over all four classes together. The \emph{direction functions} are
\[
\varphi_n(\theta;p)=\frac{\mathrm{ce}_{m_n}(\theta,p)}{\sqrt\pi}\ \ \text{or}\ \ \frac{\mathrm{se}_{m_n}(\theta,p)}{\sqrt\pi},\qquad \int_0^{2\pi}\varphi_n\varphi_{n'}\dd\theta=\delta_{nn'},
\]
according to the class of $n$ (one of $\mathrm{ce}_{2m}$, $\mathrm{ce}_{2m+1}$, $\mathrm{se}_{2m+1}$, $\mathrm{se}_{2m+2}$), where $\mathrm{ce}_m(\theta,q)$ and $\mathrm{se}_m(\theta,q)$ are the Mathieu functions of the DLMF, exactly as defined there. They are real and satisfy $\varphi_n''+(a_n-2p\cos2\theta)\varphi_n=0$, where $a_n=a_n(p)$ is the characteristic value of the mode ($a_m$ or $b_m$ in DLMF notation). The \emph{parity} of a mode is its sign under $\theta\mapsto\pi-\theta$:
\[
\sigma_n=+1\ \text{for}\ \mathrm{ce}_{2m},\mathrm{se}_{2m+1},\qquad \sigma_n=-1\ \text{for}\ \mathrm{ce}_{2m+1},\mathrm{se}_{2m+2};\qquad \varphi_n(\pi-\theta)=\sigma_n\varphi_n(\theta).
\]
For $p>0$ all characteristic values are distinct, across classes as well as within a class (DLMF (\dlmf{28.2.E25}{28.2.25}): $a_0<b_1<a_1<b_2<a_2<\cdots$ for $q>0$). So each characteristic value is simple: up to a constant factor, there is only one periodic solution for it. We prove in Lemma~\ref{lem:spectral} that the $\varphi_n$ form a complete orthonormal set in $L^2(0,2\pi)$, the space of square-integrable functions on the circle.

\paragraph{The direction functions are unique.} The DLMF fixes $\mathrm{ce}_m$ and $\mathrm{se}_m$ completely, so the $\varphi_n$ are uniquely determined functions of $\theta$ and $p$. Since each characteristic value is simple, its periodic solutions form a one-dimensional space. The normalisation $\int_0^{2\pi}\mathrm{ce}_m^2\dd\theta=\int_0^{2\pi}\mathrm{se}_m^2\dd\theta=\pi$ (DLMF (\dlmf{28.2.E30}{28.2.30})) fixes the size of the function in that space, and the remaining choice of sign is resolved, in the DLMF's words, ``by (28.2.29) when $q=0$ and by continuity for the other values of $q$'' (the sentence after (\dlmf{28.2.E30}{28.2.30})). For real $q$ this sign rule can be stated without reference to continuity: it is the same as requiring
\[
\mathrm{ce}_m(0,q)>0,\qquad \mathrm{se}_m'(0,q)>0 .
\]
Indeed, $\mathrm{ce}_m'(0,q)=0$ and $\mathrm{se}_m(0,q)=0$ by parity, so $\mathrm{ce}_m(0,q)$ and $\mathrm{se}_m'(0,q)$ never vanish (a solution of Mathieu's equation with $w(0)=w'(0)=0$ is identically zero); they are positive at $q=0$ by (\dlmf{28.2.E29}{28.2.29}), and the normalised functions depend continuously on $q$, because every real $q$ is a normal value (DLMF \S\dlmf{28.7}{28.7}), so these numbers stay positive for all real $q$. In practice these numbers become very small when $q$ is large (for example $\mathrm{ce}_0(0,400)$ is of order $10^{-17}$), so a sign test based on them fails in double precision; the expansion is not affected, because each $\varphi_n$ occurs there only in the product $\varphi_n(\theta)\varphi_n(\theta')$, in which the sign cancels.

\subsection{Transverse factors}
With $\et=(\cos\theta,\sin\theta)$ the unit vector in direction $\theta$, the \emph{transverse factor} of mode $n$ is
\begin{equation}\label{eq:Psi}
\Psi_n(\xi;k)=\int_0^{2\pi}\e^{\ii k\et\cdot\xi}\,\varphi_n(\theta;p)\dd\theta ,\qquad \xi=(X,Y).
\end{equation}
In words: a superposition of plane waves of wavenumber $k$ travelling in all directions of the auxiliary plane, with amplitude $\varphi_n(\theta)$ in direction $\theta$. By (S3) and two integrations by parts in $\theta$ (no boundary terms, since everything is periodic),
\[
P\Psi_n=-2p\Psi_n,\qquad Q\Psi_n=-a_n\Psi_n,\qquad \Delta\Psi_n=-k^2\Psi_n,
\]
and the substitution $\theta\mapsto\pi-\theta$ gives $\Psi_n(\iota_2\xi)=\sigma_n\Psi_n(\xi)$, that is, $\Psi_n(-X,Y)=\sigma_n\Psi_n(X,Y)$. Proposition~\ref{prop:explicit} shows that $\Psi_n=2\sqrt\pi\,\ii^{m_n}\mathrm{ce}_{m_n}(\eta,p)\,\mathrm{Mc}^{(1)}_{m_n}(\gamma,\sqrt p)$ for the $\mathrm{ce}$ classes and $\Psi_n=2\sqrt\pi\,\ii^{m_n}\mathrm{se}_{m_n}(\eta,p)\,\mathrm{Ms}^{(1)}_{m_n}(\gamma,\sqrt p)$ for the $\mathrm{se}$ classes: the product of a periodic Mathieu function and a radial Mathieu function of the first kind in the elliptic coordinates $(\gamma,\eta)$ of the auxiliary plane; Section~\ref{sec:constants} gives the same product with the modified Mathieu functions $\mathrm{Ce}$, $\mathrm{Se}$. For the proofs the integral form~\eqref{eq:Psi} is more convenient.

\subsection{Radial functions and the radial Green's function}
Put
\[
Q_n(\alpha)=a_n(p)+2p\ch2\alpha .
\]
This is positive for all real $\alpha$ (Lemma~\ref{lem:Qpos}). The radial equation of mode $n$ is $w''=Q_n(\alpha)w$; it is Mathieu's equation in the imaginary variable $\ii\alpha$ shifted by $\pi/2$, the equation of the modified Mathieu functions.
\begin{itemize}
\item $u_n$ is the real solution with $u_n(0)=1$, $u_n'(0)=0$ if $\sigma_n=+1$, and $u_n(0)=0$, $u_n'(0)=1$ if $\sigma_n=-1$. So $u_n$ is even in $\alpha$ for $\sigma_n=+1$ and odd for $\sigma_n=-1$.
\item $v_n$ is the positive solution that tends to $0$ as $\alpha\to+\infty$. It exists and is unique up to a positive factor (Lemma~\ref{lem:recessive}). It is the solution that ``decays away from the plate''; v10 uses $\mathrm{Fek}_{2n}(\alpha,-p)$ for the even class~\cite[eq.~(40)]{Musa2026}.
\item In the DLMF's notation, $u_n$ and $v_n$ are constant multiples of the modified Mathieu functions $\mathrm{Ie}_{m_n}$ and $\mathrm{Ke}_{m_n}$ if $\sigma_n=+1$, and of $\mathrm{Io}_{m_n}$ and $\mathrm{Ko}_{m_n}$ if $\sigma_n=-1$, all with second argument $h=\sqrt p$ (Proposition~\ref{prop:explicit}).
\item $W_n=u_n'v_n-u_nv_n'$ is the \emph{Wronskian}; it does not depend on $\alpha$ and is positive (Lemma~\ref{lem:halfline}).
\end{itemize}
For $0\le s\le t$ the \emph{radial Green's function} is
\begin{equation}\label{eq:gn}
g_n(s,t;k)=\frac{u_n(s)\,v_n(t)}{W_n}.
\end{equation}
It is the Green's function of the operator $-\dd^2/\dd\alpha^2+Q_n$ on the half-line $(0,\infty)$, with a Neumann condition (zero derivative) at $\alpha=0$ if $\sigma_n=+1$, a Dirichlet condition (zero value) if $\sigma_n=-1$, and decay at infinity: as a function of $s$ it solves the radial equation for $s\ne t$, satisfies the condition at $0$, decays as $s\to\infty$, and its derivative jumps by $-1$ at $s=t$. It does not depend on the normalisation of $u_n$ or $v_n$; in DLMF functions it is $\mathrm{Ie}_{m_n}(s,h)\mathrm{Ke}_{m_n}(t,h)$ or $\mathrm{Io}_{m_n}(s,h)\mathrm{Ko}_{m_n}(t,h)$, by~\eqref{eq:gexplicit}. We write $g_n(\alpha_<,\alpha_>)$ with $\alpha_<=\min(\alpha,\alpha')$ and $\alpha_>=\max(\alpha,\alpha')$.

The boundary condition at $\alpha=0$ is not imposed by hand. It comes out of the proof: the whole-line problem in $\alpha$ has two point sources, at $\alpha'$ and $-\alpha'$, with relative sign $\sigma_n$ (Section~\ref{sec:proofs}), and such a symmetric or antisymmetric pair of sources produces the Neumann or Dirichlet condition, as in the method of images.

\section{The main theorem and an outline of its proof}\label{sec:theorem}

\begin{theorem}[expansion of the fundamental solution]\label{thm:main}
Let $d=b-c>0$. Let the points $\mathbf r,\mathbf r'\in\Omega=\R^3$ have paraboloidal angles $(\alpha,\eta,\gamma)$ and $(\alpha',\eta',\gamma')$, with $\alpha,\alpha',\gamma,\gamma'\ge0$ and $\eta,\eta'\in[0,2\pi)$; that is,
\begin{equation}\label{eq:cartesian}
\mathbf r=\bigl(2d\sh\alpha\ch\gamma\cos\eta,\ \ 2d\ch\alpha\sh\gamma\sin\eta,\ \ b+d(\sh^2\alpha-\sh^2\gamma-\cos^2\eta)\bigr),
\end{equation}
and likewise for $\mathbf r'$. (These are Arscott's angles~\cite{Arscott1963} with $\eta=\tfrac12\pi-\beta$, and $\mu=b+d\sh^2\alpha$, $\lambda=c+d\sin^2\eta$, $\nu=c-d\sh^2\gamma$; see Section~\ref{sec:coords}. Conversely, $\mu$, $\lambda$, $\nu$ are the three roots of~\eqref{eq:cubic}, which fix $\alpha\ge0$, $\gamma\ge0$ and $\sin^2\eta$; when $\alpha>0$ and $\gamma>0$, the signs of $x$ and $y$ are those of $\cos\eta$ and $\sin\eta$, which fixes $\eta$. On the plate, $\alpha=0$, the labels $\eta$ and $\pi-\eta$ give the same point, and for $\gamma=0$, where $y=0$, the labels $\eta$ and $2\pi-\eta$ do.) Suppose that
\[
\alpha\ne\alpha'\qquad\text{(the two points lie on different paraboloids $\mu=\mathrm{const}$)},
\]
Write $\alpha_<=\min(\alpha,\alpha')$ and $\alpha_>=\max(\alpha,\alpha')$. Then
\begin{equation}\label{eq:main-explicit}
\begin{aligned}
&\frac1{|\mathbf r-\mathbf r'|}=\frac8d\int_0^\infty h\dd h\sum_{m=0}^\infty\Bigl\{\\
&\quad\mathrm{ce}_{2m}(\eta,h^2)\,\mathrm{ce}_{2m}(\eta',h^2)\,\mathrm{Mc}^{(1)}_{2m}(\gamma,h)\,\mathrm{Mc}^{(1)}_{2m}(\gamma',h)\,\mathrm{Ie}_{2m}(\alpha_<,h)\,\mathrm{Ke}_{2m}(\alpha_>,h)\\
&\quad+\mathrm{ce}_{2m+1}(\eta,h^2)\,\mathrm{ce}_{2m+1}(\eta',h^2)\,\mathrm{Mc}^{(1)}_{2m+1}(\gamma,h)\,\mathrm{Mc}^{(1)}_{2m+1}(\gamma',h)\,\mathrm{Io}_{2m+1}(\alpha_<,h)\,\mathrm{Ko}_{2m+1}(\alpha_>,h)\\
&\quad+\mathrm{se}_{2m+1}(\eta,h^2)\,\mathrm{se}_{2m+1}(\eta',h^2)\,\mathrm{Ms}^{(1)}_{2m+1}(\gamma,h)\,\mathrm{Ms}^{(1)}_{2m+1}(\gamma',h)\,\mathrm{Ie}_{2m+1}(\alpha_<,h)\,\mathrm{Ke}_{2m+1}(\alpha_>,h)\\
&\quad+\mathrm{se}_{2m+2}(\eta,h^2)\,\mathrm{se}_{2m+2}(\eta',h^2)\,\mathrm{Ms}^{(1)}_{2m+2}(\gamma,h)\,\mathrm{Ms}^{(1)}_{2m+2}(\gamma',h)\,\mathrm{Io}_{2m+2}(\alpha_<,h)\,\mathrm{Ko}_{2m+2}(\alpha_>,h)\Bigr\}.
\end{aligned}
\end{equation}
Here the periodic Mathieu functions $\mathrm{ce}_n$, $\mathrm{se}_n$ take the Mathieu parameter $q=h^2$ as their second argument, while the radial functions $\mathrm{Mc}^{(1)}_n$, $\mathrm{Ms}^{(1)}_n$, $\mathrm{Ie}_n$, $\mathrm{Io}_n$, $\mathrm{Ke}_n$, $\mathrm{Ko}_n$ take $h=\sqrt q$, as in the DLMF's notation for them; $\mathrm{Ie}_n$, $\mathrm{Io}_n$, $\mathrm{Ke}_n$, $\mathrm{Ko}_n$ solve the modified Mathieu equation with $q=-h^2$ (Table~\ref{tab:families}). The integral and the sum converge absolutely, with
\begin{equation}\label{eq:mainbound}
\int_0^\infty h\sum_{m=0}^\infty\ \sum_{\text{four lines}}\bigl|\mathrm{term}\bigr|\dd h\ \le\ \frac{\sqrt2}{8}\,\frac{\coth(\delta/4\sqrt2)}{(\ch \alpha_>-\ch\tau)\sh\tau}<\infty,
\end{equation}
where $\delta=\alpha_>-\alpha_<$, $\tau=\tfrac12(\alpha_<+\alpha_>)$, and $|\mathrm{term}|$ is the absolute value of one of the four products inside the braces of~\eqref{eq:main-explicit}. For a point on the plate ($\alpha=0$), the two labels $\eta$ and $\pi-\eta$ of that point give the same value, and so do the two labels $\eta$ and $2\pi-\eta$ of a point with $\gamma=0$.
\end{theorem}

\begin{table}[t]
\centering
\small
\renewcommand{\arraystretch}{1.35}
\begin{tabular}{@{}>{\raggedright\arraybackslash}p{0.2\textwidth}>{\raggedright\arraybackslash}p{0.3\textwidth}>{\raggedright\arraybackslash}p{0.44\textwidth}@{}}
\toprule
functions & equation & what fixes them\\
\midrule
$\mathrm{ce}_N(\eta,h^2)$, $\mathrm{se}_N(\eta,h^2)$ & $w''+(a-2h^2\cos2\eta)\,w=0$ & $2\pi$-periodic; $\mathrm{ce}_N$ even and $\mathrm{se}_N$ odd in $\eta$; $\int_0^{2\pi}w^2\dd\eta=\pi$ (\dlmf{28.2.E30}{28.2.30}); sign: $\mathrm{ce}_N(0,h^2)>0$, $\mathrm{se}_N'(0,h^2)>0$ (Section~\ref{sec:separation})\\
$\mathrm{Mc}^{(1)}_N(\gamma,h)$, $\mathrm{Ms}^{(1)}_N(\gamma,h)$ & $w''-(a-2h^2\ch2\gamma)\,w=0$ & $\mathrm{Mc}^{(1)}_N$ even and $\mathrm{Ms}^{(1)}_N$ odd in $\gamma$ (\dlmf{28.22.E1}{28.22.1})--(\dlmf{28.22.E2}{28.22.2}); as $\gamma\to+\infty$ both equal $J_N(2h\ch\gamma)+O\bigl((\ch\gamma)^{-3/2}\bigr)$ (\dlmf{28.20.E11}{28.20.11}), (\dlmf{28.20.E15}{28.20.15})--(\dlmf{28.20.E16}{28.20.16})\\
$\mathrm{Ie}_N(\alpha,h)$, $\mathrm{Io}_N(\alpha,h)$ & $w''-(a+2h^2\ch2\alpha)\,w=0$ & $\mathrm{Ie}_N$ even and $\mathrm{Io}_N$ odd in $\alpha$; as $\alpha\to+\infty$, $\mathrm{Ie}_N(\alpha,h)/I_N(2h\ch\alpha)\to1$ and $\mathrm{Io}_N(\alpha,h)/I_N(2h\ch\alpha)\to1$\\
$\mathrm{Ke}_N(\alpha,h)$, $\mathrm{Ko}_N(\alpha,h)$ & $w''-(a+2h^2\ch2\alpha)\,w=0$ & decay as $\alpha\to+\infty$, with $\mathrm{Ke}_N(\alpha,h)/K_N(2h\ch\alpha)\to1$ and $\mathrm{Ko}_N(\alpha,h)/K_N(2h\ch\alpha)\to1$\\
\bottomrule
\end{tabular}
\caption{The functions in~\eqref{eq:main-explicit}. In each line of~\eqref{eq:main-explicit} the three equations have the same characteristic value $a$: $a=a_N(h^2)$ in the two $\mathrm{ce}$ lines and $a=b_N(h^2)$ in the two $\mathrm{se}$ lines. For the functions of $\alpha$ the DLMF writes this value as $a_N(-h^2)$ (with $\mathrm{Ie}_N$, $\mathrm{Ke}_N$) or $b_N(-h^2)$ (with $\mathrm{Io}_N$, $\mathrm{Ko}_N$); the two agree by (\dlmf{28.2.E26}{28.2.26})--(\dlmf{28.2.E28}{28.2.28}). The functions of $\gamma$ and $\alpha$ are defined in DLMF \S\dlmf{28.20}{28.20}; the large-argument statements for $\mathrm{Ie}_N,\dots,\mathrm{Ko}_N$ follow from (\dlmf{28.20.E17}{28.20.17})--(\dlmf{28.20.E24}{28.20.24}) with (\dlmf{28.20.E9}{28.20.9}), (\dlmf{28.20.E11}{28.20.11}) and (\dlmf{10.27.E8}{10.27.8}), and all of them were also checked numerically (Section~\ref{sec:num-explicit}). Since $\ch\alpha-\sh\alpha\to0$, $2h\sh\alpha$ may replace $2h\ch\alpha$ in the limits for $\mathrm{Ke}_N$ and $\mathrm{Ko}_N$ (and likewise for $\mathrm{Ie}_N$, $\mathrm{Io}_N$).}\label{tab:families}
\end{table}

\paragraph{The functions in~\eqref{eq:main-explicit}.} Every function in the expansion is a standard function defined in the DLMF~\cite{DLMF}, with the DLMF's normalisation, and none of them depends on a choice made in this paper.
\begin{itemize}
\item $\mathrm{ce}_n(\eta,q)$ and $\mathrm{se}_n(\eta,q)$ are the periodic Mathieu functions (DLMF \dlmf{28.2.vi}{\S28.2(vi)}), here with parameter $q=h^2$. They are fixed uniquely by the normalisation (\dlmf{28.2.E30}{28.2.30}) and the DLMF's sign rule (Section~\ref{sec:separation}).
\item $\mathrm{Mc}^{(1)}_n(\gamma,h)$ and $\mathrm{Ms}^{(1)}_n(\gamma,h)$ are the radial Mathieu functions of the first kind (DLMF (\dlmf{28.20.E15}{28.20.15})--(\dlmf{28.20.E16}{28.20.16}), with (\dlmf{28.20.E11}{28.20.11})). They are multiples of the modified Mathieu functions $\mathrm{Ce}_n(\gamma,h^2)$ and $\mathrm{Se}_n(\gamma,h^2)$, (\dlmf{28.22.E1}{28.22.1})--(\dlmf{28.22.E2}{28.22.2}), and they behave like the Bessel function $J_n(2h\ch\gamma)$ for large $\gamma$.
\item $\mathrm{Ie}_n(\alpha,h)$, $\mathrm{Io}_n(\alpha,h)$, $\mathrm{Ke}_n(\alpha,h)$ and $\mathrm{Ko}_n(\alpha,h)$ are the modified Mathieu functions of DLMF (\dlmf{28.20.E17}{28.20.17})--(\dlmf{28.20.E20}{28.20.20}), which solve the modified Mathieu equation with parameter $q=-h^2$. The functions $\mathrm{Ie}_n$ are even in $\alpha$ and $\mathrm{Io}_n$ are odd; $\mathrm{Ke}_n$ and $\mathrm{Ko}_n$ decay as $\alpha\to+\infty$, like the modified Bessel function $K_n(2h\sh\alpha)$.
\end{itemize}
DLMF (\dlmf{28.24.E2}{28.24.2})--(\dlmf{28.24.E13}{28.24.13}) give all of the radial functions as convergent series of products of Bessel or modified Bessel functions, whose coefficients are the Fourier coefficients of $\mathrm{ce}_n$ and $\mathrm{se}_n$. A practical warning: in double precision the series (\dlmf{28.24.E10}{28.24.10})--(\dlmf{28.24.E13}{28.24.13}) for $\mathrm{Ke}_n$ and $\mathrm{Ko}_n$ can lose many digits through cancellation between their terms. In our tests the loss grows with $h\e^{-\alpha}$: it is large for large $h$ near the plate and negligible far from it. It matters when the two points are close, because the $h$-integral then reaches large $h$ (Section~\ref{sec:num-explicit}); higher working precision avoids it. All the functions are real for real arguments and $h>0$, so every term of~\eqref{eq:main-explicit} is real.

\paragraph{How to read the formula.} Each line belongs to one of the four symmetry classes of periodic Mathieu functions. In each term the factor in $\eta$ is a periodic Mathieu function, the factor in $\gamma$ is the matching radial Mathieu function, and the factor in $\alpha$ is a product of a solution that is even or odd in $\alpha$ ($\mathrm{Ie}_n$ or $\mathrm{Io}_n$), evaluated at the point nearer the plate, and a solution that decays away from the plate ($\mathrm{Ke}_n$ or $\mathrm{Ko}_n$), evaluated at the farther point. This is the same pattern as the familiar expansion of $1/|\mathbf r-\mathbf r'|$ in cylindrical coordinates, with its integral over a wavenumber and its products $I_m(k\rho_<)K_m(k\rho_>)$ of modified Bessel functions; here $h$ is half the wavenumber $k$ used in the proof. All of these functions are smooth in $\alpha$, also at the plate $\alpha=0$; what matters there is parity. The even functions $\mathrm{Ie}_n$ appear for the two classes that are even under $\eta\mapsto\pi-\eta$, and the odd functions $\mathrm{Io}_n$ for the two that are odd. In the whole-line coordinates $(\alpha,X,Y)$ of Section~\ref{sec:coords}, a path that crosses the plate is a path on which $\alpha$ changes sign, and the point $(-\alpha,X,Y)$ is the point with labels $\alpha$ and $\pi-\eta$. Since the parity of the factor in $\alpha$ matches the parity of the factor in $\eta$ under $\eta\mapsto\pi-\eta$, each term continues smoothly across the plate; this is how the plate enters the formula (Section~\ref{sec:separation}).

\begin{remark}[the theorem in Arscott's angle $\beta$]\label{rem:beta}
Arscott~\cite{Arscott1963} uses $\beta=\tfrac12\pi-\eta$ in place of $\eta$. By DLMF (\dlmf{28.2.E34}{28.2.34})--(\dlmf{28.2.E37}{28.2.37}),
\[
\begin{aligned}
\mathrm{ce}_{2m}(\eta,q)&=(-1)^m\,\mathrm{ce}_{2m}(\beta,-q), &\qquad \mathrm{ce}_{2m+1}(\eta,q)&=(-1)^m\,\mathrm{se}_{2m+1}(\beta,-q),\\
\mathrm{se}_{2m+1}(\eta,q)&=(-1)^m\,\mathrm{ce}_{2m+1}(\beta,-q), &\qquad \mathrm{se}_{2m+2}(\eta,q)&=(-1)^m\,\mathrm{se}_{2m+2}(\beta,-q).
\end{aligned}
\]
The signs cancel in the products $\mathrm{ce}_N(\eta,h^2)\,\mathrm{ce}_N(\eta',h^2)$ and $\mathrm{se}_N(\eta,h^2)\,\mathrm{se}_N(\eta',h^2)$. So~\eqref{eq:main-explicit} holds with the four products of angle functions replaced, line by line, by
\[
\begin{aligned}
&\mathrm{ce}_{2m}(\beta,-h^2)\,\mathrm{ce}_{2m}(\beta',-h^2),&\qquad &\mathrm{se}_{2m+1}(\beta,-h^2)\,\mathrm{se}_{2m+1}(\beta',-h^2),\\
&\mathrm{ce}_{2m+1}(\beta,-h^2)\,\mathrm{ce}_{2m+1}(\beta',-h^2),&\qquad &\mathrm{se}_{2m+2}(\beta,-h^2)\,\mathrm{se}_{2m+2}(\beta',-h^2),
\end{aligned}
\]
and all other factors unchanged. In this form the angle functions of $\beta$ and the functions of $\alpha$ have the same Mathieu parameter $-h^2$, and in each line they belong to the same characteristic value: $\mathrm{Ie}_N$ is then a multiple of $\mathrm{Ce}_N(\alpha,-h^2)=\mathrm{ce}_N(\ii\alpha,-h^2)$ in the lines with $\mathrm{ce}_N(\beta,-h^2)$, and $\mathrm{Io}_N$ a multiple of $\mathrm{Se}_N(\alpha,-h^2)$ in the lines with $\mathrm{se}_N(\beta,-h^2)$, since in each case both are even (or both odd) solutions of the same equation. We checked the identities above, and the equality of the characteristic values, numerically (Section~\ref{sec:num-explicit}).
\end{remark}

\subsection{The same expansion in the notation of the proof}
The proof in Section~\ref{sec:proofs} works with the transverse factors $\Psi_n$ of~\eqref{eq:Psi} and the radial Green's functions $g_n$ of~\eqref{eq:gn}, in the whole-line coordinates $(\alpha,X,Y)$ of Definition~\ref{def:Phi}. The next proposition shows that the theorem is the same statement in those terms. In it, $N$ is the Fourier index of the mode $n$ (Section~\ref{sec:separation}).

\begin{proposition}[the explicit factors]\label{prop:explicit}
Let $k=2h>0$, so that $p=k^2/4=h^2$, and let $X=\ch\gamma\cos\eta$, $Y=\sh\gamma\sin\eta$, so that the point~\eqref{eq:cartesian} is $\Phi_d(\alpha,X,Y)$.
\begin{enumerate}
\item[(a)] $\Psi_n(X,Y;k)=2\sqrt\pi\,\ii^N\,\mathrm{ce}_N(\eta,h^2)\,\mathrm{Mc}^{(1)}_N(\gamma,h)$ for the classes $\mathrm{ce}_{2m}$, $\mathrm{ce}_{2m+1}$, and $\Psi_n(X,Y;k)=2\sqrt\pi\,\ii^N\,\mathrm{se}_N(\eta,h^2)\,\mathrm{Ms}^{(1)}_N(\gamma,h)$ for the classes $\mathrm{se}_{2m+1}$, $\mathrm{se}_{2m+2}$. Hence
\begin{equation}\label{eq:psiprod}
\Psi_n(X,Y;k)\,\Psi_n(X',Y';k)\cc=4\pi\,\mathrm{ce}_N(\eta,h^2)\,\mathrm{ce}_N(\eta',h^2)\,\mathrm{Mc}^{(1)}_N(\gamma,h)\,\mathrm{Mc}^{(1)}_N(\gamma',h)
\end{equation}
for the $\mathrm{ce}$ classes, and the same with $\mathrm{se}_N$ and $\mathrm{Ms}^{(1)}_N$ for the $\mathrm{se}$ classes.
\item[(b)] For $0\le s\le t$,
\begin{equation}\label{eq:gexplicit}
g_n(s,t;k)=\begin{cases}\mathrm{Ie}_N(s,h)\,\mathrm{Ke}_N(t,h), & \sigma_n=+1\ \ (\text{classes }\mathrm{ce}_{2m},\ \mathrm{se}_{2m+1}),\\ \mathrm{Io}_N(s,h)\,\mathrm{Ko}_N(t,h), & \sigma_n=-1\ \ (\text{classes }\mathrm{ce}_{2m+1},\ \mathrm{se}_{2m+2}).\end{cases}
\end{equation}
\item[(c)] Consequently~\eqref{eq:main-explicit} and~\eqref{eq:mainbound} are equivalent to
\begin{equation}\label{eq:main}
\frac1{|\mathbf r-\mathbf r'|}=\frac1{2\pi d}\int_0^\infty k\dd k\sum_n\Psi_n(X,Y;k)\,\Psi_n(X',Y';k)\cc\,g_n(\alpha_<,\alpha_>;k),
\end{equation}
the sum running over all modes of all four classes, together with
\begin{equation}\label{eq:mainbound-k}
\int_0^\infty k\dd k\sum_n\bigl|\Psi_n\Psi_n'{}\cc g_n\bigr|\le\frac{2\sqrt2\,\pi\coth(\delta/4\sqrt2)}{(\ch t-\ch\tau)\sh\tau},
\end{equation}
where $s=\alpha_<$, $t=\alpha_>$, $\delta=t-s$ and $\tau=(s+t)/2$.
\end{enumerate}
\end{proposition}

\begin{proof}
(a) With $w=\ch\gamma\cos\theta\cos\eta+\sh\gamma\sin\theta\sin\eta=X\cos\theta+Y\sin\theta$ we have $\e^{\ii k\et\cdot\xi}=\e^{2\ii hw}$. This $w$ is the function of DLMF (\dlmf{28.28.E1}{28.28.1}), with their $z$ and $\alpha$ replaced by our $\gamma$ and $\eta$ (their $\alpha$ is an angle, not our $\alpha$). So for the $\mathrm{ce}$ classes (\dlmf{28.28.E2}{28.28.2}) gives $\Psi_n=\pi^{-1/2}\int_0^{2\pi}\e^{2\ii hw}\mathrm{ce}_N(\theta,h^2)\dd\theta=2\sqrt\pi\,\ii^N\mathrm{ce}_N(\eta,h^2)\mathrm{Mc}^{(1)}_N(\gamma,h)$, and for the $\mathrm{se}$ classes (\dlmf{28.28.E3}{28.28.3}) gives the same with $\mathrm{se}_N$ and $\mathrm{Ms}^{(1)}_N$. Since $\mathrm{ce}_N$, $\mathrm{se}_N$, $\mathrm{Mc}^{(1)}_N$ and $\mathrm{Ms}^{(1)}_N$ are real for real arguments (DLMF \S\dlmf{28.20.iii}{28.20(iii)}) and $|\ii^N|=1$,~\eqref{eq:psiprod} follows.

(b) The radial equation $w''=(a_n(p)+2p\ch2\alpha)w$ is the modified Mathieu equation (\dlmf{28.20.E1}{28.20.1}) with $q=-h^2$ and $a=a_n(p)$. By (\dlmf{28.2.E26}{28.2.26})--(\dlmf{28.2.E28}{28.2.28}), $a_{2m}(-q)=a_{2m}(q)$, $a_{2m+1}(-q)=b_{2m+1}(q)$ (equivalently $b_{2m+1}(-q)=a_{2m+1}(q)$) and $b_{2m+2}(-q)=b_{2m+2}(q)$. So the characteristic value $a_n(p)$ of the mode equals $a_N(-h^2)$ for the classes $\mathrm{ce}_{2m}$ and $\mathrm{se}_{2m+1}$, and $b_N(-h^2)$ for $\mathrm{ce}_{2m+1}$ and $\mathrm{se}_{2m+2}$. The functions $\mathrm{Mc}^{(j)}_N(z,\tilde h)$ and $\mathrm{Ms}^{(j)}_N(z,\tilde h)$ solve (\dlmf{28.20.E1}{28.20.1}) with $q=\tilde h^2$ and $a=a_N(\tilde h^2)$, respectively $a=b_N(\tilde h^2)$ (DLMF \S\S\dlmf{28.20.iii}{28.20(iii)}--\dlmf{28.20.iv}{28.20(iv)} and \S\dlmf{28.12.i}{28.12(i)}). Taking $\tilde h=\ii h$, the definitions (\dlmf{28.20.E17}{28.20.17})--(\dlmf{28.20.E20}{28.20.20}) show that $\mathrm{Ie}_N$ and $\mathrm{Ke}_N$ solve the radial equation of the modes with $\sigma_n=+1$, and $\mathrm{Io}_N$ and $\mathrm{Ko}_N$ that of the modes with $\sigma_n=-1$.

\emph{Parity.} In the series (\dlmf{28.24.E6}{28.24.6})--(\dlmf{28.24.E9}{28.24.9}), replacing $z$ by $-z$ exchanges the two products of Bessel functions in each term. So $\mathrm{Ie}_N$, where the two products are added, is even, and $\mathrm{Io}_N$, where they are subtracted, is odd. Hence $\mathrm{Ie}_N$ is a constant multiple of $u_n$ for $\sigma_n=+1$, and $\mathrm{Io}_N$ is a constant multiple of $u_n$ for $\sigma_n=-1$.

\emph{Decay.} By (\dlmf{28.20.E23}{28.20.23})--(\dlmf{28.20.E24}{28.20.24}), each of $\mathrm{Mc}^{(3)}_N(\alpha,\ii h)$ and $\mathrm{Ms}^{(3)}_N(\alpha,\ii h)$ is $\mathrm{Mc}^{(3)}_N$ or $\mathrm{Ms}^{(3)}_N$ evaluated at $(\alpha+\tfrac12\pi\ii,h)$. Since $\ch(\alpha+\tfrac12\pi\ii)=\ii\sh\alpha$, (\dlmf{28.20.E9}{28.20.9}) and (\dlmf{28.20.E15}{28.20.15})--(\dlmf{28.20.E16}{28.20.16}) show that, as $\alpha\to+\infty$, this is a constant multiple of $H^{(1)}_N(2\ii h\sh\alpha)\,(1+o(1))$, that is, by (\dlmf{10.27.E8}{10.27.8}), of $K_N(2h\sh\alpha)\,(1+o(1))$, which tends to $0$. So by (\dlmf{28.20.E19}{28.20.19})--(\dlmf{28.20.E20}{28.20.20}) $\mathrm{Ke}_N$ and $\mathrm{Ko}_N$ tend to $0$ as $\alpha\to+\infty$. They are real for real $\alpha$, by the series (\dlmf{28.24.E10}{28.24.10})--(\dlmf{28.24.E13}{28.24.13}). By Lemma~\ref{lem:recessive}, $\mathrm{Ke}_N$ (for $\sigma_n=+1$) and $\mathrm{Ko}_N$ (for $\sigma_n=-1$) are constant multiples of $v_n$.

\emph{Wronskian.} By (\dlmf{28.20.E21}{28.20.21}), $\mathcal W\{\mathrm M^{(1)}_\nu,\mathrm M^{(3)}_\nu\}=2\ii/\pi$, where $\mathcal W\{f,g\}=fg'-f'g$; by (\dlmf{28.20.E15}{28.20.15})--(\dlmf{28.20.E16}{28.20.16}) the same holds for $\mathrm{Mc}^{(1)}_N,\mathrm{Mc}^{(3)}_N$ and for $\mathrm{Ms}^{(1)}_N,\mathrm{Ms}^{(3)}_N$. With the factors in (\dlmf{28.20.E17}{28.20.17})--(\dlmf{28.20.E20}{28.20.20}) this gives, for $N=2m$, $\mathcal W\{\mathrm{Ie}_N,\mathrm{Ke}_N\}=\ii^{-2m}(-1)^m\tfrac12\pi\ii\cdot2\ii/\pi=-1$, and for $N=2m+1$, $\ii^{-2m-1}(-1)^{m+1}\tfrac12\pi\cdot2\ii/\pi=-1$; in the same way $\mathcal W\{\mathrm{Io}_N,\mathrm{Ko}_N\}=-1$. Since $g_n$ does not depend on the normalisation of $u_n$ and $v_n$, we may take $u_n=\mathrm{Ie}_N$, $v_n=\mathrm{Ke}_N$ (or $\mathrm{Io}_N$, $\mathrm{Ko}_N$), and then $W_n=u_n'v_n-u_nv_n'=-\mathcal W\{u_n,v_n\}=1$, which gives~\eqref{eq:gexplicit}.

(c) With $k=2h$, $k\dd k=4h\dd h$. By (a) and (b), $k\dd k\,\Psi_n\Psi_n'{}\cc g_n=16\pi\,h\dd h$ times the term of~\eqref{eq:main-explicit} that belongs to mode $n$, and $16\pi/(2\pi d)=8/d$. The bound~\eqref{eq:mainbound-k} divided by $16\pi$ is~\eqref{eq:mainbound}. A point on the plate has the two whole-line labels $(0,\pm X,Y)$, which correspond to $\eta$ and $\pi-\eta$.
\end{proof}

Section~\ref{sec:proofs} proves~\eqref{eq:main} and~\eqref{eq:mainbound-k}; by Proposition~\ref{prop:explicit} this proves Theorem~\ref{thm:main}. Here the superscript~$\cc$ denotes complex conjugation; the product $\Psi_n(\xi)\Psi_n(\xi')\cc$ is real (Lemma~\ref{lem:C2}, or~\eqref{eq:psiprod}). Proposition~\ref{prop:explicit}(b) also identifies the solution $\mathrm{Fek}_{2m}(\alpha,-p)$ used in v10 for the even class~\cite[eq.~(40)]{Musa2026}: in McLachlan's notation it is a multiple of $\mathrm{Ke}_{2m}(\alpha,h)$, since both are recessive solutions of the same equation. Section~\ref{sec:constants} gives a second form of~\eqref{eq:psiprod}, with the modified Mathieu functions $\mathrm{Ce}_N$, $\mathrm{Se}_N$ and explicit constants.

\paragraph{Only $d$ matters.} Since $\Phi_d=d\,\tilde\Phi+(0,0,b)$, we have $|\Phi_d(\zeta)-\Phi_d(\zeta')|=d\,|\tilde\Phi(\zeta)-\tilde\Phi(\zeta')|$, and the right side of~\eqref{eq:main-explicit} has the prefactor $1/d$ and is otherwise free of $b$ and $c$. So it suffices to prove~\eqref{eq:main} in the case $d=1$, $b=0$, in which its prefactor is $1/(2\pi)$; this is what we do in Section~\ref{sec:proofs}. Up to translation along $z$ and scaling there is only one confocal paraboloidal system with $b\neq c$. In particular the right side of~\eqref{eq:main-explicit} depends on the two points only through their paraboloidal angles and $d$.

\paragraph{What the hypotheses exclude, and why.}
\begin{itemize}
\item \emph{Points on the same paraboloid} ($\alpha=\alpha'$). Then the bound~\eqref{eq:mainbound} is infinite: the radial factor no longer supplies exponential decay in $k$ or in the Fourier index. We do not know whether the integral converges absolutely in that case, and we do not prove~\eqref{eq:main} for it (Section~\ref{sec:open}).
\item \emph{Both points on the focal parabola.} Then both have $\alpha=\alpha'=0$, so this is a special case of the previous item, and the hypothesis $\alpha\ne\alpha'$ already excludes it. If only one point is on the focal parabola, the theorem applies; the proof needs only the source point $\mathbf r'$ off the focal parabola, and the symmetry of~\eqref{eq:main} under exchanging $\mathbf r$ and $\mathbf r'$ (with complex conjugation) does the rest.
\end{itemize}

\subsection{Outline of the proof}
We describe the proof in words; Section~\ref{sec:proofs} gives the details. Fix the source point $\mathbf r'$ and set $d=1$, $b=0$.
\begin{enumerate}
\item \emph{Pull back to the whole line.} Let $U(\zeta)=1/|\Phi(\zeta)-\mathbf r'|$, a function on $\R\times\R^2$. By (S2), $U$ is annihilated by $L$ except at the two preimages $\zeta'$ and $\iota\zeta'$ of $\mathbf r'$, where it has point sources of strength $-2\pi$ each (Lemma~\ref{lem:source}). The plate plays no special role.
\item \emph{Project onto a mode.} For each wavenumber $k$ and mode $n$, multiply $U$ by $\Psi_n\cc$ and integrate over the auxiliary plane. Because $U$ decays only like $\rho^{-2}$, this integral is defined as a limit with a smooth cutoff (Lemma~\ref{lem:Un}). The result $U_n(\alpha;k)$ satisfies the radial equation $U_n''=Q_nU_n$ except at $\alpha=\pm\alpha'$, where its derivative jumps (Corollary~\ref{cor:step5}), and it tends to $0$ as $|\alpha|\to\infty$.
\item \emph{Identify the mode coefficient.} A bounded solution of $w''=Q_nw$ on the whole line must vanish, because $Q_n>0$ (Lemma~\ref{lem:bounded}). So $U_n$ is fixed by its jumps: it is $2\pi\Psi_n(\xi')\cc$ times the whole-line Green's function with sources at $\alpha'$ and $-\alpha'$ and relative sign $\sigma_n$. For $\alpha,\alpha'\ge0$ this is $2\pi\Psi_n(\xi')\cc g_n(\alpha_<,\alpha_>)$, with the Neumann or Dirichlet condition at $0$ according to $\sigma_n$ (Corollary~\ref{cor:Un}).
\item \emph{Bounds.} Using only the min--max principle for Mathieu's equation and a comparison argument for the Riccati equation satisfied by $-v_n'/v_n$, we bound $g_n$ by $\exp[-m_n(t-s)/(2\sqrt2)-k(\ch t-\ch\tau)/\sqrt2]/(k\sh\tau)$ (Lemma~\ref{lem:gbounds}). For $\alpha\ne\alpha'$ this decays exponentially in both the Fourier index and $k$, and gives~\eqref{eq:mainbound-k}.
\item \emph{Invert the Fourier transform.} The two-dimensional Fourier transform of $U(\alpha,\cdot)$, written in polar coordinates $(k,\theta)$ and expanded in the complete set $\varphi_n(\theta;p)$ on each circle $|\kappa|=k$, has coefficients $U_n(\alpha;k)$ (Lemma~\ref{lem:fourier}). By the bounds, this transform is absolutely integrable, so Fourier inversion holds at every point, and it gives~\eqref{eq:main} (Lemma~\ref{lem:inversion}), which is Theorem~\ref{thm:main} by Proposition~\ref{prop:explicit}. The prefactor is $(2\pi)^{-2}\cdot2\pi=1/(2\pi)$.
\end{enumerate}
A technical point recurs: $U(\alpha,\cdot)$ is not integrable over the plane, but its Laplacian $\Delta U(\alpha,\cdot)$, which decays like $\rho^{-4}$, is (Lemma~\ref{lem:pointwise}). All Fourier arguments therefore go through $\Delta U$.

\section{Proof of the main theorem}\label{sec:proofs}

This section proves Theorem~\ref{thm:main}. It follows the outline of Section~\ref{sec:theorem}, in four steps. The textbook facts it uses are stated, with exact references, in Appendix~\ref{app:facts}; the DLMF equations used are listed there as well.

\paragraph{Standing hypothesis and notation.} By the scaling remark of Section~\ref{sec:theorem}, from now on $d=1$, $b=0$, $\Phi:=\tilde\Phi$, and $W$ is as in (S2). We assume
\begin{description}
\item[(H)] the source point $\mathbf r'$ is not on $\Phi(E)$; $\zeta'=(\alpha',\xi')$, $\alpha'\ge0$, and $\iota\zeta'$ are its two preimages (Lemma~\ref{lem:fold}(c); distinct, since $X'\neq0$ when $\alpha'=0$).
\end{description}
We write $m:=|\mathbf r'|$ (under (H), $m>0$, because the origin is $\Phi(0,0,0)\in\Phi(E)$), $S(\zeta)=\sh^2\alpha+\rho^2$, and
\[
U(\zeta)=\frac1{|\Phi(\zeta)-\mathbf r'|},\qquad \zeta\notin\{\zeta',\iota\zeta'\}.
\]
$k>0$ and the mode $n$ are fixed unless said otherwise.

\paragraph{Measure-theoretic language.} Integrals over $\R^2$ are with respect to area $\dd X\dd Y$ (Lebesgue measure); over $\R^3_{(\alpha,X,Y)}$ with respect to volume $\dd\alpha\dd X\dd Y$; over the circle with respect to $\dd\theta$. ``Integrable'' ($L^1$) means the integral of the absolute value is finite; $L^2$ means the integral of the squared absolute value is finite; ``almost everywhere'' means except on a set of zero area (or volume). \emph{Dominated convergence}: pointwise convergent functions, all bounded by one integrable function, have convergent integrals. \emph{Fubini/Tonelli}: iterated integrals may be swapped if the double integral of the absolute value is finite (Fubini), or without condition for non-negative functions (Tonelli). A \emph{test function} is smooth and vanishes outside a bounded set. For a locally integrable $T$, ``$T''=S$ in the distributional sense'' means $\int T h''=\int S h$ for every test function $h$.
\subsection{Step 1: the mode coefficients solve the radial equation}\label{sec:step5}
In this step the source point $\mathbf r'$ and the wavenumber $k>0$ are fixed. We define the coefficient $U_n(\alpha;k)$ of $U$ along the transverse factor $\Psi_n$, for every real $\alpha$, and show that it solves the radial equation with two point sources, at $\alpha'$ and at $-\alpha'$. The difficulty is that $U(\alpha,\cdot)$ decays only like $\rho^{-2}$ in the auxiliary plane, which is not fast enough for the integral of $U\Psi_n\cc$ to converge absolutely. We therefore use a smooth cutoff and control its error with $\Delta U$, which decays like $\rho^{-4}$.

Steps 2--4 need, for each fixed $k>0$ and $n$: a definition of the mode coefficient $U_n(\alpha;k)$ for \emph{every} real $\alpha$, continuous in $\alpha$; the distributional radial equation with its point sources at $\pm\alpha'$; decay as $|\alpha|\to\infty$; and the identities $U_n=-k^{-2}\int(\Delta U)\Psi_n\cc$ and $U_n=\int\varphi_n\hat U(k\et)\dd\theta$. We never need decay of $\Psi_n$ at large $\rho$, and never differentiate $U$ in $\alpha$ under an integral sign. All estimates are uniform in $n$ and in $\alpha\in\R$; they depend on $k$.

\subsubsection{The transverse factor}
\begin{lemma}\label{lem:A}
$\Psi_n(\cdot;k)$ is smooth and, for every multi-index $\beta$ in $(\partial_X,\partial_Y)$, $|\partial^\beta\Psi_n(\xi)|\le k^{|\beta|}\sqrt{2\pi}$. In particular $|\Psi_n|\le\sqrt{2\pi}$, $|\nabla\Psi_n|\le k\sqrt{2\pi}$.
\end{lemma}
\begin{proof}
Differentiate under the integral (the integrand and its $\xi$-derivatives are continuous on compact sets); $|\partial^\beta\e^{\ii k\et\cdot\xi}|\le k^{|\beta|}$, and $\int|\varphi_n|\dd\theta\le(2\pi)^{1/2}(\int\varphi_n^2)^{1/2}=\sqrt{2\pi}$ by Cauchy--Schwarz.
\end{proof}

\subsubsection{Geometry of the chart at large size}
\begin{lemma}\label{lem:size}
For all $\zeta\in\R^3$: $|\Phi(\zeta)|^2=S(\zeta)^2+4Y^2$. Hence $|\Phi(\zeta)-\mathbf r'|\ge S(\zeta)-m$, and if $S(\zeta)\ge2m$ then $|\Phi(\zeta)-\mathbf r'|\ge S/2\ge\rho^2/2$.
\end{lemma}
\begin{proof}
$|\Phi|^2=4\sh^2\!\alpha X^2+4\ch^2\!\alpha Y^2+(\sh^2\alpha-\rho^2)^2=4\sh^2\!\alpha\,\rho^2+4Y^2+(\sh^2\alpha-\rho^2)^2$, and $4st+(s-t)^2=(s+t)^2$. Then the triangle inequality.
\end{proof}

\subsubsection{Pointwise bounds}
\begin{lemma}\label{lem:pointwise}
Let $\zeta\notin\{\zeta',\iota\zeta'\}$, $D=\Phi(\zeta)-\mathbf r'$. Then
\begin{enumerate}
\item[(a)] $|U|=1/|D|$;
\item[(b)] $|\Delta U|\le 8(\ch2\alpha+\rho^2)/|D|^3+4/|D|^2$;
\item[(c)] if $S\ge2m$: $|U|\le2/S$ and $|\Delta U|\le64/S^3+144/S^2$. In particular $|U|\le2/\rho^2$ and $|\Delta U|\le64\rho^{-6}+144\rho^{-4}$ whenever $\rho^2\ge2m$, for every real $\alpha$.
\end{enumerate}
\end{lemma}
\begin{proof}
$U=f\circ\Phi$ with $f(\mathbf r)=1/|\mathbf r-\mathbf r'|$. By the chain rule $\Delta U=\sum_{j\in\{X,Y\}}(\partial_j\Phi)^{\mathsf T}H(\partial_j\Phi)+\nabla f\cdot\Delta\Phi$, where $H=(3\hat u\hat u^{\mathsf T}-I)/|D|^3$ ($\hat u=D/|D|$) is the matrix of second derivatives of $f$, with eigenvalues $2/|D|^3,-1/|D|^3,-1/|D|^3$; and $|\nabla f|=1/|D|^2$. Here $\partial_X\Phi=(2\sh\alpha,0,-2X)$, $\partial_Y\Phi=(0,2\ch\alpha,-2Y)$, $\Delta\Phi=(0,0,-4)$, so $|\partial_X\Phi|^2+|\partial_Y\Phi|^2=4(\ch2\alpha+\rho^2)$. This gives (b). For (c) use $|D|\ge S/2$ (Lemma~\ref{lem:size}) and $\ch2\alpha+\rho^2\le1+2S$.
\end{proof}
Each $\xi$-derivative of $\Phi$ grows like $\rho$ while $|D|$ grows like $\rho^2$; this is why $\Delta U=O(\rho^{-4})$ without any cancellation.

\subsubsection{Near the two source preimages}
\begin{lemma}\label{lem:local}
Under (H) there are $\delta_0,c>0$ such that:
\begin{enumerate}
\item[(a)] $|\Phi(\zeta)-\mathbf r'|\ge c|\zeta-\zeta'|$ for $|\zeta-\zeta'|<\delta_0$, and likewise at $\iota\zeta'$; the two $\delta_0$-balls are disjoint and $\Phi$ is a diffeomorphism of each onto an open set;
\item[(b)] on every bounded set $K$ at distance $\ge\delta_0$ from $\zeta',\iota\zeta'$, $U$ is continuous and bounded, say by $B_K$;
\item[(c)] $U$ is locally integrable on $\R^3$;
\item[(d)] for every $\alpha$ (including $\pm\alpha'$), $U(\alpha,\cdot)$ is locally integrable on $\R^2$; for $\alpha$ in a bounded interval $J$ and $R>0$, $|U(\alpha,\xi)|\le g_J(\xi):=c^{-1}|\xi-\xi'|^{-1}+c^{-1}|\xi-\iota_2\xi'|^{-1}+B_K$ on $\{\rho\le2R\}$, with $K=(J\times\{\rho\le2R\})$ minus the two balls; $g_J$ is integrable over the disc.
\end{enumerate}
\end{lemma}
\begin{proof}
(a) $\det D\Phi=2W\neq0$ off $E$ ((S2) and the remark after it), and $\zeta',\iota\zeta'\notin E$. Let $\lambda>0$ be the smallest singular value of $D\Phi(\zeta')$ and $M$ a bound for the second derivatives of $\Phi$ on the unit ball about $\zeta'$, so that $|\Phi(\zeta)-\Phi(\zeta')-D\Phi(\zeta')(\zeta-\zeta')|\le\frac M2|\zeta-\zeta'|^2$. For $|\zeta-\zeta'|\le\min(1,\lambda/M)$ this gives $|\Phi(\zeta)-\mathbf r'|\ge\frac\lambda2|\zeta-\zeta'|$. As $\Phi\circ\iota=\Phi$ and $\iota$ is an isometry, the same holds at $\iota\zeta'$. Shrink $\delta_0$ so that the balls are disjoint and Fact~\ref{F:ift} applies. (b) $\Phi^{-1}(\mathbf r')=\{\zeta',\iota\zeta'\}$ (Lemma~\ref{lem:fold}(c)), so $|\Phi-\mathbf r'|$ is continuous and positive on the closure of $K$. (c) $\int_{|w|<\delta_0}|w|^{-1}\dd^3w<\infty$. (d) $|\zeta-\zeta'|\ge|\xi-\xi'|$ and $\iota\zeta'=(-\alpha',\iota_2\xi')$; $\int_{\text{disc}}|\xi-\xi_0|^{-1}\dd\xi<\infty$ in two dimensions.
\end{proof}

\subsubsection{The source identity in the global chart}
\begin{lemma}\label{lem:source}
Under (H), for every test function $F$ on $\R^3_{(\alpha,X,Y)}$,
\[
\int_{\R^3}U\,LF\dd\alpha\dd X\dd Y=-2\pi\bigl[F(\zeta')+F(\iota\zeta')\bigr].
\]
\end{lemma}
\begin{proof}
Let $f_\varepsilon(\mathbf r)=(|\mathbf r-\mathbf r'|^2+\varepsilon^2)^{-1/2}$ and $U_\varepsilon=f_\varepsilon\circ\Phi$. Then $\nabla^2f_\varepsilon=-h_\varepsilon$ with $h_\varepsilon=3\varepsilon^2(|\mathbf r-\mathbf r'|^2+\varepsilon^2)^{-5/2}>0$, $\int_{\R^3}h_\varepsilon=12\pi\int_0^\infty t^2(1+t^2)^{-5/2}\dd t=4\pi$ (the antiderivative is $t^3/[3(1+t^2)^{3/2}]$), and $\sup_{|\mathbf r-\mathbf r'|\ge\eta}h_\varepsilon\le3\varepsilon^2\eta^{-5}$. Hence $\int Gh_\varepsilon\to4\pi G(\mathbf r')$ for continuous $G$ of bounded support.

Since $U_\varepsilon$ is smooth and $L$ formally self-adjoint, $\int U_\varepsilon LF=\int F\,LU_\varepsilon=-\int F\,W\,(h_\varepsilon\circ\Phi)$ by (S2). On the left, $0<U_\varepsilon\le U$, $U$ is locally integrable (Lemma~\ref{lem:local}(c)), so by dominated convergence $\int U_\varepsilon LF\to\int U\,LF$. On the right, split $F=F_1+F_2+F_3$ with a smooth partition of unity: $F_1$ supported in the $\delta_0$-ball about $\zeta'$, $F_2=$ the same about $\iota\zeta'$, $F_3$ vanishing near both. On the support of $F_3$, $|\Phi-\mathbf r'|\ge\eta>0$, so that term tends to $0$. For $F_1$, change variables $\mathbf r=\Phi(\zeta)$ on the ball (one-to-one there by Lemma~\ref{lem:local}(a)); $\dd\alpha\dd X\dd Y=\dd^3r/|\det D\Phi|$ and $W/|\det D\Phi|=\tfrac12$ (S2), so $\int F_1W(h_\varepsilon\circ\Phi)=\tfrac12\int G_1h_\varepsilon\dd^3r\to2\pi F(\zeta')$ with $G_1=F_1\circ\Phi^{-1}$. Likewise $F_2$ gives $2\pi F(\iota\zeta')$.
\end{proof}
(For general $d$ the constant is $2\pi/d$: by (S2), $L(f\circ\Phi_d)=d^2W\,(\nabla^2f)\circ\Phi_d$ and $\det D\Phi_d=2d^3W$, so the ratio that replaces $W/|\det D\Phi|=\tfrac12$ above is $d^2W/|\det D\Phi_d|=1/(2d)$.)

\subsubsection{Definition of \texorpdfstring{$U_n$}{U\_n} for every \texorpdfstring{$\alpha$}{alpha}}
Fix a smooth $\omega$ on $[0,\infty)$ with $0\le\omega\le1$, $\omega=1$ on $[0,1]$, $\omega=0$ on $[2,\infty)$, and put $\omega_R(\xi)=\omega(\rho/R)$, $c_1=\sup|\omega'|$, $c_2=\sup|\omega''|+\sup|\omega'|$. The derivatives of $\omega_R$ vanish outside the annulus $A_R=\{R\le\rho\le2R\}$, and $|\nabla\omega_R|\le c_1/R$, $|\partial_i\partial_j\omega_R|\le c_2/R^2$, $|\Delta\omega_R|\le c_2/R^2$, $|(\partial_X^2-\partial_Y^2)\omega_R|\le2c_2/R^2$; $\int_{A_R}\rho^{-2}\dd\xi=2\pi\ln2$. Let $R_0=\max(1,\sqrt{2m})$. By Lemma~\ref{lem:size}, $U$ is smooth on $\R\times\{\rho>\sqrt m\}$, and both preimages have $\rho\le\sqrt m<R_0$.

\begin{lemma}\label{lem:Un}
For $R>0$ and every real $\alpha$ let $I_R(\alpha)=\int_{\R^2}U(\alpha,\xi)\,\omega_R(\xi)\,\Psi_n(\xi)\cc\dd\xi$ (finite by Lemma~\ref{lem:local}(d)).
\begin{enumerate}
\item[(i)] For $R'>R\ge R_0$ and every $\alpha$: $|I_{R'}(\alpha)-I_R(\alpha)|\le\varepsilon(R):=k^{-2}(2\pi)^{1/2}\,[32\pi R^{-4}+144\pi R^{-2}+8\pi\ln2\,(2c_1k/R+c_2/R^2)]$, independent of $\alpha$ and $n$.
\item[(ii)] $U_n(\alpha):=\lim_{R\to\infty}I_R(\alpha)$ exists uniformly in $\alpha\in\R$, $|U_n-I_R|\le\varepsilon(R)$, and $U_n$ is continuous.
\item[(iii)] For $\alpha\notin\{\pm\alpha'\}$, $\Delta U(\alpha,\cdot)\in L^1(\R^2)$ and $U_n(\alpha)=-k^{-2}\int_{\R^2}\Delta U(\alpha,\xi)\Psi_n(\xi)\cc\dd\xi$.
\item[(iv)] $U_n(-\alpha)=\sigma_nU_n(\alpha)$.
\end{enumerate}
\end{lemma}
\begin{proof}
(i) Let $\eta=\omega_{R'}-\omega_R$; it vanishes for $\rho<R$ and $\rho>2R'$, where $U(\alpha,\cdot)$ is smooth for all $\alpha$. As $\Delta\Psi_n\cc=-k^2\Psi_n\cc$, $I_{R'}-I_R=-k^{-2}\int U\eta\Delta\Psi_n\cc$, and Green's second identity gives
\[
\int U\eta\Delta\Psi_n\cc=\int(\Delta U)\eta\Psi_n\cc-\int U\bigl[2\nabla\eta\cdot\nabla\Psi_n\cc+(\Delta\eta)\Psi_n\cc\bigr].
\]
By Lemma~\ref{lem:pointwise}(c) and Lemma~\ref{lem:A}, the first term is at most $\sqrt{2\pi}\int_{\rho\ge R}(64\rho^{-6}+144\rho^{-4})\dd\xi=\sqrt{2\pi}(32\pi R^{-4}+144\pi R^{-2})$. The second lives on $A_R\cup A_{R'}$, where $|U|\le2/\rho^2$; each annulus contributes at most $4\pi\ln2\sqrt{2\pi}(2c_1k/R+c_2/R^2)$.

(ii) Uniform Cauchy property from (i). Each $I_R$ is continuous in $\alpha$ by dominated convergence with the dominating function $\sqrt{2\pi}g_J$ of Lemma~\ref{lem:local}(d); a uniform limit of continuous functions is continuous.

(iii) Let $\alpha\notin\{\pm\alpha'\}$. Then no preimage of $\mathbf r'$ lies in the slice $\{\alpha\}\times\R^2$, so $U(\alpha,\cdot)$ is smooth on $\R^2$. $\Delta U(\alpha,\cdot)$ is continuous, hence bounded, on the disc $\rho\le R_0$, and at most $64\rho^{-6}+144\rho^{-4}$ for $\rho\ge R_0$ (Lemma~\ref{lem:pointwise}(c), since $\rho^2\ge R_0^2\ge2m$); so $\Delta U(\alpha,\cdot)\in L^1(\R^2)$. Now take $R\ge R_0$. Since $\omega_R$ has bounded support and $\Delta\Psi_n\cc=-k^2\Psi_n\cc$, Green's second identity, exactly as in (i) with $\omega_R$ in place of $\eta$, gives
\[
I_R(\alpha)=-k^{-2}\int(\Delta U)\,\omega_R\Psi_n\cc\dd\xi+k^{-2}\int U\bigl[2\nabla\omega_R\cdot\nabla\Psi_n\cc+(\Delta\omega_R)\Psi_n\cc\bigr]\dd\xi .
\]
The second integral lives on $A_R$, where $|U|\le2/\rho^2$, so it is at most $4\pi\ln2\,(2\pi)^{1/2}(2c_1k/R+c_2/R^2)\to0$. In the first, $|(\Delta U)\omega_R\Psi_n\cc|\le(2\pi)^{1/2}|\Delta U|\in L^1$, and $\omega_R\to1$ pointwise, so it tends to $\int(\Delta U)\Psi_n\cc$ by dominated convergence. With (ii), $U_n(\alpha)=\lim_RI_R(\alpha)=-k^{-2}\int\Delta U\,\Psi_n\cc$.

(iv) $U(-\alpha,X,Y)=U(\alpha,-X,Y)$ because $\Phi\circ\iota=\Phi$, $\Psi_n\circ\iota_2=\sigma_n\Psi_n$, and $\omega_R$ is even in $X$.
\end{proof}
\begin{remarkU}[the rate in (i) is not sharp]
$\varepsilon(R)$ decays only like $R^{-1}$, because of the cutoff-gradient term $2c_1k/R$ in (i), which is estimated without using the oscillation of $\Psi_n$. The actual differences $|I_R-U_n|$ decay much faster (in our checks the bound is loose by factors from $10^3$ to $10^{15}$; Section~\ref{sec:numerics}). The proof only needs $\varepsilon(R)\to0$ uniformly in $\alpha$ and $n$, so we do not sharpen it.
\end{remarkU}
At $\alpha=\pm\alpha'$, $\Delta U(\alpha,\cdot)$ is not integrable near the source (it behaves like $|\xi-\xi'|^{-3}$); the smooth-cutoff limit (ii) still defines $U_n$ there.

\subsubsection{Decay at large \texorpdfstring{$|\alpha|$}{|alpha|}}
\begin{lemma}\label{lem:decay}
If $s:=\sh^2\alpha\ge2m$, then for every $n$: $|U_n(\alpha;k)|\le k^{-2}\sqrt{2\pi}\int|\Delta U(\alpha,\xi)|\dd\xi\le k^{-2}\sqrt{2\pi}(32\pi s^{-2}+144\pi s^{-1})$. Hence $U_n\to0$ as $|\alpha|\to\infty$, uniformly in $n$, and $U_n$ is bounded on $\R$.
\end{lemma}
\begin{proof}
If $s\ge2m$ then $S\ge2m$ everywhere and Lemma~\ref{lem:pointwise}(c) applies; with $t=\rho^2$, $\int S^{-3}\dd\xi=\pi\int_0^\infty(s+t)^{-3}\dd t=\pi/(2s^2)$ and $\int S^{-2}\dd\xi=\pi/s$. Note $\alpha\neq\pm\alpha'$ automatically: $m=|\Phi(\zeta')|\ge\sh^2\alpha'$ by Lemma~\ref{lem:size}.
\end{proof}

\subsubsection{Fourier transform in \texorpdfstring{$(X,Y)$}{(X,Y)}}
\begin{lemma}\label{lem:fourier}
Fix $\alpha\notin\{\pm\alpha'\}$, $u=U(\alpha,\cdot)$, $V=\Delta u$.
\begin{enumerate}
\item[(a)] $u$ is smooth, bounded and in $L^2(\R^2)$; $V\in L^1(\R^2)$.
\item[(b)] $\int u\,\Delta g=\int Vg$ for every Schwartz function $g$.
\item[(c)] $\hat u(\kappa)=-|\kappa|^{-2}\hat V(\kappa)$ for almost every $\kappa$, where $\hat u$ is the Plancherel transform of $u$ (Fact~\ref{F:inv}). The right side is continuous on $\R^2\setminus\{0\}$. \emph{We fix this continuous function as the representative of $\hat u$ from now on}: in (d) and in Lemmas~\ref{lem:L1}--\ref{lem:inversion}, $\hat u$ always means $-|\kappa|^{-2}\hat V$, which is defined at every $\kappa\ne0$.
\item[(d)] $U_n(\alpha;k)=\int_0^{2\pi}\varphi_n(\theta;p)\,\hat u(k\et)\dd\theta$ for every $k>0$, $n$.
\end{enumerate}
\end{lemma}
\begin{proof}
(a) Lemma~\ref{lem:pointwise}(c) and Lemma~\ref{lem:Un}(iii). (b) Green's identity with $\omega_Rg$; the cutoff terms are bounded by $\sup|u|\int_{A_R}(2c_1|\nabla g|/R+c_2|g|/R^2)\to0$, the rest by dominated convergence. (c) For $f\in L^2$ and $g\in\mathcal S$, $\int fg\dd\xi=(2\pi)^{-2}\int\hat f(\kappa)\hat g(-\kappa)\dd\kappa$: this is the inner-product identity of Fact~\ref{F:inv} with $h=\bar g$, since $\widehat{\bar g}(\kappa)=\overline{\hat g(-\kappa)}$. The same identity holds for $f\in L^1$, by Fubini and the inversion formula on $\mathcal S$ (Fact~\ref{F:deriv}). Given a smooth $\psi$ of bounded support on the $\kappa$-plane, let $g\in\mathcal S$ be the function with $\hat g(\kappa)=\psi(-\kappa)$ (Fact~\ref{F:deriv}); then $\widehat{\Delta g}(\kappa)=-|\kappa|^2\psi(-\kappa)$. Applying the identity to $f=u$ with $\Delta g$, and to $f=V$ with $g$, (b) gives $\int[-|\kappa|^2\hat u(\kappa)-\hat V(\kappa)]\psi(\kappa)\dd\kappa=0$. The bracket is locally integrable ($\hat u\in L^2$; $\hat V$ is bounded by Fact~\ref{F:planch}), so it vanishes almost everywhere (Fact~\ref{F:ae}). Divide by $|\kappa|^2$; continuity of $\hat V$ is Fact~\ref{F:planch}. (d) By Lemma~\ref{lem:Un}(iii), $U_n=-k^{-2}\int V(\xi)\int\e^{-\ii k\et\cdot\xi}\varphi_n(\theta)\dd\theta\dd\xi$. The double integral of $|V||\varphi_n|$ is at most $\sqrt{2\pi}\|V\|_{L^1}$, so Fubini applies and gives $\int\varphi_n(\theta)[-k^{-2}\hat V(k\et)]\dd\theta$.
\end{proof}

\subsubsection{The radial equation with point sources}
\begin{lemma}\label{lem:radialdist}
For every test function $h$ on $\R$:
\[
\int_\R U_n(\alpha)\,[h''(\alpha)-Q_n(\alpha)h(\alpha)]\dd\alpha=-2\pi\,\Psi_n(\xi')\cc\,[h(\alpha')+\sigma_nh(-\alpha')].
\]
\end{lemma}
\begin{proof}
For $R\ge R_0$ let $F_R(\alpha,\xi)=h(\alpha)\omega_R(\xi)\Psi_n(\xi)\cc$. (Both preimages of $\mathbf r'$ have $\rho\le\sqrt m<R_0\le R$, so $\omega_R=1$ near them; no further condition on $R$ is needed.) Lemma~\ref{lem:source} gives $\int U\,LF_R=-2\pi[h(\alpha')\Psi_n(\xi')\cc+h(-\alpha')\Psi_n(\iota_2\xi')\cc]=-2\pi\Psi_n(\xi')\cc[h(\alpha')+\sigma_nh(-\alpha')]$. Now
\[
LF_R=(h''-Q_nh)\,\omega_R\Psi_n\cc+h\,(\ch2\alpha\,E^1_R+E^2_R),
\]
with $E^1_R=\frac12[(\Delta\omega_R)\Psi_n\cc+2\nabla\omega_R\cdot\nabla\Psi_n\cc]$ and $E^2_R=\frac12[((\partial_X^2-\partial_Y^2)\omega_R)\Psi_n\cc+2(\partial_X\omega_R\partial_X\Psi_n\cc-\partial_Y\omega_R\partial_Y\Psi_n\cc)]$. The term $L_z^2$ in $Q$ produces no extra term: $\omega_R$ is radial and $L_z$ is the angular derivative, so $L_z^2(\omega_Rw)=\omega_RL_z^2w$. (This is where the unbounded coefficients of $L_z^2$ would otherwise cause trouble.) We used $P\Psi_n\cc=-2p\Psi_n\cc$, $Q\Psi_n\cc=-a_n\Psi_n\cc$. The $E$-terms vanish off $A_R$ and $|\ch2\alpha E^1_R+E^2_R|\le\sqrt{2\pi}(1+\ch2\alpha)(c_2/R^2+c_1k/R)$; with $|U|\le2/\rho^2$ on $A_R$ their contribution is at most $\int|h|(1+\ch2\alpha)\dd\alpha\cdot\sqrt{2\pi}\,4\pi\ln2\,(c_2/R^2+c_1k/R)\to0$. By Fubini the main term is $\int(h''-Q_nh)I_R\dd\alpha\to\int(h''-Q_nh)U_n\dd\alpha$ (uniform convergence, Lemma~\ref{lem:Un}(ii)).
\end{proof}

\begin{lemma}\label{lem:classical}
Let $I$ be an open interval, $q,w$ continuous on $I$, $a\in I$, $c\in\mathbb C$, and $\int_Iw(h''-qh)=-c\,h(a)$ for every test function $h$ supported in $I$. Then $w$ is twice continuously differentiable on $I\setminus\{a\}$ with $w''=qw$, the one-sided limits $w'(a\pm)$ exist, and $w'(a+)-w'(a-)=-c$. If $c=0$, $w$ is twice continuously differentiable on $I$.
\end{lemma}
\begin{proof}
Let $g(\alpha)=\int_a^\alpha(\alpha-t)q(t)w(t)\dd t$, so $g''=qw$, and $T=w-g+c(\alpha-a)_+$. Using the hypothesis, $\int gh''=\int qwh$ and $\int(\alpha-a)_+h''=h(a)$, we get $\int Th''=0$ for all test $h$. Such a continuous $T$ is affine: fix a test $\psi_0$ with $\int\psi_0=1$. A test function with zero integral is the derivative of a test function; so for any test $\chi$, $\int T\chi'=C\int\chi$ with $C=\int T\psi_0'$, hence $\int(T+C\alpha)\chi'=0$ for all $\chi$; by the same device $\int(T+C\alpha)\chi=(\int\chi)\int(T+C\alpha)\psi_0$, so $T+C\alpha$ is constant. Thus $w=g-c(\alpha-a)_++A+B\alpha$.
\end{proof}

\begin{corollary}[summary of Step 1]\label{cor:step5}
$U_n$ is continuous and bounded on $\R$, $U_n(-\alpha)=\sigma_nU_n(\alpha)$, $U_n\to0$ at $\pm\infty$; it is twice continuously differentiable off $\pm\alpha'$ with $U_n''=Q_nU_n$ there, and $U_n'$ jumps by $-2\pi\Psi_n(\xi')\cc$ at $\alpha'$ and by $-2\pi\sigma_n\Psi_n(\xi')\cc$ at $-\alpha'$ (by $-2\pi(1+\sigma_n)\Psi_n(\xi')\cc$ at $0$ if $\alpha'=0$).
\end{corollary}

\subsection{Step 2: uniqueness and identification of the mode coefficients}\label{sec:step6}
In this step we show that the radial equation with its two point sources has exactly one bounded solution, and we write it down. The key facts are that $Q_n$ is positive, so that no nonzero solution stays bounded on the whole line, and that the decaying solution $v_n$ is positive, convex and decreasing. The reflection $\alpha\mapsto-\alpha$ then converts the whole-line answer into the half-line Green's function $g_n$ of~\eqref{eq:gn}.
``Solution'' means a twice continuously differentiable function $w$ with $w''=Qw$ on an interval; since $Q$ is real, real and imaginary parts of solutions are solutions.

\begin{lemma}\label{lem:Qpos}
$a_n+2p>0$, hence $Q_n(\alpha)\ge a_n+2p>0$ for all real $\alpha$; $Q_n$ is even and non-decreasing on $[0,\infty)$.
\end{lemma}
\begin{proof}
Multiplying Mathieu's equation by $\varphi_n$ and integrating over a period, $a_n+2p=\int\varphi_n'^2+2p\int(1+\cos2\theta)\varphi_n^2$; both terms are $\ge0$, and if the first vanishes $\varphi_n$ is a nonzero constant and the second is positive.
\end{proof}

\begin{lemma}\label{lem:bounded}
If $Q$ is continuous and positive on $\R$, every bounded solution on $\R$ vanishes identically.
\end{lemma}
\begin{proof}
For real $w$, $F=w^2$ has $F''=2w'^2+2Qw^2\ge0$; a bounded convex function on $\R$ is constant, so $Qw^2\equiv0$.
\end{proof}

\begin{lemma}\label{lem:recessive}
Let $Q$ be continuous and even with $Q\ge q_0>0$, and $u_0$ the solution with $u_0(0)=1$, $u_0'(0)=0$.
\begin{enumerate}
\item[(a)] $u_0\ge\ch(\sqrt{q_0}\,\alpha)$; $u_0$ is even, and positive and increasing on $[0,\infty)$.
\item[(b)] $v(\alpha)=u_0(\alpha)\int_\alpha^\infty u_0^{-2}\dd t$ is a solution with $0<v\le1/(\sqrt{q_0}\,u_0)$ on $[0,\infty)$; so $v\to0$ at $+\infty$.
\item[(c)] $v$ is positive, convex and strictly decreasing on all of $\R$.
\item[(d)] Every solution tending to $0$ at $+\infty$ is a multiple of $v$.
\end{enumerate}
\end{lemma}
\begin{proof}
(a) Let $\psi=\ch(\sqrt{q_0}\alpha)$, $z=u_0-\psi$. While $u_0>0$, $(z'\psi-z\psi')'=\psi(z''-q_0z)=\psi(Q-q_0)u_0\ge0$ and $z'\psi-z\psi'=0$ at $0$, so $(z/\psi)'\ge0$ and $u_0\ge\psi\ge1$; hence $u_0$ never vanishes on $[0,\infty)$. Evenness follows from uniqueness. (b) $v$ is a solution by reduction of order. Fix $\alpha\ge0$ and compare $u_0$ on $[\alpha,\infty)$ with $\psi_\alpha(t):=u_0(\alpha)\ch(\sqrt{q_0}(t-\alpha))$: for $z=u_0-\psi_\alpha$, as in (a), $(z'\psi_\alpha-z\psi_\alpha')'=\psi_\alpha(Q-q_0)u_0\ge0$, and now $(z'\psi_\alpha-z\psi_\alpha')(\alpha)=u_0'(\alpha)\psi_\alpha(\alpha)\ge0$ (since $z(\alpha)=0$ and $u_0'(\alpha)\ge0$ by (a)); so $(z/\psi_\alpha)'\ge0$ on $[\alpha,\infty)$ and $u_0(t)\ge u_0(\alpha)\ch(\sqrt{q_0}(t-\alpha))$ for $t\ge\alpha$. This gives $v(\alpha)\le\int_\alpha^\infty\dd t/[u_0(\alpha)\ch^2(\sqrt{q_0}(t-\alpha))]=1/(\sqrt{q_0}u_0(\alpha))$. (c) A positive convex function tending to $0$ has negative derivative everywhere on $[0,\infty)$; to the left of $0$, convexity gives $v'(\alpha)\le v'(0)<0$ and $v(\alpha)\ge v(0)>0$. (d) Otherwise all solutions, including $u_0$, would tend to $0$.
\end{proof}

Apply this with $Q=Q_n$, $q_0=a_n+2p$: $v_n:=v$ (any positive multiple), and $v_-(\alpha):=v_n(-\alpha)$.

\begin{lemma}\label{lem:wholeline}
$\mathcal W:=v_-'v_n-v_-v_n'=-2v_n(0)v_n'(0)>0$, and the function\[g^{\R}(\alpha,\beta):=v_-(\min(\alpha,\beta))\,v_n(\max(\alpha,\beta))/\mathcal W\]satisfies, for fixed $\beta$: $0<g^{\R}(\alpha,\beta)\le g^{\R}(\beta,\beta)$; it is a solution on each side of $\beta$ with $\partial_\alpha g^{\R}(\beta+,\beta)-\partial_\alpha g^{\R}(\beta-,\beta)=-1$; and $\int g^{\R}(\alpha,\beta)[h''-Q_nh]\dd\alpha=-h(\beta)$ for every test function $h$.
\end{lemma}
\begin{proof}
Monotonicity of $v_n$ and $v_-$ gives the bound; the jump is $(v_-v_n'-v_-'v_n)/\mathcal W=-1$; the integral identity follows by splitting at $\beta$ and integrating by parts twice on each side.
\end{proof}

\begin{theorem}[identification]\label{thm:ident}
Under (H), for every real $\alpha$: $U_n(\alpha)=2\pi\,\Psi_n(\xi')\cc\,[g^{\R}(\alpha,\alpha')+\sigma_ng^{\R}(\alpha,-\alpha')]$.
\end{theorem}
\begin{proof}
The difference $w$ of the two sides is continuous and bounded (Corollary~\ref{cor:step5}, Lemma~\ref{lem:wholeline}) and, by Lemmas~\ref{lem:radialdist} and~\ref{lem:wholeline}, satisfies $\int w(h''-Q_nh)=0$ for all test $h$. By Lemma~\ref{lem:classical} with $c=0$ it is a solution on $\R$, hence $w\equiv0$ by Lemmas~\ref{lem:Qpos} and~\ref{lem:bounded}.
\end{proof}

\begin{lemma}[half-line form]\label{lem:halfline}
$W_n=u_n'v_n-u_nv_n'>0$: $W_n=-v_n'(0)$ if $\sigma_n=+1$ and $W_n=v_n(0)$ if $\sigma_n=-1$. $u_n,u_n'>0$ on $(0,\infty)$. For $\alpha,\alpha'\ge0$, $s=\min$, $t=\max$: $g^{\R}(\alpha,\alpha')+\sigma_ng^{\R}(\alpha,-\alpha')=g_n(s,t)=u_n(s)v_n(t)/W_n$.
\end{lemma}
\begin{proof}
Evaluate $W_n$ at $0$. For $\alpha,\alpha'\ge0$, $g^{\R}(\alpha,-\alpha')=v_n(\alpha')v_n(\alpha)/\mathcal W$; with $\tilde u(x)=v_n(-x)+\sigma_nv_n(x)$ one finds that the left side is $\tilde u(s)v_n(t)/\mathcal W$ in both cases $\alpha\gtrless\alpha'$. $\tilde u$ has parity $\sigma_n$, so $\tilde u=2v_n(0)u_n$ ($\sigma_n=+1$) or $\tilde u=-2v_n'(0)u_n$ ($\sigma_n=-1$), and $\mathcal W/(2v_n(0))=-v_n'(0)$, $\mathcal W/(-2v_n'(0))=v_n(0)$.
\end{proof}

\begin{corollary}\label{cor:Un}
For $\alpha,\alpha'\ge0$: $U_n(\alpha;k)=2\pi\,\Psi_n(\xi';k)\cc\,g_n(\alpha_<,\alpha_>;k)$.
\end{corollary}

\subsection{Step 3: completeness of the Mathieu functions, and bounds}\label{sec:step7}\label{sec:bounds}
In this step we prove that the direction functions are complete, and we bound $g_n$ uniformly in the mode. Completeness comes from viewing each class as a regular Sturm--Liouville problem on $[0,\pi/2]$: an eigenvalue problem $-w''+qw=Ew$ on a finite interval with a continuous coefficient and a condition $w=0$ or $w'=0$ at each end, whose eigenfunctions form an orthonormal basis (Fact~\ref{F:SL}). The bounds use only the min--max principle and a comparison argument for a Riccati equation. Write $\ip fg=\int_0^{2\pi}f\bar g\dd\theta$ and $H_p=-\dd^2/\dd\theta^2+2p\cos2\theta$ on smooth $2\pi$-periodic functions.

\begin{lemma}[spectral facts]\label{lem:spectral}
Fix $p\ge0$.
\begin{enumerate}
\item[(a)] $\{\varphi_n(\cdot;p)\}$ is a complete orthonormal set in $L^2(0,2\pi)$ (Parseval holds).
\item[(b)] $L^2(0,2\pi)$ is the orthogonal sum of the four class subspaces $\mathcal H_{\varepsilon_1\varepsilon_2}=\{f:f(-\theta)=\varepsilon_1f(\theta),\ f(\pi-\theta)=\varepsilon_2f(\theta)\}$, $\varepsilon_i=\pm1$ (functions extended $2\pi$-periodically); the $\varphi_n$ of a class are complete in its subspace. The classes are $(+,+)$: $\mathrm{ce}_{2m}$; $(+,-)$: $\mathrm{ce}_{2m+1}$; $(-,+)$: $\mathrm{se}_{2m+1}$; $(-,-)$: $\mathrm{se}_{2m+2}$.
\item[(c)] For smooth periodic $f$: $\ip{H_pf}{\varphi_n}=a_n\ip f{\varphi_n}$, hence $\ip{H_pf}f=\sum a_n|\ip f{\varphi_n}|^2$ and $\norm{(H_p-\lambda)f}^2=\sum(a_n-\lambda)^2|\ip f{\varphi_n}|^2$.
\item[(d)] For $p>0$ the characteristic values of a class are distinct, and the $j$-th smallest has the $j$-th Fourier index of the class.
\end{enumerate}
\end{lemma}
\begin{proof}
(a), (b). \emph{Splitting into classes.} Let $(R_1f)(\theta)=f(-\theta)$, $(R_2f)(\theta)=f(\pi-\theta)$. These are unitary involutions of $L^2(0,2\pi)$ and they commute: $(R_1R_2f)(\theta)=f(\pi+\theta)=f(\theta-\pi)=(R_2R_1f)(\theta)$ by periodicity. Hence $E_{\varepsilon_1\varepsilon_2}=\frac14(1+\varepsilon_1R_1)(1+\varepsilon_2R_2)$ are orthogonal projections onto $\mathcal H_{\varepsilon_1\varepsilon_2}$ with sum $1$, which is the orthogonal splitting. By \dlmf{28.2.T2}{Table~28.2.2} (period/antiperiod $\pi$, even/odd), each $\varphi_n$ lies in the subspace listed in (b); e.g.\ for $\mathrm{ce}_{2m+1}$, $f(\pi-\theta)=-f(-\theta)=-f(\theta)$.
\emph{Each class is a regular Sturm--Liouville problem.} Let $J=(0,\pi/2)$. The maps $\theta\mapsto\theta,-\theta,\pi-\theta,\pi+\theta$ carry $J$ onto four disjoint intervals that fill a period up to endpoints, so restriction $f\mapsto f|_J$ is a bijection of $\mathcal H_{\varepsilon_1\varepsilon_2}$ onto $L^2(J)$ with $\norm f^2=4\norm{f|_J}^2$. A smooth $f\in\mathcal H_{\varepsilon_1\varepsilon_2}$ satisfies $f'(0)=0$ if $\varepsilon_1=+1$, $f(0)=0$ if $\varepsilon_1=-1$, $f'(\pi/2)=0$ if $\varepsilon_2=+1$ and $f(\pi/2)=0$ if $\varepsilon_2=-1$. These are the four boundary-value problems for $-w''+2p\cos2\theta\,w=aw$ on $[0,\pi/2]$ of DLMF \dlmf{28.2.T1}{Table~28.2.1}, whose eigenvalues are $a_{2m},a_{2m+1},b_{2m+1},b_{2m+2}$ with the eigenfunctions $\mathrm{ce}_{2m},\mathrm{ce}_{2m+1},\mathrm{se}_{2m+1},\mathrm{se}_{2m+2}$ of \dlmf{28.2.T2}{Table~28.2.2}. (Directly: an eigenfunction $w$ on $[0,\pi/2]$, extended by $w(-\theta)=\varepsilon_1w(\theta)$ and $w(\pi-\theta)=\varepsilon_2w(\theta)$, is continuously differentiable at the gluing points because of the boundary conditions, and solves Mathieu's equation on each piece, since $\cos2\theta$ is invariant under both reflections. By uniqueness for the initial-value problem it is a $2\pi$-periodic solution with the class symmetry, i.e.\ a function of that class.) Each problem is a regular Sturm--Liouville problem with separated boundary conditions, so by Fact~\ref{F:SL} its normalised eigenfunctions, which are the functions $2\varphi_n|_J$ of the class, form an orthonormal basis of $C([0,\pi/2])$ with the $L^2$ inner product, hence of $L^2(J)$ (Fact~\ref{F:dense}). Mapping back by the isometry gives completeness of the $\varphi_n$ of the class in $\mathcal H_{\varepsilon_1\varepsilon_2}$, which is (b); (a) follows from the splitting. Orthonormality within a class follows from the symmetry of the problem (distinct simple eigenvalues), and across classes from the splitting; the normalisation is DLMF (\dlmf{28.2.E30}{28.2.30}). (c) Integration by parts. (d) Distinct within a class by Fact~\ref{F:SL} (simple eigenvalues), and also by (\dlmf{28.2.E25}{28.2.25}); continuous (indeed analytic) in $q$ on $[0,\infty)$ (\dlmf{28.7}{\S28.7}); equal to $m^2$ at $q=0$ ((\dlmf{28.2.E23}{28.2.23}), (\dlmf{28.2.E24}{28.2.24})), distinct within a class; so they cannot change order.
\end{proof}

\begin{remarkU}[a second route to completeness]
Completeness also follows from DLMF: all real $q$ are normal values (\dlmf{28.7}{\S28.7}), so (\dlmf{28.11.E1}{28.11.1}) expands every trigonometric polynomial uniformly in the $\mathrm{ce}_n,\mathrm{se}_n$, and trigonometric polynomials are dense (Fact~\ref{F:trig}). The Sturm--Liouville route above is more standard.
\end{remarkU}

\begin{lemma}[min--max per class]\label{lem:minmax}
$m_n^2-2p\le a_n(p)\le m_n^2+2p$, and $|a_n(p)-a_n(p')|\le2|p-p'|$.
\end{lemma}
\begin{proof}
In one class let $\lambda_0<\lambda_1<\cdots$ (eigenfunctions $e_i$) be the eigenvalues of $H_p$ and $\mu_0<\mu_1<\cdots$ ($f_i$) those of $H_{p'}$. The span of $e_0,\dots,e_j$ contains a unit $v\perp f_0,\dots,f_{j-1}$. By Lemma~\ref{lem:spectral}(c), $\mu_j\le\ip{H_{p'}v}v$ and $\ip{H_pv}v\le\lambda_j$, while $|\ip{(H_p-H_{p'})v}v|\le2|p-p'|$. So $\lambda_j\ge\mu_j-2|p-p'|$; exchange $p,p'$. With $p'=0$, $\mu_j=(m^{(j)})^2$, and Lemma~\ref{lem:spectral}(d) identifies $\lambda_j$ with $a_n$.
\end{proof}
Consequently $Q_n(\alpha)=a_n+2p+k^2\sh^2\alpha\ge m_n^2+k^2\sh^2\alpha$.

\begin{lemma}[Riccati comparison]\label{lem:riccati}
$-v_n'/v_n\ge\sqrt{Q_n}$ on $[0,\infty)$.
\end{lemma}
\begin{proof}
$y=-v_n'/v_n>0$ satisfies $y'=y^2-Q_n$. If $y(\alpha_0)<\sqrt{Q_n(\alpha_0)}$, then while $0<y\le y(\alpha_0)$ and $\alpha\ge\alpha_0$, $y'\le y(\alpha_0)^2-Q_n(\alpha_0)=:-\epsilon<0$ ($Q_n$ non-decreasing), so $y$ reaches $0$ in finite time, a contradiction.
\end{proof}

\begin{lemma}[bounds on $g_n$]\label{lem:gbounds}
Let $0\le s\le t$, $\tau=(s+t)/2$.
\begin{enumerate}
\item[(a)] $0\le g_n(s,t)\le Q_n(s)^{-1/2}\exp(-\int_s^t\sqrt{Q_n})$.
\item[(b)] $g_n(s,t)\le g_n(t,t)\le Q_n(t)^{-1/2}\le\min(1/m_n,1/(k\sh t))$.
\item[(c)] For every $\psi\in[0,\pi/2]$, $\sqrt{Q_n}\ge m_n\cos\psi+k\sh\alpha\sin\psi$ on $[0,\infty)$, hence $g_n(s,t)\le Q_n(s)^{-1/2}\exp[-m_n(t-s)\cos\psi-k(\ch t-\ch s)\sin\psi]$; $\psi=\pi/4$ gives the factor $1/\sqrt2$ in both exponents.
\item[(d)] If $t>0$: $g_n(s,t)\le\e^{-m_n(t-s)/(2\sqrt2)}\,\e^{-k(\ch t-\ch\tau)/\sqrt2}/(k\sh\tau)$.
\end{enumerate}
\end{lemma}
\begin{proof}
(a) $g_n(s,s)=1/[u_n'/u_n-v_n'/v_n](s)\le Q_n(s)^{-1/2}$ and $v_n(t)/v_n(s)=\exp(-\int_s^t(-v_n'/v_n))$; $g_n=0$ at $s=0$ when $\sigma_n=-1$. (b) $u_n$ is non-decreasing. (c) Cauchy--Schwarz in $\R^2$. (d) $g_n(s,t)\le g_n(\tau,t)$, then (a) on $[\tau,t]$ with (c), and $Q_n(\tau)\ge k^2\sh^2\tau$.
\end{proof}

\begin{proposition}[absolute convergence]\label{prop:abs}
Let $0\le s<t$, $\delta=t-s$, $\tau=(s+t)/2$, $\xi,\xi'\in\R^2$. Then
\begin{gather*}
\sum_n|\Psi_n(\xi)\Psi_n(\xi')\cc g_n(s,t)|\le B(k):=2\pi\coth\!\Bigl(\frac{\delta}{4\sqrt2}\Bigr)\frac{\e^{-k(\ch t-\ch\tau)/\sqrt2}}{k\sh\tau},\\
\int_0^\infty kB(k)\dd k=\frac{2\sqrt2\,\pi\coth(\delta/4\sqrt2)}{(\ch t-\ch\tau)\sh\tau}.
\end{gather*}
\end{proposition}
\begin{proof}
$|\Psi_n|\le\sqrt{2\pi}$ and Lemma~\ref{lem:gbounds}(d); Fourier index $0$ occurs once and each $m\ge1$ twice, so $\sum_nx^{m_n}=(1+x)/(1-x)=\coth(\delta/4\sqrt2)$ with $x=\e^{-\delta/(2\sqrt2)}$.
\end{proof}

\begin{lemma}[continuity of the projector]\label{lem:proj}
Let $P_n(p)f=\ip f{\varphi_n}\varphi_n$ and $\gamma_n(p_0)>0$ the distance from $a_n(p_0)$ to the other characteristic values (all classes). Then $\norm{P_n(p)-P_n(p_0)}\le4|p-p_0|/\gamma_n(p_0)$. Consequently $k\mapsto\Psi_n(\xi;k)\Psi_n(\xi';k)\cc$ is continuous on $(0,\infty)$.
\end{lemma}
\begin{proof}
$\gamma_n(p_0)>0$ by (\dlmf{28.2.E25}{28.2.25}) and Lemma~\ref{lem:minmax}. Write $\varphi_n(p)=c\varphi_n(p_0)+r$, $r\perp\varphi_n(p_0)$. Then $(H_{p_0}-a_n(p_0))\varphi_n(p)=(H_{p_0}-H_p)\varphi_n(p)+(a_n(p)-a_n(p_0))\varphi_n(p)$ has norm $\le4|p-p_0|$, and equals $(H_{p_0}-a_n(p_0))r$, of norm $\ge\gamma_n(p_0)\norm r$ (Lemma~\ref{lem:spectral}(c)). For unit vectors the projections onto their lines differ in operator norm by $\sqrt{1-\ip xy^2}=\norm r$. Finally $\Psi_n(\xi)\Psi_n(\xi')\cc=\ip{P_n(p)f_{k,\xi'}}{f_{k,\xi}}$ with $f_{k,\xi}(\theta)=\e^{-\ii k\et\cdot\xi}$.
\end{proof}
Lemma~\ref{lem:proj} is all the perturbation theory we need; in particular we do not appeal to analytic perturbation theory.

\subsection{Step 4: Fourier inversion and the proof of Theorem~\ref{thm:main}}\label{sec:step8}
In this step we put the pieces together. The Fourier transform of $U(\alpha,\cdot)$ is absolutely integrable over the plane, by the bounds of Step~3, so the Fourier inversion formula holds at every point. Writing the inversion integral in polar coordinates and expanding on each circle in the complete set $\varphi_n$ gives the theorem.
Let $\alpha,\alpha'\ge0$, $\alpha\neq\alpha'$ (so $\alpha\ne-\alpha'$), $s,t,\delta,\tau$ as above, $u=U(\alpha,\cdot)$, $\hat u_k(\theta)=\hat u(k\et)$. On the $\kappa$-plane, area $\dd\kappa=k\dd k\dd\theta$.

\begin{lemma}\label{lem:L1}
$\int_{\R^2}|\hat u|\dd\kappa\le2\pi\int_0^\infty kB(k)\dd k<\infty$.
\end{lemma}
\begin{proof}
$|\hat u|$ is continuous off $0$, so Tonelli in polar coordinates applies. By Lemma~\ref{lem:fourier}(d) the coefficients of $\hat u_k$ are $U_n(k)$, so $\int|\hat u_k|\dd\theta\le\sqrt{2\pi}\norm{\hat u_k}=\sqrt{2\pi}(\sum|U_n|^2)^{1/2}\le\sqrt{2\pi}\sum|U_n|$. By Corollary~\ref{cor:Un}, $|U_n|\le2\pi\sqrt{2\pi}g_n(s,t)$, and $2\pi\sum_ng_n\le B(k)$.
\end{proof}

\begin{lemma}\label{lem:termcont}
For fixed $\xi$, $k\mapsto U_n(k)\Psi_n(\xi;k)=\ip{P_n(p)\hat u_k}{f_{k,\xi}}$ is continuous; hence so is each term $\Psi_n(\xi)\Psi_n(\xi')\cc g_n(s,t)$ of~\eqref{eq:main}, and $\sum_n|\cdot|$ is measurable in $k$.
\end{lemma}
\begin{proof}
Lemma~\ref{lem:proj}, uniform continuity of $\hat u$ on closed annuli, continuity of $k\mapsto f_{k,\xi}$ in $L^2$; then Corollary~\ref{cor:Un}.
\end{proof}

\begin{lemma}\label{lem:inversion}
For every $\xi$: $U(\alpha,\xi)=(2\pi)^{-2}\int_0^\infty k\dd k\sum_nU_n(\alpha;k)\Psi_n(\xi;k)$, the series converging absolutely for each $k$.
\end{lemma}
\begin{proof}
$u\in L^2$ is continuous, and $\hat u\in L^1$ (Lemma~\ref{lem:L1}) and $\hat u\in L^2$ (Fact~\ref{F:inv}). So by Fact~\ref{F:inv}, $u=(2\pi)^{-2}\int\hat u\e^{\ii\kappa\cdot\xi}\dd\kappa$ almost everywhere. The right side is continuous in $\xi$ (Fact~\ref{F:planch}, applied to the $L^1$ function $\hat u$), so equality holds everywhere. Fubini in polar coordinates, then Parseval in polarised form: $\int\hat u_k\e^{\ii k\et\cdot\xi}\dd\theta=\ip{\hat u_k}{f_{k,\xi}}=\sum_nU_n\Psi_n(\xi)$.
\end{proof}

\begin{proof}[Proof of Theorem~\ref{thm:main}]
Insert Corollary~\ref{cor:Un} into Lemma~\ref{lem:inversion}: $(2\pi)^{-2}\cdot2\pi=1/(2\pi)$; restore $d$ by scaling. Absolute convergence: Proposition~\ref{prop:abs} and Lemma~\ref{lem:termcont}. Plate points: $\Psi_n\circ\iota_2=\sigma_n\Psi_n$ and $g_n(0,t)=0$ for $\sigma_n=-1$. Focal parabola: only the source needs (H) (Lemma~\ref{lem:local}); the right side is unchanged by exchanging $\mathbf r,\mathbf r'$ and conjugating, and the left side is real and symmetric, so either point may lie on the focal parabola (not both, since then $\alpha=\alpha'=0$). This proves~\eqref{eq:main} and~\eqref{eq:mainbound-k}, and by Proposition~\ref{prop:explicit} it proves Theorem~\ref{thm:main} in its explicit form~\eqref{eq:main-explicit}.
\end{proof}

\begin{remark}
Points on the same paraboloid ($\alpha=\alpha'$) are excluded; see Section~\ref{sec:open}. The bounds are uniform in $n$ and $\alpha$ but carry factors $k^{-1},k^{-2}$; this is harmless because $k$ is fixed in Steps 1 and 2, and the $k$-integral is controlled by Proposition~\ref{prop:abs}.
\end{remark}

\section{The transverse factors as products of Mathieu functions}\label{sec:constants}

The proof of Theorem~\ref{thm:main} uses the transverse factors only in the integral form~\eqref{eq:Psi}. For computation, and to connect with the separated solutions of v10, it is useful to know that each $\Psi_n$ is a product of an ordinary and a modified Mathieu function in elliptic coordinates of the auxiliary plane. Proposition~\ref{prop:explicit}(a) already gives one such product, with the radial Mathieu function of the first kind $\mathrm{Mc}^{(1)}_n$ or $\mathrm{Ms}^{(1)}_n$. This section gives the equivalent form with the modified Mathieu functions $\mathrm{Ce}_n$ and $\mathrm{Se}_n$, which is the form used in v10, with explicit constants for all four classes; by (\dlmf{28.22.E1}{28.22.1})--(\dlmf{28.22.E2}{28.22.2}) the two forms differ only by the joining factors of the DLMF. The even class is v10's Lemma~D.4~\cite{Musa2026}, which rests on McLachlan's integral equation~\cite[\S10.50, eq.~(13)]{McLachlan1947}; the other three rows follow, as we show, from McLachlan and from the DLMF.

\paragraph{Notation.} Put $h=\sqrt p=k/2$, so $q=p=h^2$ in DLMF notation. In this section only, let $\Theta_n$ denote the Mathieu function of mode $n$, that is, $\mathrm{ce}_N$ or $\mathrm{se}_N$ ($N$ the Fourier index of $n$), in DLMF normalisation, $\int_0^{2\pi}\Theta_n^2=\pi$, so $\varphi_n=\Theta_n/\sqrt\pi$. (We avoid the DLMF symbol $\mathrm{me}_\nu$, which DLMF \S\dlmf{28.12}{28.12} uses for a differently normalised function.) Its Fourier series is (DLMF \dlmf{28.4}{\S28.4}) $\mathrm{ce}_{2m}=\sum A_{2r}\cos2r\theta$, $\mathrm{ce}_{2m+1}=\sum A_{2r+1}\cos(2r+1)\theta$, $\mathrm{se}_{2m+1}=\sum B_{2r+1}\sin(2r+1)\theta$, $\mathrm{se}_{2m+2}=\sum B_{2r+2}\sin(2r+2)\theta$; we need only the lowest coefficients $A_0,A_1,B_1,B_2$. Use elliptic coordinates in the auxiliary plane,
\[
X=\ch\gamma\cos\eta,\qquad Y=\sh\gamma\sin\eta,\qquad \gamma\ge0,\ \eta\in[0,2\pi),
\]
(so $\eta=\pi/2-\beta$ in Arscott's angles). The \emph{modified Mathieu functions} are $\mathrm{Ce}_n(\gamma)=\mathrm{ce}_n(\ii\gamma,p)$ and $\mathrm{Se}_n(\gamma)=-\ii\,\mathrm{se}_n(\ii\gamma,p)$ (DLMF (\dlmf{28.20.E3}{28.20.3})--(\dlmf{28.20.E4}{28.20.4})). Equivalently, $\mathrm{Ce}_n$ is the solution of $w''-(a_n-2p\ch2\gamma)w=0$ (DLMF (\dlmf{28.20.E1}{28.20.1})) with $\mathrm{Ce}_n(0)=\mathrm{ce}_n(0)$, $\mathrm{Ce}_n'(0)=0$, and $\mathrm{Se}_n$ the solution with $\mathrm{Se}_n(0)=0$, $\mathrm{Se}_n'(0)=\mathrm{se}_n'(0)$. Both are real for real $\gamma$.

\begin{proposition}[product form]\label{prop:product}
For every $k>0$, every mode $n$, and all $\gamma\ge0$, $\eta\in\R$, the value $\Psi_n(\ch\gamma\cos\eta,\sh\gamma\sin\eta;k)$ equals
\begin{center}
\renewcommand{\arraystretch}{1.6}
\begin{tabular}{@{}ll@{}}
\toprule
class & $\Psi_n(\ch\gamma\cos\eta,\ \sh\gamma\sin\eta;\ k)$\\
\midrule
$\mathrm{ce}_{2m}$ & $\displaystyle 2\sqrt\pi\,A_0\,\frac{\mathrm{ce}_{2m}(\eta)\,\mathrm{Ce}_{2m}(\gamma)}{\mathrm{ce}_{2m}(0)\,\mathrm{ce}_{2m}(\pi/2)}$\\
$\mathrm{ce}_{2m+1}$ & $\displaystyle -2\ii\sqrt\pi\,hA_1\,\frac{\mathrm{ce}_{2m+1}(\eta)\,\mathrm{Ce}_{2m+1}(\gamma)}{\mathrm{ce}_{2m+1}(0)\,\mathrm{ce}_{2m+1}'(\pi/2)}$\\
$\mathrm{se}_{2m+1}$ & $\displaystyle 2\ii\sqrt\pi\,hB_1\,\frac{\mathrm{se}_{2m+1}(\eta)\,\mathrm{Se}_{2m+1}(\gamma)}{\mathrm{se}_{2m+1}'(0)\,\mathrm{se}_{2m+1}(\pi/2)}$\\
$\mathrm{se}_{2m+2}$ & $\displaystyle 2\sqrt\pi\,h^2B_2\,\frac{\mathrm{se}_{2m+2}(\eta)\,\mathrm{Se}_{2m+2}(\gamma)}{\mathrm{se}_{2m+2}'(0)\,\mathrm{se}_{2m+2}'(\pi/2)}$\\
\bottomrule
\end{tabular}
\end{center}
All denominators are non-zero. If $\Theta_n$ is replaced by $-\Theta_n$, each right side changes sign, as does $\Psi_n$, so the formula holds for either choice of sign.
\end{proposition}

\begin{proof}
Fix $k$ and $n$, write $a=a_n(p)$, $m=\Theta_n(\cdot;p)$ and $F(\eta,\gamma)=\Psi_n(\ch\gamma\cos\eta,\sh\gamma\sin\eta)$.

\emph{Step 1: two identities for the plane wave.} Let $w=\ch\gamma\cos t\cos\eta+\sh\gamma\sin t\sin\eta$, so that the plane wave in direction $t$ is $K=\e^{\ii k(X\cos t+Y\sin t)}=\e^{2\ii hw}$ (this is DLMF (\dlmf{28.28.E1}{28.28.1}), and McLachlan's $w$ in \S10.50). Then
\[
\text{(i)}\ (\partial_\eta^2-2p\cos2\eta)K=(\partial_t^2-2p\cos2t)K,\qquad \text{(ii)}\ (\partial_\gamma^2+\partial_\eta^2)K=-2p(\ch2\gamma-\cos2\eta)K .
\]
Indeed $w_{tt}=w_{\eta\eta}=-w$ and $w_{\gamma\gamma}=w$, so $\partial_t^2K=(-2\ii hw-4h^2w_t^2)K$, $\partial_\eta^2K=(-2\ii hw-4h^2w_\eta^2)K$ and $\partial_\gamma^2K=(2\ii hw-4h^2w_\gamma^2)K$. Expanding, the cross terms cancel in $w_t^2-w_\eta^2=\tfrac12(\cos2\eta-\cos2t)$ and in $w_\gamma^2+w_\eta^2=\tfrac12(\ch2\gamma-\cos2\eta)$; with $4h^2=2\cdot2p$ this gives (i) and (ii).

\emph{Step 2: $F(\cdot,\gamma)$ solves Mathieu's equation.} Since $F=\pi^{-1/2}\int_0^{2\pi}Km\dd t$ with a smooth integrand on a compact interval, we may differentiate under the integral. By (i) and two integrations by parts in $t$ (no boundary terms by periodicity), $(\partial_\eta^2-2p\cos2\eta)F=\pi^{-1/2}\int K(m''-2p\cos2t\,m)\dd t=-aF$.

\emph{Step 3: separation.} The $2\pi$-periodic solutions of $w''+(a_n-2p\cos2\eta)w=0$ are the multiples of $\Theta_n$: the reflection projections of Lemma~\ref{lem:spectral}(b) commute with $\dd^2/\dd\eta^2-2p\cos2\eta$, so each class component of a periodic solution is a solution in that class with the value $a_n$; by Lemma~\ref{lem:spectral}(d) and DLMF (\dlmf{28.2.E25}{28.2.25}) only the class of $n$ has this value, and within the class the eigenvalue is simple (Fact~\ref{F:SL}). Choosing $\eta_0$ with $m(\eta_0)\ne0$ and $c(\gamma)=F(\eta_0,\gamma)/m(\eta_0)$, we get $F(\eta,\gamma)=c(\gamma)m(\eta)$.

\emph{Step 4: the $\gamma$-equation.} Applying (ii) under the integral as in Step 2 and inserting $F=c\,m$ with $m''=-(a-2p\cos2\eta)m$, the $\cos2\eta$ terms cancel and $c''-(a-2p\ch2\gamma)c=0$, which is DLMF (\dlmf{28.20.E1}{28.20.1}). The substitution $t\mapsto-t$ shows that $F(\eta,-\gamma)=\Psi_n(X,-Y)$ equals $+F$ for the $\mathrm{ce}$ classes and $-F$ for the $\mathrm{se}$ classes, so $c$ is even or odd. An even solution is fixed by its value at $0$ and an odd one by its derivative at $0$, so $F=C_n\,m(\eta)\,\Upsilon_n(\gamma)$, with $\Upsilon_n=\mathrm{Ce}_N$ for the $\mathrm{ce}$ classes and $\Upsilon_n=\mathrm{Se}_N$ for the $\mathrm{se}$ classes, and a constant $C_n$.

\emph{Step 5: non-vanishing.} At each of $\theta=0$ and $\theta=\pi/2$, $\Theta_n$ is even or odd, so one of $\Theta_n,\Theta_n'$ vanishes there; if the other also vanished, uniqueness for the initial-value problem would give $\Theta_n\equiv0$. Hence the values in the denominators of the table are non-zero.

\emph{Step 6: the constants.} Compare Taylor data at the origin $X=Y=0$, which is $(\eta,\gamma)=(\pi/2,0)$. From the Fourier series, $\int_0^{2\pi}\Theta_n=2\pi A_0$ ($\mathrm{ce}_{2m}$), $\int\cos t\,\Theta_n=\pi A_1$ ($\mathrm{ce}_{2m+1}$), $\int\sin t\,\Theta_n=\pi B_1$ ($\mathrm{se}_{2m+1}$), $\int\sin2t\,\Theta_n=\pi B_2$ ($\mathrm{se}_{2m+2}$).
For $\mathrm{ce}_{2m}$: $\Psi_n(0,0)=\pi^{-1/2}\,2\pi A_0$, while the product form gives $C_n\mathrm{ce}(\pi/2)\mathrm{ce}(0)$.
For $\mathrm{ce}_{2m+1}$: on $\gamma=0$, $X=\cos\eta$, $Y=0$, so $\partial_\eta F(\pi/2,0)=-\partial_X\Psi_n(0,0)=-2\ii h\sqrt\pi A_1$, while the product form gives $C_n\mathrm{ce}'(\pi/2)\mathrm{ce}(0)$.
For $\mathrm{se}_{2m+1}$: $\partial_\gamma F(\pi/2,0)=\partial_Y\Psi_n(0,0)=2\ii h\sqrt\pi B_1$, while the product form gives $C_n\mathrm{se}(\pi/2)\mathrm{se}'(0)$.
For $\mathrm{se}_{2m+2}$: $\partial_\eta\partial_\gamma F(\pi/2,0)=-\partial_X\partial_Y\Psi_n(0,0)=2h^2\sqrt\pi B_2$, while the product form gives $C_n\mathrm{se}'(\pi/2)\mathrm{se}'(0)$.
Solving for $C_n$ gives the table.
\end{proof}

\begin{remark}[agreement with the literature]\label{rem:constants-lit}
The four rows agree with two independent sources. (a) DLMF (\dlmf{28.28.E2}{28.28.2})--(\dlmf{28.28.E3}{28.28.3}) give $\frac1{2\pi}\int_0^{2\pi}\e^{2\ii hw}\mathrm{ce}_n(t)\dd t=\ii^n\mathrm{ce}_n(\eta)\mathrm{Mc}^{(1)}_n(\gamma,h)$, and likewise for $\mathrm{se}$ with $\mathrm{Ms}^{(1)}_n$; combined with the expressions (\dlmf{28.22.E1}{28.22.1})--(\dlmf{28.22.E2}{28.22.2}) of $\mathrm{Mc}^{(1)}_n,\mathrm{Ms}^{(1)}_n$ through $\mathrm{Ce}_n,\mathrm{Se}_n$ and the joining factors (\dlmf{28.22.E5}{28.22.5})--(\dlmf{28.22.E8}{28.22.8}), they give all four rows, signs included. (b) McLachlan's integral equations~\cite[\S10.50, eqs.~(13)--(14)]{McLachlan1947}, with the constants of \S\S10.51--10.52 and the multipliers of Appendix~I, \S3, eqs.~(3)--(6), give the same four rows. In McLachlan's expression for the multiplier $p_{2n+1}$ there is a minus sign that is easy to misread; the limit $q\to0$ ($\mathrm{ce}_1\to\cos$) confirms the reading that agrees with our table.
\end{remark}

\begin{remark}[the separated form of the integrand]\label{rem:separated}
The constant $C_n$ is real for $\mathrm{ce}_{2m}$ and $\mathrm{se}_{2m+2}$ and purely imaginary for $\mathrm{ce}_{2m+1}$ and $\mathrm{se}_{2m+1}$. In every case
\[\Psi_n(\xi)\Psi_n(\xi')\cc=|C_n|^2\,\Theta_n(\eta)\Theta_n(\eta')\,\Upsilon_n(\gamma)\Upsilon_n(\gamma'),\]
so the integrand of~\eqref{eq:main} takes the separated form
\[
k\,|C_n|^2\,\Theta_n(\eta)\,\Theta_n(\eta')\,\Upsilon_n(\gamma)\,\Upsilon_n(\gamma')\,g_n(\alpha_<,\alpha_>;k),
\]
a product of one function of each of Arscott's three angles for each point; with~\eqref{eq:gexplicit} for $g_n$, it is the term of~\eqref{eq:main-explicit} written with $\mathrm{Ce}_n$, $\mathrm{Se}_n$ in place of $\mathrm{Mc}^{(1)}_n$, $\mathrm{Ms}^{(1)}_n$. This is the product form of the separated solutions of Laplace's equation in these coordinates (v10, Sec.~4; \cite[p.~48]{BKM}). The identity of Proposition~\ref{prop:product} holds at every point of the plane, including the focal segment $\gamma=0$, where the map $(\gamma,\eta)\mapsto(X,Y)$ is two-to-one.
\end{remark}

\section{The grounded paraboloid}\label{sec:grounded}

In this section we use Theorem~\ref{thm:main} to build the Green's function of the region outside a grounded conducting paraboloid, and its Poisson kernel. Physically, $\GD(\mathbf r,\mathbf r')$ is the potential at $\mathbf r$ of a unit point charge at $\mathbf r'$ (Gaussian units) in front of a grounded conductor filling the solid paraboloid; the Poisson kernel gives the potential due to a prescribed voltage on the conductor's surface.

\subsection{Setting and cited facts}
\begin{figure}[t]\centering
\includegraphics[width=0.95\textwidth]{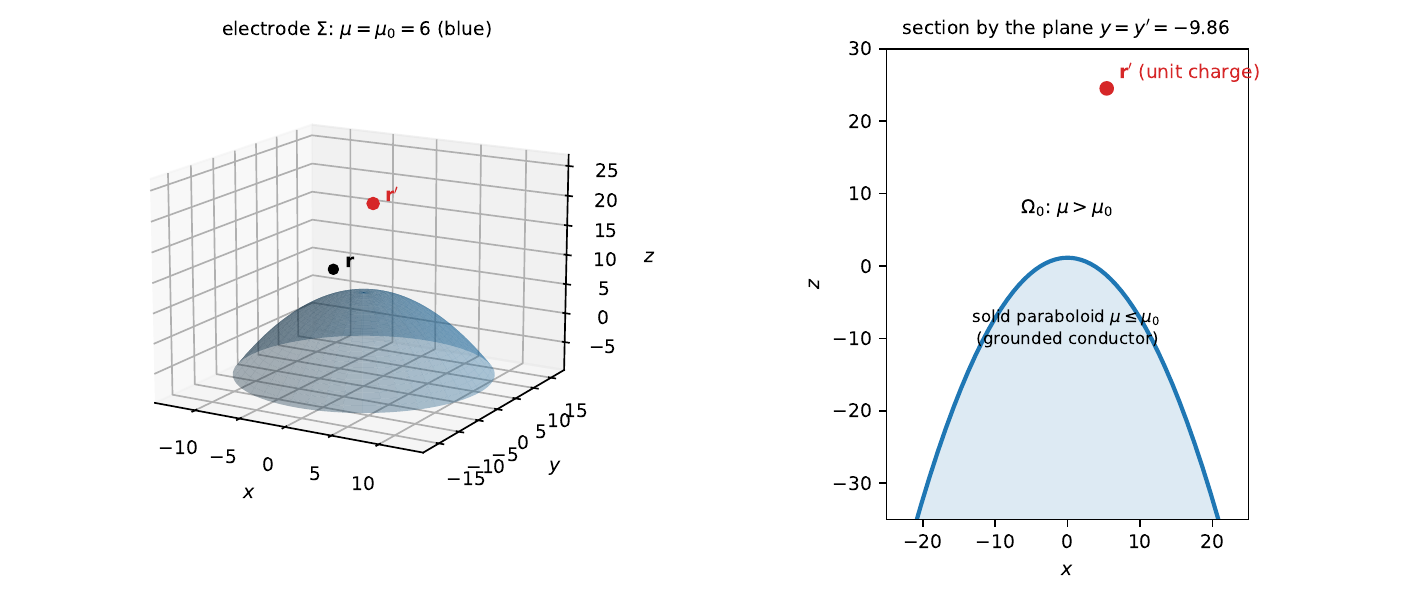}
\caption{The grounded paraboloid for $b=3$, $c=1$ and $\sh^2\alpha_0=1.5$ ($\mu_0=6$), the geometry of v10's worked example and of the numerical checks of Section~\ref{sec:numerics}, except as stated there. Left: part of the electrode $\Sigma$ (blue), the source point $\mathbf r'$ (red; whole-line coordinates $(\alpha_0+0.9,\,0.4,\,-0.7)$) and a field point $\mathbf r$ (black; $(\alpha_0+0.3,\,-0.8,\,0.6)$). Right: the section by the plane through $\mathbf r'$ parallel to $y=0$. The conductor fills the shaded solid paraboloid $\mu\le\mu_0$ and is held at potential zero; the region $\Omega_0$ is the space above it, where the charge sits.}\label{fig:grounded}
\end{figure}

Fix $\alpha_0>0$ and put $\mu_0=b+d\sh^2\alpha_0$. (The case $\alpha_0=0$, a grounded plate, is not covered here: the plate is a flat region with an edge on which the coordinates are not regular, and the proofs below use $\alpha_0>0$, for example through $u_n(\alpha_0)>0$, which fails for the odd classes at $\alpha_0=0$, and through the factor $1/\sh\alpha_0$ in Lemma~\ref{lem:C1}(c).) The \emph{electrode} is the paraboloid
\[
\Sigma=\Phi_d(\{\alpha_0\}\times\R^2)=\{\mu=\mu_0\},
\]
and the region is $\Omega_0=\Phi_d((\alpha_0,\infty)\times\R^2)=\{\mu>\mu_0\}$, the outside of the solid paraboloid $\mu\le\mu_0$; $\overline\Omega_0=\Omega_0\cup\Sigma$. The solid paraboloid has its vertex at $(0,0,\mu_0)$ and contains the plate; $\Omega_0$ contains the $z$-axis above the vertex (Figure~\ref{fig:grounded}). A point $\mathbf r\in\overline\Omega_0$ has whole-line coordinates $(\alpha,\xi)$ with $\alpha\ge\alpha_0$, and $\mathbf r'$ has $(\alpha',\xi')$; $R:=|\mathbf r-\mathbf r'|$.

Besides the results of Sections~\ref{sec:proofs} and~\ref{sec:constants}, we use the following facts.
\begin{description}
\item[(H1)] Axler, Bourdon and Ramey~\cite{ABR}: a harmonic function equals its average over every sphere whose closed ball lies in the domain (Theorem~1.4); a continuous function that equals, at each point, its average over spheres of radii tending to zero is harmonic (Theorem~1.24).
\item[(E1)] Uniqueness: \emph{if $h$ is bounded and harmonic in $\Omega_0$, continuous on $\overline\Omega_0$, and zero on $\Sigma$, then $h\equiv0$.} The solid paraboloid is not thin at infinity (``thick at infinity''): this is v10's Lemma~E.6, proved by Wiener's criterion. Thinness at infinity is defined by inversion in a sphere (Armitage and Gardiner~\cite[Thm~7.6.1, Cor.~7.6.3 and Def.~7.6.4]{AG2001}), which reduces it to thinness at a finite point, where Wiener's criterion applies~\cite[Thm~7.7.2]{AG2001}. Since $\Omega_0$ is unbounded and Greenian (as is every open subset of $\R^3$), it follows that the one-point set $\{\infty\}$ is negligible for $\Omega_0$~\cite[Thm~7.6.5(ii)]{AG2001}, that is, it has harmonic measure zero as seen from every point of $\Omega_0$~\cite[Def.~6.5.1]{AG2001}. Hence there is a superharmonic function $s\ge0$ on $\Omega_0$ with $s(\mathbf r)\to+\infty$ as $\mathbf r\to\infty$~\cite[Thm~6.5.2]{AG2001}. For each $\eta>0$ the functions $\pm h-\eta s$ are subharmonic, at most $0$ on $\Sigma$ and tend to $-\infty$ at infinity, so the maximum principle gives $\pm h\le\eta s$, and letting $\eta\to0$ gives $h\equiv0$. This is the argument of v10's Lemma~E.1~\cite[App.~E, pp.~61--70]{Musa2026}, which gives a self-contained proof for this region.
\item[(E-ex)] Existence: for continuous data on $\Sigma$ tending to $0$ at infinity there is a function $W$ harmonic in $\Omega_0$, continuous on $\overline\Omega_0$, equal to the data on $\Sigma$, and tending to $0$ at infinity. Take $W=H_f$, the Perron--Wiener--Brelot (PWB) solution of the Dirichlet problem on $\Omega_0$ with boundary function $f$ equal to the data on $\Sigma$ and $f(\infty)=0$: the common value of the infimum of the upper functions and the supremum of the lower functions~\cite[Defs~6.2.2, 6.2.3 and 6.2.6]{AG2001}. It exists because every continuous function on the boundary, including the point $\infty$, is resolutive~\cite[Thm~6.3.8]{AG2001}; this needs $\Omega_0$ to be Greenian, as is every open subset of $\R^3$. It takes the data continuously at each point of $\Sigma$ because every such point is regular~\cite[Def.~6.6.1]{AG2001}: a small closed ball inside the solid paraboloid touches $\Sigma$ only at that point~\cite[Thm~6.6.12]{AG2001}. It tends to $0$ at infinity because $\infty$ is a regular boundary point of every unbounded open set in $\R^N$, $N\ge3$~\cite[Thm~6.7.1]{AG2001}. It is bounded by the largest absolute value of the data, since $H_f(\mathbf r)=\int f\dd\mu_{\mathbf r}$ with a harmonic measure $\mu_{\mathbf r}$ of total mass $1$~\cite[Thm~6.4.1]{AG2001}. (Existence does not need the thickness of the solid paraboloid at infinity; uniqueness does.) v10 states this fact in the paragraph after Lemma~E.1.
\end{description}
In words, (E1) says that the Dirichlet problem outside the paraboloid has at most one bounded solution, and (E-ex) that a solution exists.

\subsection{The map near the electrode}
\begin{lemma}\label{lem:C0}
\begin{enumerate}
\item[(a)] $\Phi_d$ is a diffeomorphism of $(0,\infty)\times\R^2$ onto $\R^3\setminus\mathcal P_d$ (a smooth bijection with smooth inverse). It maps $(\alpha_0,\infty)\times\R^2$ onto $\Omega_0$ and $[\alpha_0,\infty)\times\R^2$ homeomorphically onto $\overline\Omega_0$.
\item[(b)] On $\Sigma$, $X=x/(2\sqrt{d(\mu_0-b)})$ and $Y=y/(2\sqrt{d(\mu_0-c)})$, which are v10's auxiliary variables~\cite[eq.~(41)]{Musa2026}.
\item[(c)] $\partial_\alpha\Phi_d$ is orthogonal to $\partial_X\Phi_d$ and $\partial_Y\Phi_d$, has length $h_\alpha=d\sqrt W$, and points into $\Omega_0$.
\item[(d)] For a function $F$ smooth near $\Sigma$, with $\partial_n$ the derivative along the unit normal pointing into $\Omega_0$ and $\dd S$ the area element of $\Sigma$:
\[
\partial_nF\,\dd S=2d\,\partial_\alpha(F\circ\Phi_d)\big|_{\alpha_0}\dd X\dd Y .
\]
\item[(e)] For $f$ smooth on an open subset of $\R^3\setminus\mathcal P_d$, $L(f\circ\Phi_d)=d^2W\,(\nabla^2f)\circ\Phi_d$, with $W>0$ for $\alpha>0$.
\end{enumerate}
\end{lemma}
\begin{proof}
(a) By Lemma~\ref{lem:fold}, $\tilde\Phi$ maps $(0,\infty)\times\R^2$ one-to-one onto $\R^3\setminus\mathcal P$, and by (S2) $\det D\tilde\Phi=2W\ge8\sh^2\alpha\ch^2\alpha>0$ there. A one-to-one smooth map with everywhere invertible derivative has a smooth inverse (Fact~\ref{F:ift}). Scaling and shifting transfer this to $\Phi_d$. Since $\mu=b+d\sh^2\alpha$ increases with $\alpha\ge0$, $\alpha>\alpha_0$ exactly when $\mu>\mu_0$; and the restriction of a homeomorphism to a closed subset is a homeomorphism onto its image.
(b) On $\alpha=\alpha_0$, $x=2d\sh\alpha_0X$ and $y=2d\ch\alpha_0Y$, and $d(\mu_0-b)=d^2\sh^2\alpha_0$, $d(\mu_0-c)=d^2\ch^2\alpha_0$.
(c) By direct (symbolic) computation, $\partial_\alpha\Phi_d\cdot\partial_X\Phi_d=\partial_\alpha\Phi_d\cdot\partial_Y\Phi_d=0$ and $|\partial_\alpha\Phi_d|^2=d^2W$; this is $h_\alpha^2=d^2BC$ of the metric tensor, because $BC=W$ identically. Increasing $\alpha$ increases $\mu$, so $\partial_\alpha\Phi_d$ points into $\Omega_0$.
(d) By (c), $\partial_\alpha(F\circ\Phi_d)=h_\alpha\partial_nF$. Also $\dd S=|\partial_X\Phi_d\times\partial_Y\Phi_d|\dd X\dd Y$, and since $\partial_\alpha\Phi_d$ is orthogonal to both factors, $|\partial_X\Phi_d\times\partial_Y\Phi_d|\,h_\alpha=|\det D\Phi_d|=2d^3W$. So $\partial_nF\,\dd S=(2d^3W/h_\alpha^2)\,\partial_\alpha(F\circ\Phi_d)\dd X\dd Y=2d\,\partial_\alpha(F\circ\Phi_d)\dd X\dd Y$.
(e) Apply (S2) to $f_d(\mathbf x)=f(d\mathbf x+(0,0,b))$, for which $\nabla^2f_d=d^2(\nabla^2f)(d\,\cdot+(0,0,b))$.
\end{proof}
In particular $\dd S=2d^2\sqrt W\dd X\dd Y$ on $\Sigma$.

\subsection{Radial functions for the grounded problem}
For a mode $n$, $k>0$ and $\alpha_0\le s\le t$ put
\[
R_n(t)=\frac{v_n(t)}{v_n(\alpha_0)},\]\[u_n^{\mathrm D}(s)=u_n(s)-\frac{u_n(\alpha_0)}{v_n(\alpha_0)}v_n(s),\qquad h_n(s,t)=\frac{g_n(\alpha_0,s)\,g_n(\alpha_0,t)}{g_n(\alpha_0,\alpha_0)},\]\[ g_n^{\mathrm D}=g_n-h_n .
\]
In words: $R_n$ is the decaying radial solution normalised to $1$ on the electrode; $u_n^{\mathrm D}$ is the radial solution that vanishes on the electrode; $g_n^{\mathrm D}$ is the radial Green's function with a Dirichlet condition at $\alpha_0$. None of them depends on the normalisation of $u_n,v_n$; $h_n$ is symmetric, and we use $h_n(\alpha,\alpha')$ in either order.

\begin{lemma}\label{lem:C1}
Fix $n$ and $k>0$.
\begin{enumerate}
\item[(a)] $g_n(\alpha_0,\alpha_0)>0$, $h_n(s,t)=g_n(\alpha_0,\alpha_0)R_n(s)R_n(t)$, and $g_n^{\mathrm D}(s,t)=u_n^{\mathrm D}(s)v_n(t)/W_n$.
\item[(b)] $u_n^{\mathrm D}$ solves $w''=Q_nw$ with $u_n^{\mathrm D}(\alpha_0)=0$ and $(u_n^{\mathrm D})'(\alpha_0)=W_n/v_n(\alpha_0)>0$; $u_n^{\mathrm D}$ and $(u_n^{\mathrm D})'$ are positive on $(\alpha_0,\infty)$, and $(u_n^{\mathrm D})'v_n\le W_n$ there. Hence $0\le g_n^{\mathrm D}\le g_n$, $g_n^{\mathrm D}(\alpha_0,t)=0$, and $\partial_sg_n^{\mathrm D}(s,t)|_{s=\alpha_0}=R_n(t)$.
\item[(c)] $0<R_n(t)\le\exp(-\int_{\alpha_0}^t\sqrt{Q_n})\le\exp(-[m_n(t-\alpha_0)+k(\ch t-\ch\alpha_0)]/\sqrt2)$, and
$0<h_n(s,t)\le\exp(-[m_n\mathcal A+k\mathcal C]/\sqrt2)/(k\sh\alpha_0)$, with $\mathcal A=s+t-2\alpha_0$, $\mathcal C=\ch s+\ch t-2\ch\alpha_0$.
\item[(d)] $g_n(s,t;k)$ is continuous in $(s,t,k)$ on $\{0\le s\le t\}\times(0,\infty)$; hence so are $R_n$, $h_n$ and $g_n^{\mathrm D}$ for $s,t\ge\alpha_0$.
\end{enumerate}
\end{lemma}
\begin{proof}
(a) $u_n(\alpha_0)>0$ since $\alpha_0>0$ (Lemma~\ref{lem:halfline}), and $v_n,W_n>0$. For $s\ge\alpha_0$, $g_n(\alpha_0,s)=u_n(\alpha_0)v_n(s)/W_n=g_n(\alpha_0,\alpha_0)R_n(s)$; the rest is algebra.
(b) The Wronskian of $u_n^{\mathrm D}$ with $v_n$ is $W_n$, and $u_n^{\mathrm D}(\alpha_0)=0$, which gives the slope at $\alpha_0$. Since $Q_n>0$ (Lemma~\ref{lem:Qpos}), a solution starting from $0$ with positive slope stays positive with increasing slope. From the Wronskian, $(u_n^{\mathrm D})'v_n=W_n+u_n^{\mathrm D}v_n'\le W_n$, because $v_n'<0$ (Lemma~\ref{lem:recessive}). The consequences follow from (a).
(c) $R_n(t)=\exp(-\int_{\alpha_0}^t(-v_n'/v_n))$, then Lemma~\ref{lem:riccati} and Lemma~\ref{lem:gbounds}(c) with $\psi=\pi/4$; and $g_n(\alpha_0,\alpha_0)\le1/(k\sh\alpha_0)$ by Lemma~\ref{lem:gbounds}(b).
(d) $Q_n(\alpha;k)=a_n(k^2/4)+(k^2/2)\ch2\alpha$ is continuous in $(\alpha,k)$, since $a_n$ is Lipschitz in $p$ (Lemma~\ref{lem:minmax}). Let $w_k$ solve $w''=Q_n(\cdot;k)w$ with initial data at $0$ independent of $k$. Then $z=w_k-w_{k_0}$ solves $z''=Q_n(\cdot;k)z+[Q_n(\cdot;k)-Q_n(\cdot;k_0)]w_{k_0}$ with zero initial data, and Gronwall's inequality on $[0,T]$ shows $w_k\to w_{k_0}$ uniformly with derivatives as $k\to k_0$; so $w$ is jointly continuous in $(\alpha,k)$. Apply this to the solutions $u_0$ (data $1,0$) and $u_1$ (data $0,1$), and use $v_n(t)=u_0(t)\int_t^\infty u_0^{-2}$ (Lemma~\ref{lem:recessive}(b)); by Lemma~\ref{lem:recessive}(a), $u_0(\tau;k)^{-2}\le\ch^{-2}(\sqrt{q_*}\tau)$ for $k$ near $k_0$, with some $q_*>0$, so $\int_t^\infty u_0^{-2}$ is jointly continuous by dominated convergence. For $\sigma_n=+1$, $u_n=u_0$ and $W_n=1$; for $\sigma_n=-1$, $u_n=u_1$ and $W_n=v_n(0)=\int_0^\infty u_0^{-2}>0$, continuous in $k$.
\end{proof}

\begin{lemma}[transverse products]\label{lem:C2}
For every $n$: (a) $\Psi_n(\xi;k)\Psi_n(\xi';k)\cc$ is real, symmetric under $\xi\leftrightarrow\xi'$, at most $2\pi$ in absolute value, and equal to $\Psi_n(\xi)\cc\Psi_n(\xi')$; (b) it is continuous in $(\xi,\xi',k)\in\R^2\times\R^2\times(0,\infty)$; (c) for fixed $k$, $\Psi_n$ is smooth with $P\Psi_n=-2p\Psi_n$ and $Q\Psi_n=-a_n\Psi_n$.
\end{lemma}
\begin{proof}
(a) $\varphi_n(\theta+\pi)=\varepsilon_n\varphi_n(\theta)$ with $\varepsilon_n=+1$ for $\mathrm{ce}_{2m},\mathrm{se}_{2m+2}$ and $-1$ for $\mathrm{ce}_{2m+1},\mathrm{se}_{2m+1}$ (DLMF \dlmf{28.2.T2}{Table~28.2.2}). Substituting $\theta\mapsto\theta+\pi$ in~\eqref{eq:Psi} gives $\Psi_n\cc=\varepsilon_n\Psi_n$, so $\Psi_n(\xi)\Psi_n(\xi')\cc=\varepsilon_n\Psi_n(\xi)\Psi_n(\xi')$, which is symmetric and equals its own conjugate. The bound is Lemma~\ref{lem:A}. (b) $\Psi_n(\xi)\Psi_n(\xi')\cc=\ip{P_n(p)f_{k,\xi'}}{f_{k,\xi}}$ with $f_{k,\xi}(\theta)=\e^{-\ii k\et\cdot\xi}$; use Lemma~\ref{lem:proj} and $|f_{k,\xi}-f_{k_0,\xi_0}|\le|k\xi-k_0\xi_0|$. (c) Section~\ref{sec:separation}.
\end{proof}

\subsection{The regular part and its harmonicity}
For $\mathbf r'\in\Omega_0$ and $\mathbf r\in\overline\Omega_0$ define
\begin{equation}\label{eq:H}
H(\mathbf r,\mathbf r')=\frac1{2\pi d}\int_0^\infty k\dd k\sum_n\Psi_n(\xi;k)\Psi_n(\xi';k)\cc\,h_n(\alpha,\alpha';k).
\end{equation}
This will be the potential of the charge induced on the electrode.

\begin{lemma}[convergence and bounds]\label{lem:C3}
Fix $\mathbf r'\in\Omega_0$. For every $\mathbf r\in\overline\Omega_0$ and $k>0$,
\[
\sum_n|\Psi_n\Psi_n'{}\cc h_n(\alpha,\alpha')|\le B_H(k):=\frac{2\pi\coth(\mathcal A/2\sqrt2)\,\e^{-k\mathcal C/\sqrt2}}{k\sh\alpha_0},\]
where
\[\mathcal A=\alpha+\alpha'-2\alpha_0,\qquad \mathcal C=\ch\alpha+\ch\alpha'-2\ch\alpha_0,
\]
and $|H(\mathbf r,\mathbf r')|\le M(\alpha'):=\sqrt2\coth\bigl((\alpha'-\alpha_0)/2\sqrt2\bigr)/[d\sh\alpha_0(\ch\alpha'-\ch\alpha_0)]$ for all $\mathbf r\in\overline\Omega_0$. The $k$-integrand is real and jointly continuous on $\overline\Omega_0\times(0,\infty)$; $H(\cdot,\mathbf r')$ is real and continuous on $\overline\Omega_0$; and $H(\mathbf r,\mathbf r')=H(\mathbf r',\mathbf r)$.
\end{lemma}
\begin{proof}
Termwise, $|\Psi_n\Psi_n'{}\cc|\le2\pi$ times Lemma~\ref{lem:C1}(c). Summing over $n$, with Fourier index $0$ occurring once and each $m\ge1$ twice, $\sum_n\e^{-m_n\mathcal A/\sqrt2}=\coth(\mathcal A/2\sqrt2)$; and $\int_0^\infty k\cdot k^{-1}\e^{-ck}\dd k=1/c$. Since $\mathcal A\ge\alpha'-\alpha_0>0$ and $\mathcal C\ge\ch\alpha'-\ch\alpha_0>0$, the bounds hold uniformly in $\mathbf r$. On $\overline\Omega_0\times[k_1,k_2]$ the $n$-th term is bounded by $2\pi\e^{-m_n(\alpha'-\alpha_0)/\sqrt2}/(k_1\sh\alpha_0)$, a summable bound, so the series converges uniformly and the integrand is jointly continuous (Lemmas~\ref{lem:C0}(a), \ref{lem:C1}(d), \ref{lem:C2}(b)). Dominated convergence gives continuity of $H$. Reality and symmetry hold termwise.
\end{proof}

\begin{lemma}[separated solutions are harmonic]\label{lem:C4}
For each $n$, $k>0$ and any solution $w$ of $w''=Q_nw$ on $(0,\infty)$, the function $\mathbf r\mapsto\Psi_n(\xi;k)w(\alpha)$, $\mathbf r=\Phi_d(\alpha,\xi)$, is smooth and harmonic on $\R^3\setminus\mathcal P_d$.
\end{lemma}
\begin{proof}
By Lemma~\ref{lem:C2}(c), $L(w\Psi_n)=(w''-2p\ch2\alpha\,w-a_nw)\Psi_n=(w''-Q_nw)\Psi_n=0$. The function $(w\Psi_n)\circ\Phi_d^{-1}$ is smooth on $\R^3\setminus\mathcal P_d$ (Lemma~\ref{lem:C0}(a)), and by Lemma~\ref{lem:C0}(e) its Laplacian is $L(w\Psi_n)/(d^2W)=0$.
\end{proof}

\begin{lemma}[$H$ is harmonic, also at $\mathbf r=\mathbf r'$]\label{lem:C5}
For fixed $\mathbf r'\in\Omega_0$, $\mathbf r\mapsto H(\mathbf r,\mathbf r')$ is harmonic in $\Omega_0$; by symmetry the same holds in $\mathbf r'$.
\end{lemma}
\begin{proof}
$H$ is continuous (Lemma~\ref{lem:C3}). Let $\mathbf r_0\in\Omega_0$ and let $S$ be a sphere about $\mathbf r_0$ whose closed ball lies in $\Omega_0$. The bound of Lemma~\ref{lem:C3} is uniform in $\mathbf r$, so by Fubini the average of $H$ over $S$ is $\frac1{2\pi d}\int k\dd k\sum_n(\text{average over }S\text{ of term }n)$. Each term is a constant times $\Psi_n(\xi)R_n(\alpha)$, harmonic near the closed ball (Lemma~\ref{lem:C4}), so its average equals its value at $\mathbf r_0$ (H1). Hence $H$ has the mean-value property for small spheres and is harmonic (H1). Nothing in the bound depends on $|\mathbf r-\mathbf r'|$, so $\mathbf r_0=\mathbf r'$ is not special.
\end{proof}

\subsection{The Dirichlet Green's function}
For $\mathbf r'\in\Omega_0$ and $\mathbf r\in\overline\Omega_0\setminus\{\mathbf r'\}$ define
\[
\GD(\mathbf r,\mathbf r')=\frac1{|\mathbf r-\mathbf r'|}-H(\mathbf r,\mathbf r').
\]

\begin{theorem}[Green's function of the grounded paraboloid]\label{thm:GD}
Fix $\mathbf r'\in\Omega_0$.
\begin{enumerate}
\item[(a)] $\GD(\cdot,\mathbf r')$ is harmonic in $\Omega_0\setminus\{\mathbf r'\}$, and $\GD-1/|\mathbf r-\mathbf r'|=-H$ is harmonic in all of $\Omega_0$.
\item[(b)] $\GD(\cdot,\mathbf r')$ is continuous on $\overline\Omega_0\setminus\{\mathbf r'\}$ and vanishes on $\Sigma$.
\item[(c)] $|\GD|\le1/|\mathbf r-\mathbf r'|+M(\alpha')$, and $\GD(\mathbf r,\mathbf r')\to0$ as $|\mathbf r|\to\infty$ in $\overline\Omega_0$.
\item[(d)] (Mode form.) If $\alpha\neq\alpha'$, then
\[
\GD(\mathbf r,\mathbf r')=\frac1{2\pi d}\int_0^\infty k\dd k\sum_n\Psi_n(\xi)\Psi_n(\xi')\cc\,g_n^{\mathrm D}(\alpha_<,\alpha_>),
\]
absolutely convergent.
\item[(e)] $\GD(\mathbf r,\mathbf r')=\GD(\mathbf r',\mathbf r)$ for $\mathbf r\ne\mathbf r'$ in $\Omega_0$.
\item[(f)] (Uniqueness.) If $G$ is defined on $\overline\Omega_0\setminus\{\mathbf r'\}$, $G-1/|\mathbf r-\mathbf r'|$ extends to a harmonic function on $\Omega_0$, $G$ is continuous on $\overline\Omega_0\setminus\{\mathbf r'\}$ and zero on $\Sigma$, and $G$ is bounded outside some ball about $\mathbf r'$, then $G=\GD(\cdot,\mathbf r')$.
\item[(g)] (Positivity.) $\GD(\mathbf r,\mathbf r')>0$ for $\mathbf r\in\Omega_0\setminus\{\mathbf r'\}$.
\end{enumerate}
\end{theorem}
\begin{proof}
(a) Lemma~\ref{lem:C5}. (b) Continuity is Lemma~\ref{lem:C3}. On $\Sigma$, $\alpha=\alpha_0<\alpha'$, so $h_n(\alpha_0,\alpha')=g_n(\alpha_0,\alpha')$ by Lemma~\ref{lem:C1}(a), and $H(\mathbf r,\mathbf r')$ is exactly the right side of~\eqref{eq:main}, which applies because $\alpha_0\ne\alpha'$ and $\mathbf r'$ is not on the focal parabola ($\alpha'>0$). Hence $H=1/|\mathbf r-\mathbf r'|$ on $\Sigma$.
(c) The bound is Lemma~\ref{lem:C3}. For the limit, the data $1/|\mathbf r-\mathbf r'|$ on $\Sigma$ are continuous and tend to $0$ at infinity, so (E-ex) gives a bounded harmonic $W$ with these data and $W\to0$ at infinity; $H-W$ is bounded, harmonic in $\Omega_0$, continuous on $\overline\Omega_0$ and zero on $\Sigma$, so $H=W$ by (E1). Hence $H\to0$ and $\GD\to0$ at infinity.
(d) Subtract the definition~\eqref{eq:H} of $H$ from~\eqref{eq:main} term by term (both converge absolutely) and use $g_n^{\mathrm D}=g_n-h_n$.
(e) Both terms are symmetric.
(f) The difference $D=(G-1/R)-(\GD-1/R)$, with both brackets extended harmonically to $\mathbf r'$, is harmonic in $\Omega_0$, continuous on $\overline\Omega_0$, zero on $\Sigma$, and bounded (outside the ball by hypothesis and (c); inside by continuity on a compact set). By (E1), $D\equiv0$.
(g) Let $u=\GD(\cdot,\mathbf r')$. Then $u\to+\infty$ at $\mathbf r'$ ($H$ is bounded), $u\to0$ at infinity, and $u=0$ on $\Sigma$. Suppose $u(\mathbf r_1)<0$ for some $\mathbf r_1$, and let $m=u(\mathbf r_1)/2$. The set $\{\mathbf r\in\overline\Omega_0\setminus\{\mathbf r'\}:u(\mathbf r)\le m\}$ is compact and lies in $\Omega_0\setminus\{\mathbf r'\}$: it is bounded because $u\to0$ at infinity, it stays away from $\Sigma$ and from $\mathbf r'$ because $u$ is continuous on $\overline\Omega_0\setminus\{\mathbf r'\}$ with $u=0>m$ on $\Sigma$ and $u\to+\infty$ at $\mathbf r'$, and it is closed; so $u$ attains there a minimum $m_*<0$, which is its minimum over all of $\overline\Omega_0\setminus\{\mathbf r'\}$. The set where $u=m_*$ is closed and nonempty, and it is open by the mean-value property (H1). Since $\Omega_0\setminus\{\mathbf r'\}$ is connected ($\Omega_0$ is the image of the convex set $(\alpha_0,\infty)\times\R^2$ under the continuous map $\Phi_d$, and removing a point from a connected open subset of $\R^3$ leaves it connected), $u\equiv m_*$, which contradicts $u\to+\infty$ at $\mathbf r'$. So $u\ge0$, and the same argument with $m_*=0$ excludes a zero in $\Omega_0\setminus\{\mathbf r'\}$.
\end{proof}

\subsection{The normal derivative and the Poisson kernel}
\begin{lemma}\label{lem:C8}
Fix $\mathbf r'\in\Omega_0$ and $\xi\in\R^2$. The one-sided derivative
\[
\partial_\alpha^+\GD\big|_{\alpha_0}:=\lim_{\alpha\downarrow\alpha_0}\frac{\GD(\Phi_d(\alpha,\xi),\mathbf r')}{\alpha-\alpha_0}
\]
exists and equals $\frac1{2\pi d}\int_0^\infty k\dd k\sum_n\Psi_n(\xi)\Psi_n(\xi')\cc R_n(\alpha')$, absolutely convergent, with
\[
\sum_n|\Psi_n\Psi_n'{}\cc R_n(\alpha')|\le2\pi\coth\Bigl(\frac{\alpha'-\alpha_0}{2\sqrt2}\Bigr)\e^{-k(\ch\alpha'-\ch\alpha_0)/\sqrt2}.
\]
Define the \emph{Poisson kernel}
\begin{equation}\label{eq:K}
K(\xi;\mathbf r')=\frac d{2\pi}\,\partial_\alpha^+\GD\big|_{\alpha_0}=\frac1{4\pi^2}\int_0^\infty k\dd k\sum_n\Psi_n(\xi)\Psi_n(\xi')\cc R_n(\alpha').
\end{equation}
Then $K\ge0$; $K$ is continuous in $\xi$ and harmonic in $\mathbf r'\in\Omega_0$;
\[
0\le K\le\frac{\coth((\alpha'-\alpha_0)/2\sqrt2)}{\pi(\ch\alpha'-\ch\alpha_0)^2};
\]
and $K\dd X\dd Y=\frac1{4\pi}\,\partial_n\GD\,\dd S$, with $\partial_n=h_\alpha^{-1}\partial_\alpha^+$ the derivative along the normal into $\Omega_0$.
\end{lemma}
\begin{proof}
Let $\alpha_0<\alpha\le\alpha_1:=(\alpha_0+\alpha')/2$. By Theorem~\ref{thm:GD}(b),(d), $\GD/(\alpha-\alpha_0)$ is the mode integral with radial factor $[u_n^{\mathrm D}(\alpha)/(\alpha-\alpha_0)]\,v_n(\alpha')/W_n$. Since $u_n^{\mathrm D}(\alpha_0)=0$ and $(u_n^{\mathrm D})'$ is increasing, the quotient $u_n^{\mathrm D}(\alpha)/(\alpha-\alpha_0)$ is at most $(u_n^{\mathrm D})'(\alpha)$, and by Lemma~\ref{lem:C1}(b) the radial factor is at most $v_n(\alpha')/v_n(\alpha_1)\le\exp(-[m_n(\alpha'-\alpha_1)+k(\ch\alpha'-\ch\alpha_1)]/\sqrt2)$. This gives a bound independent of $\alpha$ and integrable against $k\dd k$ after summing over $n$. As $\alpha\downarrow\alpha_0$ each term tends to $\Psi_n\Psi_n'{}\cc R_n(\alpha')$, and dominated convergence gives the formula. The bound is Lemma~\ref{lem:C1}(c) at $t=\alpha'$ with the same sum over $n$; $\int_0^\infty k\e^{-ck}\dd k=1/c^2$.
$K\ge0$ because $\GD\ge0$ in $\Omega_0$ and $\GD=0$ on $\Sigma$. Continuity in $\xi$ follows by dominated convergence. Harmonicity in $\mathbf r'$ follows as in Lemma~\ref{lem:C5}: each term is a constant times $\Psi_n(\xi')\cc R_n(\alpha')$, harmonic by Lemma~\ref{lem:C4}, with bounds uniform on closed balls in $\Omega_0$. The last statement is Lemma~\ref{lem:C0}(d): $(1/4\pi)\cdot2d\cdot[1/(2\pi d)]=1/(4\pi^2)$.
\end{proof}

The radial factor of the Poisson kernel is $R_n(\alpha')=v_n(\alpha')/v_n(\alpha_0)$: the solution of the radial equation that decays at infinity and equals $1$ on the electrode. For the even class this is v10's $R_{2n}(\alpha',p)=\mathrm{Fek}_{2n}(\alpha',-p)/\mathrm{Fek}_{2n}(\alpha_0,-p)$~\cite[eq.~(40)]{Musa2026}: v10 uses the same radial equation and the decaying solution normalised to $1$ at $\alpha_0$, and by Lemma~\ref{lem:recessive}(d) the two coincide.

\begin{figure}[t]\centering
\includegraphics[width=\textwidth]{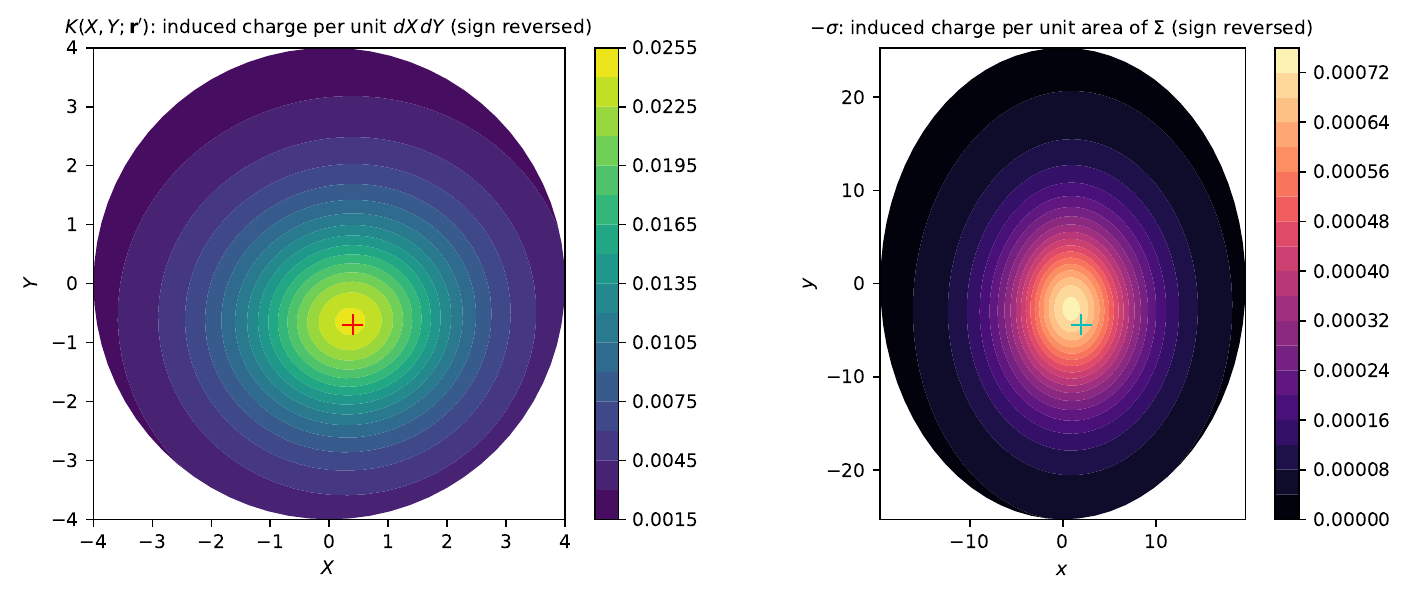}
\caption{The charge induced on the grounded paraboloid of Figure~\ref{fig:grounded} by a unit point charge at $\mathbf r'$ (whole-line coordinates $(\alpha_0+0.9,\,0.4,\,-0.7)$), computed from the mode formula~\eqref{eq:K} with all four Mathieu classes. Left: the Poisson kernel $K(X,Y;\mathbf r')$ over the disc $X^2+Y^2\le16$ of the auxiliary plane; $-K\dd X\dd Y$ is the induced charge on the corresponding patch of the electrode. Right: the same charge per unit area of the electrode, $-\sigma=K/(2d^2\sqrt W)$, drawn over the physical coordinates $(x,y)$ of the electrode (the disc becomes an ellipse). The crosses mark the point of $\Sigma$ with the same $(X,Y)$ as the source. The Poisson kernel $K$ is largest near the point of $\Sigma$ with the same auxiliary coordinates as the source (on the grid, at $(X,Y)=(0.35,-0.61)$), while $-\sigma$ is largest at $(X,Y)=(0.21,-0.45)$, closer to the vertex. In the physical coordinates $(x,y)$ of the right panel, these two grid points are $(x,y)=(1.71,-3.83)$ for $K$ and $(x,y)=(1.04,-2.87)$ for $-\sigma$: since $-\sigma=K/(2d^2\sqrt W)$ and $\sqrt W$ grows with the distance from $X=Y=0$, dividing by it moves the peak toward the vertex. Both fall off slowly with distance. Over the plotted disc, $K$ ranges from $1.9\times10^{-3}$ to $2.4\times10^{-2}$ (the bound of Lemma~\ref{lem:C8} is $0.27$), and its integral over the disc is $0.371$; the integral over the whole plane is exactly $1$ (Theorem~\ref{thm:charge}), so most of the induced charge lies outside the plotted region. Script: \texttt{figs/fig4\_poisson\_kernel.py}.}\label{fig:kernel}
\end{figure}

\paragraph{Induced charge.} The charge density induced on the electrode by a unit charge at $\mathbf r'$ is $\sigma=-(1/4\pi)\partial_n\GD$ (Gaussian units; this $\sigma$ is unrelated to the parity sign $\sigma_n$ of the modes; $\partial_n$ points into $\Omega_0$, away from the conductor). By Lemma~\ref{lem:C8}, the induced charge on the patch of $\Sigma$ above $\dd X\dd Y$ is $\sigma\dd S=-K\dd X\dd Y$. So $K$ is the induced charge per unit area of the auxiliary plane, with the sign reversed. Figure~\ref{fig:kernel} shows it for one source point.

\subsection{The Poisson integral}
For data $f\in L^1(\R^2)$ on the electrode, written in the variables $(X,Y)$, put $\hat f(\kappa)=\int f(\xi)\e^{-\ii\kappa\cdot\xi}\dd\xi$, $\hat f_k(\theta)=\hat f(k\et)$ and
\[
F_n(k)=\int_{\R^2}f(\xi)\Psi_n(\xi;k)\cc\dd\xi=\int_0^{2\pi}\varphi_n(\theta)\hat f_k(\theta)\dd\theta .
\]

\begin{lemma}[Poisson integral as a mode integral]\label{lem:C9}
For $f\in L^1(\R^2)$ and $\mathbf r'\in\Omega_0$,
\[
\mathcal P[f](\mathbf r'):=\int_{\R^2}f(\xi)K(\xi;\mathbf r')\dd\xi=\frac1{4\pi^2}\int_0^\infty k\dd k\sum_nF_n(k)\,\Psi_n(\xi';k)\,R_n(\alpha';k),
\]
absolutely convergent; $|F_n|\le\sqrt{2\pi}\norm f_1$; and $\mathcal P[f]$ is harmonic in $\Omega_0$. If $f$ is even in $X$ and in $Y$, only the class $\mathrm{ce}_{2m}$ contributes, and the integrand is that of v10's representation~(43)~\cite[eq.~(43) and App.~E]{Musa2026}, term by term.
\end{lemma}
\begin{proof}
The triple integral over $(\xi,k,n)$ of $|f|\,k\,|\Psi_n\Psi_n'{}\cc R_n|$ is $\norm f_1$ times the integral over $k$ of the bound in Lemma~\ref{lem:C8}, which is finite, so Fubini allows integrating in $\xi$ first; by Lemma~\ref{lem:C2}(a), $\Psi_n(\xi)\Psi_n(\xi')\cc=\Psi_n(\xi)\cc\Psi_n(\xi')$. Harmonicity follows as in Lemma~\ref{lem:C5}. For even data, $\hat f_k(\theta)$ is invariant under $\theta\mapsto-\theta$ and $\theta\mapsto\theta+\pi$, so $F_n=0$ for the $\mathrm{se}$ classes (odd in $\theta$) and for $\mathrm{ce}_{2m+1}$ (antiperiodic under $\theta\mapsto\theta+\pi$). For $\mathrm{ce}_{2m}$, $\varphi_n=\mathrm{ce}_{2m}/\sqrt\pi$, and in v10's notation $F_n=g_m/\sqrt\pi$ and $\Psi_n(\xi')=2\sqrt\pi\,S_m$, while $R_n$ is v10's radial factor $R_{2m}$ (Lemma~\ref{lem:C8}); so $(k/4\pi^2)F_n\Psi_n(\xi')R_n=(k/4\pi^2)\cdot2g_mS_mR_{2m}$, which is the $m$-th term of the integrand of v10's (43) as written in its Appendix~E.
\end{proof}

This recovers v10's Proposition~E.3(a) (harmonicity of (43) for even data) and extends it to data without symmetry, where the other three classes enter with the same radial factor $R_n$.

Let $\mathcal D$ be the set of continuous $f\in L^1(\R^2)$ with $N(f):=\int_0^\infty k\,\norm{\hat f_k}\dd k<\infty$, where $\norm\cdot$ is the norm of $L^2(0,2\pi)$. This is v10's condition (H$_b$) without the symmetry assumption. It contains every smooth $f$ of bounded support.

\begin{lemma}[the bounded solution, data in $\mathcal D$]\label{lem:C10}
Let $f\in\mathcal D$, and let $V=\mathcal P[f]$ in $\Omega_0$ and $V=f$ on $\Sigma$. Then $V$ is the mode integral of Lemma~\ref{lem:C9} on all of $\overline\Omega_0$ (with $R_n=1$ on $\Sigma$), absolutely convergent; $V$ is continuous on $\overline\Omega_0$, harmonic in $\Omega_0$, $|V|\le N(f)/(2\sqrt2\,\pi^{3/2})$, and $V$ is the solution of (E-ex) with data $f$.
\end{lemma}
\begin{proof}
By Cauchy--Schwarz in $n$ and Parseval on the circle (Lemma~\ref{lem:spectral}(a)), with $0<R_n\le1$, $\sum_n|F_n\Psi_n(\xi')R_n|\le\norm{\hat f_k}\,\norm{f_{k,\xi'}}=\sqrt{2\pi}\norm{\hat f_k}$; multiplying by $k/4\pi^2$ and integrating gives the bound. Each term is continuous on $\overline\Omega_0$, the tail of the sum over $n$ is bounded by $\sqrt{2\pi}(\sum_{n>N}|F_n|^2)^{1/2}$ uniformly in $\mathbf r'$, and $k\mapsto F_n\Psi_n(\xi')$ is continuous (Lemma~\ref{lem:proj}); dominated convergence gives continuity of the mode integral on $\overline\Omega_0$. On $\Sigma$, $\sum_nF_n\Psi_n(\xi')=\ip{\hat f_k}{f_{k,\xi'}}=\int_0^{2\pi}\hat f(k\et)\e^{\ii k\et\cdot\xi'}\dd\theta$ (Parseval, polarised), and $\hat f\in L^1(\R^2)$ because $\int|\hat f|\le\sqrt{2\pi}N(f)$; so the mode integral on $\Sigma$ is $(2\pi)^{-2}\int\hat f(\kappa)\e^{\ii\kappa\cdot\xi'}\dd\kappa=f(\xi')$ by Fourier inversion. Finally, $f\to0$ at infinity (Riemann--Lebesgue, applied to the inverse transform), (E-ex) gives a solution $W$, and $V-W$ is bounded, harmonic, continuous on $\overline\Omega_0$ and zero on $\Sigma$, so $V=W$ by (E1).
\end{proof}

\begin{theorem}[Poisson representation]\label{thm:poisson}
Let $C_0$ be the continuous functions on $\R^2$ that tend to $0$ at infinity, and for $f\in C_0$ let $W_f$ be the solution of (E-ex) with data $f$. Then:
\begin{enumerate}
\item[(a)] (Maximum principle in the bounded class.) If $h$ is bounded and harmonic in $\Omega_0$, continuous on $\overline\Omega_0$, and $h\le\varepsilon$ on $\Sigma$, then $h\le\varepsilon$ in $\Omega_0$. In particular $\sup|W_f-W_g|\le\sup|f-g|$.
\item[(b)] $\int_{\R^2}K(\xi;\mathbf r')\dd\xi\le1$ for every $\mathbf r'\in\Omega_0$.
\item[(c)] For every $f\in C_0$ and $\mathbf r'\in\Omega_0$,
\[
W_f(\mathbf r')=\int_{\R^2}f(\xi)K(\xi;\mathbf r')\dd\xi=\frac1{4\pi}\int_\Sigma f\,\partial_n\GD(\cdot,\mathbf r')\dd S .
\]
\end{enumerate}
\end{theorem}
\begin{proof}
(a) The argument adapts v10's proof of (E1), not only its statement; we apply it to $h-\varepsilon$: with the superharmonic function $s\ge0$ of (E1), which tends to $+\infty$ at infinity~\cite[Thm~6.5.2]{AG2001} and is also the function used in v10's proof, $h-\varepsilon-\eta s$ is subharmonic for each $\eta>0$, at most $0$ on $\Sigma$, and tends to $-\infty$ at infinity; the maximum principle gives $h-\varepsilon\le\eta s$; letting $\eta\to0$ on the dense set where $s<\infty$ and using continuity gives $h\le\varepsilon$. Apply this to $\pm(W_f-W_g)$.
(b) Let $\chi$ be smooth, radial, non-increasing in $|\xi|$, with $\chi=1$ for $|\xi|\le1$ and $\chi=0$ for $|\xi|\ge2$, and $f_j(\xi)=\chi(\xi/j)$. Then $f_j\in\mathcal D$, $0\le f_j\le1$, and $f_j$ increases to $1$. By Lemma~\ref{lem:C10}, $\mathcal P[f_j]=W_{f_j}\le1$ by (a). Since $K\ge0$, monotone convergence gives $\int K\le1$.
(c) By (b), $|\mathcal P[f]|\le\sup|f|$ for bounded $f$. Choose smooth $f_j$ of bounded support with $\sup|f-f_j|\to0$. Then $W_{f_j}=\mathcal P[f_j]$ (Lemma~\ref{lem:C10}), $W_{f_j}\to W_f$ uniformly by (a), and $\mathcal P[f_j]\to\mathcal P[f]$. The last form is Lemma~\ref{lem:C8}.
\end{proof}

So the Green representation $V(\mathbf r')=(1/4\pi)\int_\Sigma f\,\partial_n\GD\dd S$ holds for the bounded solution with any continuous data tending to $0$ at infinity, with no symmetry assumption; for even data in v10's class it is v10's~(43). This recovers and extends v10's Proposition~E.3(a),(b). As a check, the Poisson integral of the Gaussian data of v10's worked example reproduces v10's Table~3 (Section~\ref{sec:numerics}).

\subsection{Total induced charge}
\begin{theorem}[the induced charge is $-1$]\label{thm:charge}
For every $\mathbf r'\in\Omega_0$, $\int_{\R^2}K(\xi;\mathbf r')\dd\xi=1$. Equivalently, the total charge induced on the grounded paraboloid by a unit point charge at $\mathbf r'$ is $-1$.
\end{theorem}
\begin{proof}
With $f_j$ as in the proof of Theorem~\ref{thm:poisson}(b), $W_{f_j}=\int f_jK\dd\xi$, $0\le W_{f_j}\le1$, and $W_{f_j}$ increases with $j$ because $f_j$ increases and $K\ge0$. Let $u=\lim_jW_{f_j}=\int K\dd\xi$ (monotone convergence), so $0\le u\le1$.
\emph{$u$ is harmonic.} An increasing sequence of harmonic functions on a connected open set either tends to $+\infty$ everywhere or converges, uniformly on compact subsets, to a harmonic function (Harnack's principle~\cite[Thm~3.8, p.~49]{ABR}). The first case is excluded because $u\le1$; $\Omega_0$ is connected, being the image of $(\alpha_0,\infty)\times\R^2$.
\emph{$u\to1$ at every point of $\Sigma$.} Let $\mathbf p_0=\Phi_d(\alpha_0,\xi_0)\in\Sigma$ and $j>|\xi_0|$, so $f_j(\xi_0)=1$. Since $W_{f_j}$ is continuous on $\overline\Omega_0$ with boundary values $f_j$, $W_{f_j}(\mathbf r)\to1$ as $\mathbf r\to\mathbf p_0$; and $W_{f_j}\le u\le1$. So $u(\mathbf r)\to1$, and $u$, extended by $1$ on $\Sigma$, is continuous on $\overline\Omega_0$.
\emph{Conclusion.} $1-u$ is bounded, harmonic in $\Omega_0$, continuous on $\overline\Omega_0$ and zero on $\Sigma$, so $1-u\equiv0$ by (E1). The induced charge is $\int_\Sigma\sigma\dd S=-\int K\dd\xi=-1$.
\end{proof}
The approach to $1$ is slow, so a truncated numerical integral of $K$ cannot show the total mass $1$ in practice. For example, the Poisson integral of the wide Gaussians $\exp(-\varepsilon\rho^2)$ at the point $(\alpha_0+0.2,0,0)$ is $0.6862$, $0.7769$ and $0.8432$ for $\varepsilon=0.3$, $0.1$ and $0.03$ (Section~\ref{sec:numerics}). The argument above is therefore needed (an argument suggested by Claude, an AI system; see the Acknowledgements).

\begin{remark}[relation to classical potential theory]\label{rem:charge-classical}
Theorem~\ref{thm:charge} is not a new fact about the grounded paraboloid. For $\mathbf r'\in\Omega_0$ let $\mu_{\mathbf r'}$ be the harmonic measure of $\Omega_0$ at $\mathbf r'$: a Borel measure of total mass $1$ on the boundary $\Sigma\cup\{\infty\}$ such that the Perron--Wiener--Brelot solution with continuous boundary function $f$ is $\int f\dd\mu_{\mathbf r'}$~\cite[Thm~6.4.1 and Def.~6.4.3]{AG2001}. For data tending to $0$ at infinity, $W_f$ is the classical solution with boundary function $f$, $f(\infty)=0$, so it equals the PWB solution~\cite[Remark~6.2.7]{AG2001}, and Theorem~\ref{thm:poisson}(c) gives $W_f(\mathbf r')=\int fK(\cdot;\mathbf r')\dd\xi$. So $K(\cdot;\mathbf r')\dd\xi$ is the part of $\mu_{\mathbf r'}$ on $\Sigma$, and $\int K\dd\xi=1-\mu_{\mathbf r'}(\{\infty\})$: the total induced charge is $-1$ for every $\mathbf r'$ exactly when $\{\infty\}$ is negligible for $\Omega_0$~\cite[Def.~6.5.1]{AG2001}. By~\cite[Thm~7.6.5(ii)]{AG2001} this holds exactly when the solid paraboloid is not thin at infinity, which is v10's Lemma~E.6 (Wiener's criterion~\cite[Thm~7.7.2]{AG2001}, carried to infinity by inversion~\cite[Thm~7.6.1 and Def.~7.6.4]{AG2001}). Theorem~\ref{thm:charge} derives the value from the explicit Poisson kernel of this paper, but the value $1$ itself comes from (E1), that is, from the same thickness at infinity. A wrong constant factor in $K$ would show up in Lemma~\ref{lem:C10}, where the mode integral must reproduce the boundary data, not here; so Theorem~\ref{thm:charge} is not an independent check of the kernel. Physically, every field line from the unit charge ends on the conductor; none go off to infinity, that is, to the distant grounded surroundings.
\end{remark}

\subsection{Regularity at the electrode}
\begin{proposition}\label{prop:C13}
Fix $\mathbf r'\in\Omega_0$. Then $\GD(\cdot,\mathbf r')$ is $C^\infty$ up to $\Sigma$: $H(\cdot,\mathbf r')$ and all its derivatives extend continuously from $\Omega_0$ to $\Sigma$. In particular the Cartesian normal derivative $\partial_n\GD$ exists at every point of $\Sigma$, equals $h_\alpha^{-1}\partial_\alpha^+\GD$, and the surface integral in Theorem~\ref{thm:poisson}(c) is an integral of a continuous function.
\end{proposition}
\begin{proof}
$1/|\mathbf r-\mathbf r'|$ is real-analytic near $\Sigma$, because $\mathbf r'\notin\Sigma$. $H$ is harmonic in $\Omega_0$ (Lemma~\ref{lem:C5}), continuous on $\overline\Omega_0$ (Lemma~\ref{lem:C3}) and equal to $1/|\mathbf r-\mathbf r'|$ on $\Sigma$ (Theorem~\ref{thm:GD}(b)). Near each of its points, $\Sigma$ is the graph of the quadratic polynomial $z=\mu_0-x^2/(4d\sh^2\alpha_0)-y^2/(4d\ch^2\alpha_0)$, so $\Sigma$ and the boundary values are real-analytic. Local boundary regularity for the Dirichlet problem (Schauder theory) then applies. Gilbarg and Trudinger's Lemma~6.18~\cite{GT} asks for boundary values that are $C^{2,\alpha}$ on the closure of the whole domain, and $1/|\mathbf r-\mathbf r'|$ is singular at $\mathbf r'$; so we apply it locally. Let $\mathbf p\in\Sigma$ and let $B$ be an open ball about $\mathbf p$ whose closure does not contain $\mathbf r'$, small enough that $\Omega_0\cap B$ is connected. On the domain $\Omega_0\cap B$, with boundary portion $T=\Sigma\cap B$ and boundary function $\varphi=1/|\mathbf r-\mathbf r'|$, which is real-analytic on the closure of $\Omega_0\cap B$, Lemma~6.18 says that $H$, which is continuous on the closure, harmonic in $\Omega_0\cap B$ and equal to $\varphi$ on $T$, lies in $C^{2,\alpha}((\Omega_0\cap B)\cup T)$. The remark after~\cite[Thm~6.19]{GT} extends this to $C^{k+2,\alpha}$ for every $k$. Since $\mathbf p$ is arbitrary, $H\in C^\infty(\Omega_0\cup\Sigma)$. (Here $\alpha$ is a H\"older exponent, not the coordinate.) Only $C^1$ regularity up to $\Sigma$ is needed here, and Lemma~6.18 alone gives it. (This argument was suggested by Claude, an AI system; see the Acknowledgements.) The one-sided $\alpha$-derivative of Lemma~\ref{lem:C8} is the derivative along the curve $\alpha\mapsto\Phi_d(\alpha,\xi)$, whose tangent has length $h_\alpha$ and points along the inward normal (Lemma~\ref{lem:C0}(c)).
\end{proof}

\begin{corollary}[the potential of the induced charge]\label{cor:single-layer}
Fix $\mathbf r'\in\Omega_0$, and let $\sigma=-(1/4\pi)\partial_n\GD(\cdot,\mathbf r')$ be the charge density induced on $\Sigma$. For every point $\mathbf r\in\R^3$ the integral below converges absolutely, and
\[
\int_\Sigma\frac{\sigma(\mathbf p)\dd S}{|\mathbf r-\mathbf p|}=
\begin{cases}
-H(\mathbf r,\mathbf r'), & \mathbf r\in\overline\Omega_0,\\
-1/|\mathbf r-\mathbf r'|, & \mathbf r \text{ in the solid paraboloid } \mu\le\mu_0 .
\end{cases}
\]
So $-H$ is the potential of the induced charge (its single-layer potential, in the language of potential theory), and inside the conductor the potentials of the point charge and of the induced charge cancel.
\end{corollary}
\begin{proof}
First let $\mathbf r\notin\Sigma$, and let $f(\xi)=1/|\mathbf r-\Phi_d(\alpha_0,\xi)|$. Since $\mathbf r\notin\Sigma$, $f$ is continuous and bounded by $1/\mathrm{dist}(\mathbf r,\Sigma)$, and it tends to $0$ as $|\xi|\to\infty$ (Lemma~\ref{lem:C0}(a)); so $f\in C_0$. Since $\sigma\dd S=-K\dd X\dd Y$ with $K\ge0$ and $\int K\dd\xi=1$, the integral converges absolutely and equals $-\int fK\dd\xi=-W_f(\mathbf r')$ by Theorem~\ref{thm:poisson}(c). It remains to identify $W_f$, the bounded solution with data $f$.
If $\mathbf r\in\Omega_0$, consider $V(\mathbf s)=H(\mathbf s,\mathbf r)$ for $\mathbf s\in\overline\Omega_0$, that is, $H$ with $\mathbf r$ as the source point. By Lemmas~\ref{lem:C3} and~\ref{lem:C5} and Theorem~\ref{thm:GD}(b), $V$ is bounded, harmonic in $\Omega_0$, continuous on $\overline\Omega_0$ and equal to $f$ on $\Sigma$, so $V=W_f$ by (E1). Hence $W_f(\mathbf r')=H(\mathbf r',\mathbf r)=H(\mathbf r,\mathbf r')$, by the symmetry in Lemma~\ref{lem:C3}.
If $\mathbf r$ is inside the solid paraboloid, $V(\mathbf s)=1/|\mathbf s-\mathbf r|$ is bounded, harmonic in $\Omega_0$ and continuous on $\overline\Omega_0$, since $\mathbf r\notin\overline\Omega_0$, and it equals $f$ on $\Sigma$; so again $V=W_f$ by (E1), and $W_f(\mathbf r')=1/|\mathbf r-\mathbf r'|$.
Finally let $\mathbf r_0\in\Sigma$. The two right-hand sides agree there, because $H(\mathbf r_0,\mathbf r')=1/|\mathbf r_0-\mathbf r'|$ (Theorem~\ref{thm:GD}(b)), and each is continuous on its closed region ($H$ by Lemma~\ref{lem:C3}). So it suffices to show that the left side $S(\mathbf r)$ is finite at $\mathbf r_0$ and continuous there. The density is $\sigma=-K/(2d^2\sqrt W)$ on $\Sigma$ (Lemma~\ref{lem:C0}(d) and the remark after it), with $W\ge4\sh^2\alpha_0\ch^2\alpha_0>0$; by Lemma~\ref{lem:C8} it is bounded and continuous, $|\sigma|\le s_0$ say, and $\int_\Sigma|\sigma|\dd S=1$. Split $\Sigma$ into $\Sigma_1=\Sigma\cap B(\mathbf r_0,2)$ and $\Sigma_2=\Sigma\setminus\Sigma_1$. For $|\mathbf r-\mathbf r_0|<1$ and $\mathbf p\in\Sigma_2$, $1/|\mathbf r-\mathbf p|\le1$, so the integral over $\Sigma_2$ is continuous at $\mathbf r_0$ by dominated convergence. On $\Sigma_1$, a bounded piece of the graph of a quadratic polynomial, the area of $\Sigma_1\cap B(\mathbf r,t)$ is at most $At^2$ for every $\mathbf r$ and $t>0$, with $A$ depending only on $\Sigma_1$; integrating over the shells $2^{-j-1}t<|\mathbf p-\mathbf r|\le2^{-j}t$ gives
\[
\int_{\Sigma_1\cap B(\mathbf r,t)}\frac{\dd S(\mathbf p)}{|\mathbf r-\mathbf p|}\le\sum_{j\ge0}\frac{A\,(2^{-j}t)^2}{2^{-j-1}t}=4At .
\]
So the integral over $\Sigma_1$ is finite for every $\mathbf r$. Now let $0<t<\tfrac13$ and $|\mathbf r-\mathbf r_0|<t$. The part of the integral over $\Sigma_1\cap B(\mathbf r_0,2t)$ lies within distance $3t$ of $\mathbf r$, so it is at most $12As_0t$; the rest, over $\Sigma_1\setminus B(\mathbf r_0,2t)$, is continuous in $\mathbf r$ by dominated convergence, because there $|\mathbf r-\mathbf p|>t$ and the integrand is bounded by $s_0/t$. Letting $t\to0$ shows that $S$ is continuous at $\mathbf r_0$. (This is the standard fact that the potential of a bounded surface charge on a smooth surface is continuous across the surface.)
\end{proof}
This argument, including the extension to points of $\Sigma$, was pointed out by Claude, an AI system, in its review of a draft of this paper (see the Acknowledgements).

\begin{remark}[same paraboloid]
The mode form of Theorem~\ref{thm:GD}(d) needs $\alpha\neq\alpha'$; the definition $\GD=1/R-H$ is valid for all $\mathbf r\neq\mathbf r'$, because $H$ converges absolutely everywhere in $\overline\Omega_0$.
\end{remark}

\section{Numerical and symbolic checks}\label{sec:numerics}
The proofs above do not depend on any computation. The checks in this section were made to catch errors in the formulas (signs, constants, missing classes of modes) and to show that the expansion can be evaluated in practice. All scripts and their output logs cited below are in the scripts archive (folder \texttt{anc/}) deposited with the Zenodo record of this paper, DOI \href{https://doi.org/10.5281/zenodo.25213201}{10.5281/zenodo.25213201}; the scripts for the figures are in \texttt{figs/}. They were run with Python~3.13, numpy~2.5, scipy~1.18, mpmath~1.3 and sympy~1.14; these are the versions we used, not minimum versions. Unless stated otherwise, $b=3$ and $c=1$, so $d=2$.

\subsection{Symbolic checks}
The following identities were checked exactly with sympy.
\begin{itemize}
\item The metric tensor of Section~\ref{sec:coords}, the factorisation of the Laplacian (S1), the intertwining identity (S2), and $\det D\tilde\Phi=2W$ (\texttt{proof\_reduction.py}, \texttt{proof\_reduction2.py}, \texttt{metric\_check.py}, \texttt{fold\_map\_check.py}, \texttt{check\_factorisation.py}).
\item The surface-element identities used for the grounded paraboloid: $h_\alpha^2=d^2W$, $\det D\Phi_d=2d^3W$, orthogonality of $\partial_\alpha\Phi_d$ to $\partial_X\Phi_d$ and $\partial_Y\Phi_d$, and hence $\dd S\,\partial_n=2d\,\partial_\alpha\dd X\dd Y$ on $\Sigma$ (\texttt{proofs/cor\_sym.py}).
\item The commutator of the two second-order operators in the form printed by Boyer, Kalnins and Miller (Remark~\ref{rem:bkm}) (\texttt{bkm\_sign\_check.py}).
\end{itemize}
In addition, the inverse of the fold (Lemma~\ref{lem:fold}) was tested at $20000$ random points: mapping back and forth reproduces the point to a relative error of at most $8.0\times10^{-16}$, and the function $F$ of the proof was decreasing at every sample (\texttt{proofs/lemS\_check.py}).

\subsection{High-precision checks of the theorem}\label{sec:num-mp}
The expansion~\eqref{eq:main} was evaluated with 30--40 significant digits (mpmath, \texttt{gf\_mp.py}, \texttt{gf\_mp\_run.py}) for eight pairs of points, two of them with $\alpha=0$: one on the plate, with Cartesian coordinates $(x,y,z)=(0,0,2.5)$, that is, whole-line coordinates $\zeta=(0,\pm0.5,0)$, and one on its focal edge, with Cartesian coordinates $(0,1,2.875)$, that is, $\zeta=(0,0,0.25)$. The relative difference from $1/|\mathbf r-\mathbf r'|$ lies between $3.2\times10^{-40}$ and $1.1\times10^{-27}$ (\texttt{mp30.log}). The largest difference occurs at the focal-edge point; in that run the integrand at the end of the $k$-range was of the same size, $1.8\times10^{-27}$, so the difference is explained by the truncation of the $k$-integral.

\subsection{Double-precision checks, including the focal edge}\label{sec:num-np}
A double-precision implementation of all four classes (\texttt{gf\_np.py}) was used for the cases of Table~\ref{tab:s8}, written in chart coordinates $\zeta=(\alpha,X,Y)$ with $d=2$ (\texttt{proofs/s8\_check.py}, log \texttt{proofs/s8\_i.log}).
\begin{table}[ht]
\centering
\begin{tabular}{llc}
\toprule
case & $\zeta$ and $\zeta'$ & relative error\\
\midrule
generic & $(0.4,0.7,-0.3)$, $(1.1,-0.2,0.5)$ & $6.6\times10^{-14}$\\
field point on the plate, $X>0$ & $(0,0.6,0.4)$, $(0.9,0.3,-0.8)$ & $2.0\times10^{-14}$\\
same plate point, $X<0$ & $(0,-0.6,0.4)$, $(0.9,0.3,-0.8)$ & $2.0\times10^{-14}$\\
field point on the focal edge & $(0,0,0.7)$, $(0.8,0.5,0.2)$ & $3.1\times10^{-14}$\\
field point on the focal edge & $(0,0,-1.3)$, $(0.5,-0.4,0.9)$ & $3.0\times10^{-13}$\\
\bottomrule
\end{tabular}
\caption{Double-precision checks of Theorem~\ref{thm:main}. The two plate rows are the two labels of one physical point; they give the same value, as the fold requires.}
\label{tab:s8}
\end{table}

\paragraph{Why one value of $b-c$ suffices for the main theorem.} Up to a shift along the $z$-axis and a change of scale, every system with $b>c$ is the system with $d=b-c=1$ (Section~\ref{sec:coords}): in the chart coordinates $(\alpha,X,Y)$ all distances are proportional to $d$, and so are $1/|\mathbf r-\mathbf r'|$ and the right-hand side of~\eqref{eq:main}, through its factor $1/(2\pi d)$. The checks of Table~\ref{tab:s8} at $b=3$, $c=1$ therefore test the theorem for every $b>c$; there is no second shape to test. As a check that the factor $1/(2\pi d)$ is implemented correctly, we repeated three cases of Table~\ref{tab:s8} (the generic row, the plate row with $X>0$, and the first focal-edge row) at $b=5$, $c=1$ with the same chart coordinates (\texttt{draft2\_checks/second\_geometry.py}, log \texttt{draft2\_checks/second\_geometry.log}). The relative errors are
\begin{center}
\begin{tabular}{lcc}
\toprule
case (chart coordinates as in Table~\ref{tab:s8}) & $b=3$, $c=1$ & $b=5$, $c=1$\\
\midrule
generic & $5.9\times10^{-14}$ & $5.9\times10^{-14}$\\
field point on the plate & $8.9\times10^{-15}$ & $8.9\times10^{-15}$\\
field point on the focal edge & $6.3\times10^{-15}$ & $6.3\times10^{-15}$\\
\bottomrule
\end{tabular}
\end{center}
equal, as the scaling requires. The $b=3$ column is a fresh run at the same points as the three rows of Table~\ref{tab:s8}, but it does not repeat their numbers, because the two computations use the same panel method for the $k$-integral with different settings (Table~\ref{tab:s8}: $14$ Gauss--Legendre nodes per panel, pieces of length $16$, stopping when a piece is below $10^{-16}$; here: $24$ nodes, pieces of length $8$, stopping below $10^{-18}$). The two runs give values of the expansion that differ by about $10^{-13}$ relative, at the level of double-precision rounding, and the relative errors differ accordingly. For the grounded paraboloid the shape does depend on a parameter, the electrode $\alpha_0$. Most of our checks of Section~\ref{sec:grounded} use the electrode $\sinh^2\alpha_0=3/2$; two further electrodes are reported at the end of this section.

\emph{A caution about quadrature.} Near $k=0$ the integrand behaves like $k\ln(1/k)$, which is continuous but not smooth, so a single quadrature rule on the whole $k$-range can be inaccurate. We split the $k$-range into panels (tanh--sinh on $[0,0.5]$, then Gauss--Legendre panels of width at most $0.5$); all double-precision results quoted here use panels.

\begin{figure}[ht]
\centering
\includegraphics[width=\textwidth]{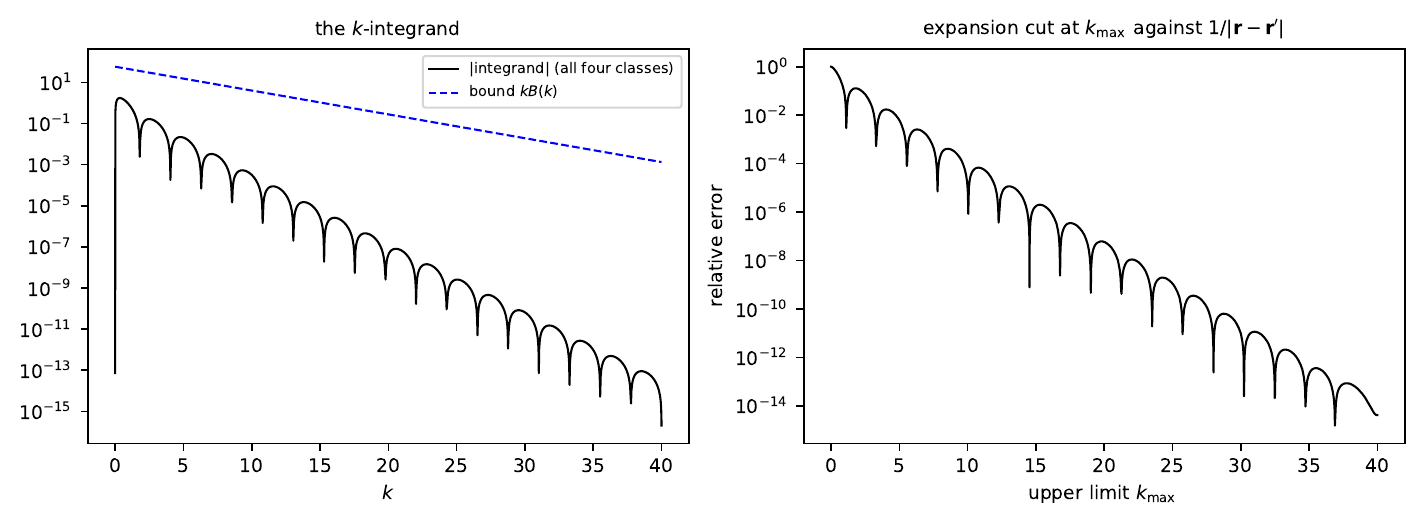}
\caption{How fast the expansion converges, for $b=3$, $c=1$ and the chart points $(0.6,0.5,-0.3)$ and $(1.2,-0.4,0.8)$. Left: the size of the integrand (the sum over modes at each $k$) and the bound of Theorem~\ref{thm:main}. The bound holds, with room to spare: the ratio is at most $0.033$. Right: the relative error of the integral cut off at $k_{\max}$. The error falls off exponentially and reaches $4\times10^{-15}$, the level of rounding error. Script \texttt{figs/fig5\_convergence.py}.}
\label{fig:convergence}
\end{figure}

Figure~\ref{fig:convergence} shows a fresh run for one pair of points: the integrand stays below the bound~\eqref{eq:mainbound-k}, and the truncated integral converges to $1/|\mathbf r-\mathbf r'|$ as the cut-off grows.

\subsection{The explicit form of the theorem}\label{sec:num-explicit}
The identifications in Proposition~\ref{prop:explicit} rest on DLMF formulas, and a wrong sign, index or class in any of them would change the expansion. We therefore checked them, and the explicit expansion~\eqref{eq:main-explicit} as a whole, with a separate script (\texttt{checks/explicit\_theorem\_check.py}, logs \texttt{checks/logA.txt} to \texttt{checks/logH.txt}). It evaluates every function from the DLMF definitions: the Fourier coefficients of $\mathrm{ce}_n$, $\mathrm{se}_n$ from the recurrences of DLMF \S\dlmf{28.4}{28.4}, normalised by (\dlmf{28.2.E30}{28.2.30}), and the radial functions $\mathrm{Mc}^{(1)}_n$, $\mathrm{Ms}^{(1)}_n$, $\mathrm{Ie}_n$, $\mathrm{Io}_n$, $\mathrm{Ke}_n$, $\mathrm{Ko}_n$ from the Bessel-product series (\dlmf{28.24.E2}{28.24.2})--(\dlmf{28.24.E13}{28.24.13}).
\begin{itemize}
\item \emph{Sign rule.} For the first ten functions of each class, following the normalised functions continuously from $q=0$ to $q=40$ in small steps keeps $\mathrm{ce}_n(0,q)$ and $\mathrm{se}_n'(0,q)$ positive throughout, as Section~\ref{sec:separation} states. At large $q$ these numbers are very small: with 30 significant digits, $\mathrm{ce}_0(0,100)\approx1.2\times10^{-8}$, $\mathrm{ce}_0(0,400)\approx2.8\times10^{-17}$ and $\mathrm{se}_1'(0,400)\approx1.1\times10^{-15}$, so in double precision the sign test is unreliable there (log G).
\item \emph{Transverse factors.} With 30 significant digits, the integral~\eqref{eq:Psi}, computed by the trapezoid rule, agrees with $2\sqrt\pi\,\ii^N\mathrm{ce}_N(\eta,h^2)\mathrm{Mc}^{(1)}_N(\gamma,h)$ (or $2\sqrt\pi\,\ii^N\mathrm{se}_N(\eta,h^2)\mathrm{Ms}^{(1)}_N(\gamma,h)$) to within the working precision, for $q=h^2$ from $0.05$ to $49$, the first four functions of each class and random points $(\gamma,\eta)$.
\item \emph{Radial Green's functions.} With 30 significant digits, $\mathrm{Ie}_N,\mathrm{Ke}_N$ and $\mathrm{Io}_N,\mathrm{Ko}_N$ solve the radial equation of the matching class, $\mathrm{Ie}_N$ is even and $\mathrm{Io}_N$ odd, $\mathcal W\{\mathrm{Ie}_N,\mathrm{Ke}_N\}=\mathcal W\{\mathrm{Io}_N,\mathrm{Ko}_N\}=-1$, and $\mathrm{Ie}_N(s,h)\mathrm{Ke}_N(t,h)$ (or $\mathrm{Io}_N(s,h)\mathrm{Ko}_N(t,h)$) agrees with $g_n(s,t)=u_n(s)u_n(t)\int_t^\infty u_n^{-2}$, where $u_n$ is obtained by integrating the radial equation directly. All of this holds to high precision, far beyond double precision, for all four classes, the first three functions of each class and $q=h^2$ from $0.05$ to $25$. The ratio of $\mathrm{Ke}_N(\alpha,h)$ or $\mathrm{Ko}_N(\alpha,h)$ to $K_N(2h\sh\alpha)$ approaches $1$ as $\alpha$ grows.
\item \emph{Large-argument behaviour} (Table~\ref{tab:families}). With 30 significant digits, for $q=h^2=1$ and $9$, the first two functions of each class and $\alpha,\gamma=2,4,6$: the difference $\mathrm{Mc}^{(1)}_N(\gamma,h)-J_N(2h\ch\gamma)$ (or the same with $\mathrm{Ms}^{(1)}_N$), multiplied by $(\ch\gamma)^{3/2}$, stays bounded, while $J_N(2h\ch\gamma)$ itself is of size $(\ch\gamma)^{-1/2}$; and the ratios of $\mathrm{Ie}_N$ or $\mathrm{Io}_N$ to $I_N(2h\ch\alpha)$, and of $\mathrm{Ke}_N$ or $\mathrm{Ko}_N$ to $K_N(2h\ch\alpha)$, approach $1$ (log G).
\item \emph{The form in Arscott's $\beta$} (Remark~\ref{rem:beta}). In double precision, the identities (\dlmf{28.2.E34}{28.2.34})--(\dlmf{28.2.E37}{28.2.37}) used there, and the equalities (\dlmf{28.2.E26}{28.2.26})--(\dlmf{28.2.E28}{28.2.28}) of the characteristic values, hold to rounding error for $q=0.3$, $2$, $9$, $30$, the first eight functions of each class and random $\beta$ (log H).
\item \emph{The whole expansion.} In double precision, the right side of~\eqref{eq:main-explicit}, summed over all four classes and integrated over $h$, agrees with $1/|\mathbf r-\mathbf r'|$ to high precision for five pairs of points with generic angles, one point of one pair on the plate. (The pairs were chosen with $\sh\alpha_>>\ch\alpha_<$; for closer pairs the Bessel-product series for $\mathrm{Ke}_N$ lose accuracy in double precision through cancellation, which is why the term-by-term checks above were made with 30 digits.) At individual values of $h$ its integrand also agrees, to high precision, with that of the double-precision code of Section~\ref{sec:num-np} (\texttt{gf\_np.py}), which is written in terms of $\Psi_n$ and $g_n$.
\end{itemize}

\subsection{Bounds and normalisation constants}
The bounds used in the proofs hold in every case tested, but they are not sharp. We give the ratio of the bound to the quantity it bounds for each of them separately.
\begin{itemize}
\item \emph{The bound of Theorem~\ref{thm:main}} (Proposition~\ref{prop:abs}). For three pairs of points, the largest ratio, over $k$, of the sum of the absolute values of the terms at fixed $k$ to the bound $B(k)$ is $0.036$, $0.010$ and $0.012$; so the bound is loose by factors of $28$ to $100$ pointwise in $k$. After integration in $k$, $\int kB\dd k$ is $202$, $4147$ and $1324$ against $2.435$, $4.381$ and $2.802$, so the integrated bound is loose by factors of $80$ to $950$. For the pair of Figure~\ref{fig:convergence} the pointwise ratio is at most $0.033$.
\item \emph{The decay bound for the mode coefficients} (Lemma~\ref{lem:decay}). At four values of $\alpha$ the ratio of the integral $\int|\Delta_\xi U|\dd\xi$ to its bound is $0.013$--$0.014$, so the bound is loose by about $70$.
\item \emph{The cut-off remainder} $\varepsilon(R)$ (Lemma~\ref{lem:Un}). It is never violated, but it is loose by factors from $10^3$ to $10^{15}$: it is a worst case over all modes and all $\alpha$, and the observed decay in $R$ is faster than the proved $R^{-1}$.
\item \emph{The bounds for $H$ in the grounded problem} (Lemma~\ref{lem:C3}). For four field points, the ratio of the sum of the absolute values of the terms to the bound $B_H(k)$, maximised over $k$, is between $0.055$ and $0.076$; comparing the integrated quantities, $\int k\sum|\text{terms}|\dd k$ with the bound, gives ratios between $0.031$ and $0.056$. So these bounds are loose by factors of $13$ to $32$ (\texttt{proofs/corlogs/N1\_*.log}).
\item \emph{The bound for the Poisson kernel} (Lemma~\ref{lem:C8}). The per-mode bound is nearly attained at the smallest gap tested: the largest per-mode ratio is $0.97$ at $\alpha'-\alpha_0=0.10$, $0.85$ at $0.50$ and $0.56$ at $1.50$. The sum over modes is farther below its bound: the largest ratio is $0.034$, $0.148$ and $0.274$ at these three gaps, so the bound on the sum is loose by factors of $29$, $6.7$ and $3.6$ (\texttt{proofs/cor\_N2.log}).
\end{itemize}

The product formula of Proposition~\ref{prop:product} was compared with direct quadrature of $\Psi_n$ in 100 cases covering all four classes (five values of $p$, four classes, five modes each, twelve points $(\gamma,\eta)$ per case). The difference $|\text{product}-\Psi_n|$ was divided by the fixed scale $2\sqrt\pi$, an upper bound for $|\Psi_n|$; measured in this way, the largest difference is $4.0\times10^{-12}$ (\texttt{proofs/s10\_check.py}). As a control, we flipped the sign of the constant $C_n$ and recomputed the difference on the same 100 cases, but divided by $|\Psi_n|$ itself, skipping the points where $|\Psi_n|<10^{-12}$ (\texttt{proofs/s10\_control.py}). In all 100 cases the flipped difference lies between $1.99999$ and $2.00002$ (\texttt{proofs/s10\_control.log}). This spread is much wider than $4.0\times10^{-12}$ because the two numbers are normalised differently: at points where $|\Psi_n|$ is small, the unflipped difference divided by $|\Psi_n|$ reaches about $7\times10^{-5}$, although the difference divided by $2\sqrt\pi$ stays below $4.0\times10^{-12}$. An earlier control (\texttt{proofs/s10\_control-orig.log}), for which no script was kept, covered the three classes $\mathrm{ce}_{2m+1}$, $\mathrm{se}_{2m+1}$ and $\mathrm{se}_{2m+2}$ and gave $2.000$. A sign flip is a weak control, since whenever the product agrees with $\Psi_n$ the flipped value must differ from $\Psi_n$ by about $2|\Psi_n|$. We therefore added a graded control on the same grid (\texttt{proofs/s10\_graded\_control.py}). Multiplying $C_n$ by $1+10^{-6}$ raises the largest difference, divided by $2\sqrt\pi$, from $4.0\times10^{-12}$ to between $4\times10^{-7}$ and $7\times10^{-7}$, depending on the class, as expected for a relative change of $10^{-6}$. Replacing $C_n$ by the constant of the next mode of the same class gives differences larger than $1$ in every class. So the test is sensitive to small errors in the constant, in every class.

\subsection{The grounded paraboloid}
These checks use the electrode $\sinh^2\alpha_0=3/2$ of v10's worked example~\cite[Sec.~05c]{Musa2026}, with all four classes of modes (\texttt{proofs/cor\_check.py}, logs \texttt{proofs/corlogs/}).
\begin{itemize}
\item $\GD$ vanishes on $\Sigma$ to within $4\times10^{-15}$. The function $H$ is harmonic: a finite-difference Laplacian gives $7.3\times10^{-11}$.
\item The derivative of $\GD$ in $\alpha$ at $\Sigma$ matches, for the even class, v10's radial factor \[R_{2m}=\mathrm{Fek}_{2m}(\alpha',-p)/\mathrm{Fek}_{2m}(\alpha_0,-p).\]
\item The Poisson integral of v10's Gaussian data reproduces v10's Table~3 at all six points to within $4.1\times10^{-11}$, which is below the table's 10-digit rounding.
\item $H$ is bounded and decays; $\GD>0$ at all seven test points.
\item For off-centre Gaussian data $f=\exp(-(X-0.6)^2-(Y+0.4)^2)$, which has no symmetry, the solution of Lemma~\ref{lem:C10} takes the boundary values $f$ to within $1.5\times10^{-14}$. It approaches them linearly in $\alpha'-\alpha_0$, and a finite-difference Laplacian is $5.5\times10^{-7}$ at step $0.05$ and $1.4\times10^{-7}$ at step $0.025$, which is the expected $O(h^2)$ discretisation error.
\item For wide Gaussians $\exp(-\varepsilon\rho^2)$ the Poisson integral lies strictly between $0$ and $1$ and increases as $\varepsilon$ decreases, as Theorems~\ref{thm:poisson} and~\ref{thm:charge} require. The approach to $1$ is slow (Section~\ref{sec:grounded}).
\end{itemize}
Figure~\ref{fig:kernel} in Section~\ref{sec:grounded} was computed with the same code.

We repeated these checks, apart from those tied to v10's worked example, at two further electrodes: $\sinh^2\alpha_0=0.1$, a sharper paraboloid closer to the plate, and $\sinh^2\alpha_0=20$, a flatter one. The scripts are parameterised copies of \texttt{proofs/cor\_check.py}; they and their logs are in \texttt{anc/electrode\_checks/}. The test points are given by the same offsets $\alpha-\alpha_0$ and the same $(X,Y)$ as at $\sinh^2\alpha_0=3/2$.
\begin{itemize}
\item $\GD$ vanishes on $\Sigma$ at the three points of the earlier check, to high precision, at both electrodes.
\item At both electrodes the bounds for $H$ and for the Poisson kernel hold in every case tested, with ratios of the same size as at $\sinh^2\alpha_0=3/2$.
\item At $\sinh^2\alpha_0=20$, $\GD>0$ at all seven test points of the earlier check, and $H$ decays at the far points. At $\sinh^2\alpha_0=0.1$ the same holds at the five test points that finished; the two points with $\rho=6$ did not finish in the time allowed.
\item The Poisson integral of the off-centre Gaussian data takes its boundary values on $\Sigma$ to high precision at both electrodes, and approaches them linearly in $\alpha-\alpha_0$. The finite-difference Laplacian falls by a factor of about $4$ when the step is halved, as expected for the discretisation error.
\item For the wide Gaussians $\exp(-\varepsilon\rho^2)$, with $\varepsilon$ down to $10^{-5}$, the Poisson integral at three source points lies strictly between $0$ and $1$ and increases as $\varepsilon$ decreases, at both electrodes. The approach to $1$ is slower for the flatter electrode.
\item $\GD(\mathbf r,\mathbf r')=\GD(\mathbf r',\mathbf r)$ held at every pair tested: all three pairs at $\sinh^2\alpha_0=20$ and two of the three at $\sinh^2\alpha_0=0.1$; the third did not finish. The formula for $H$ is symmetric in its two arguments by construction, so this checks the implementation.
\item At $\sinh^2\alpha_0=20$, the finite-difference derivative of $\GD$ in $\alpha$ at $\Sigma$ agrees with the mode form of the kernel, with a difference that falls by a factor of about $4$ when the step is halved. At $\sinh^2\alpha_0=0.1$ this check did not finish.
\end{itemize}
The check against v10's Table~3 and the finite-difference test that $H$ is harmonic were made only at $\sinh^2\alpha_0=3/2$. The sharper electrode is much slower to compute, because the $k$-integral needs a longer range there.

\subsection{\texorpdfstring{The limit $b-c\to0$}{The limit b-c to 0}}
\begin{remark}[a numerical check only]\label{rem:dlimit}
When $b=c$ the coordinates become the classical paraboloidal coordinates of revolution, and Morse and Feshbach give the expansion of $1/|\mathbf r-\mathbf r'|$ in that case~\cite[Part~II, p.~1298, eq.~(10.3.68)]{MF2}. We have \emph{not} proved that~\eqref{eq:main} tends to that formula as $d\to0$. We only checked it numerically (\texttt{bc\_limit3.py}). Put $d=\varepsilon$, keep the physical points fixed, and rescale $k=\sqrt\varepsilon\,\kappa$. Then the integrand at fixed $\kappa$ should tend to the integrand of Morse and Feshbach's formula, with their two families of paraboloids interchanged (a reflection $z\mapsto-z$). For one pair of points, at the six values of $\kappa$ tried, the integrands differ from that limit by at most $9.0\times10^{-4}$, $8.9\times10^{-5}$ and $8.9\times10^{-6}$ for $\varepsilon=0.1$, $0.01$ and $0.001$, which is linear in $\varepsilon$. The full expansion still agrees with $1/|\mathbf r-\mathbf r'|$ to $6\times10^{-14}$, $9\times10^{-14}$ and $8\times10^{-14}$.
\end{remark}

\section{Open questions}\label{sec:open}
\paragraph{Points on the same paraboloid ($\alpha=\alpha'$).} Theorem~\ref{thm:main} excludes the case where the two points lie on the same surface $\mu=\mu'$. There, the factor $\e^{-m_n(t-s)}$ that makes the sum over modes converge is missing, and the $k$-integral converges at best conditionally, through oscillation. Two natural routes are an Abel factor $\e^{-\varepsilon k}$ with $\varepsilon\to0$, or the limit $\alpha\to\alpha'$ in the theorem, using the continuity of $1/|\mathbf r-\mathbf r'|$ together with the behaviour of $g_n(\alpha,\alpha)$ for small and large $k$. For the even class with $n=0$, the small- and large-$k$ behaviour is in v10's Lemmas~D.1--D.2~\cite{Musa2026}; for large $k$ and all modes one would need uniform Liouville--Green (WKB) estimates. We have not done this.

\paragraph{The limit $b-c\to0$.} Remark~\ref{rem:dlimit} describes a numerical check only. A proof would need the bounds of Section~\ref{sec:bounds} to hold uniformly in $d$ after the rescaling $k=\sqrt d\,\kappa$; dominated convergence would then give Morse and Feshbach's formula~\cite[eq.~(10.3.68)]{MF2}.

\paragraph{The electric field.} The field $-\nabla(1/|\mathbf r-\mathbf r'|)$ could be obtained by differentiating~\eqref{eq:main} term by term. This needs bounds on derivatives of the terms, which we have not written down.

\paragraph{The Helmholtz equation.} For $(\nabla^2+k_0^2)u=0$ with $k_0\neq0$ the transverse equation no longer separates into Mathieu equations; Whittaker--Hill functions appear instead. The separation of the Helmholtz equation in paraboloidal coordinates, and formal solutions of boundary-value problems for paraboloidal surfaces in terms of Whittaker--Hill functions, are treated by Arscott~\cite{Arscott1967}; the theory of these functions is the subject of Urwin's thesis~\cite{Urwin1968}. We have not looked at how an expansion of the Green's function would be built from them.

\paragraph{The grounded paraboloid.} Corollary~\ref{cor:single-layer} identifies $-H$ with the potential of the induced charge. We have not looked at other boundary conditions (for example a Neumann condition on $\Sigma$) or at the Dirichlet problem for the region inside the electrode.

\paragraph{Dependence on cited facts.} The results of Section~\ref{sec:grounded} use two facts about the Dirichlet problem outside the paraboloid: uniqueness of bounded solutions (E1) and existence (E-ex). Existence is the Perron--Wiener--Brelot solution (Armitage and Gardiner~\cite[Defs~6.2.2, 6.2.3 and 6.2.6, Thm~6.3.8]{AG2001}), which takes the data continuously on $\Sigma$ and tends to $0$ at infinity because all boundary points, including $\infty$, are regular~\cite[Thms~6.6.12 and 6.7.1]{AG2001}. Uniqueness rests on the fact that the solid paraboloid is not thin at infinity, which v10 proves by Wiener's criterion (Lemma~E.6; see~\cite[Thms~7.6.1 and 7.7.2]{AG2001}): by~\cite[Thm~7.6.5(ii) and Thm~6.5.2]{AG2001} it gives the superharmonic function used in the proof. v10 also gives a self-contained proof of (E1) for this region (Lemma~E.1). Proposition~\ref{prop:C13} uses local boundary regularity (Schauder theory), Gilbarg and Trudinger~\cite[Lemma~6.18]{GT}; only $C^1$ regularity up to $\Sigma$ is needed. Theorem~\ref{thm:charge} uses Harnack's principle~\cite[Thm~3.8, p.~49]{ABR}. Theorem~\ref{thm:poisson}(a) uses more than the statement of (E1): it uses the superharmonic function $s\ge0$, with $s\to+\infty$ at infinity, given by~\cite[Thm~6.5.2]{AG2001} and used in v10's proof of Lemma~E.1. The main theorem (Theorem~\ref{thm:main}) does not use these facts.

\paragraph{A route to (E1) from the explicit kernel.} In a review of a draft of this paper, Claude, an AI system, proposed a way to obtain (E1) from the Poisson kernel without Wiener's criterion. For Gaussian data $f_\varepsilon(\xi)=\e^{-\varepsilon|\xi|^2}$ the transform $\hat f_k$ does not depend on $\theta$, so only the class $\mathrm{ce}_{2m}$ contributes to Lemma~\ref{lem:C9}. After the substitution $k=2\sqrt\varepsilon\,\kappa$, the limit $\varepsilon\to0$ sends $k$ to $0$ at fixed $\kappa$, where only the lowest mode survives, and one expects $\mathcal P[f_\varepsilon](\mathbf r')\to\lim_{k\to0}R_0(\alpha';k)$. This limit is $1$: for small $k$ the radial equation is close to the modified Bessel equation, and $R_0(\alpha';k)$ is close to $(\ln(4/k)-\gamma_{\mathrm E}-\alpha')/(\ln(4/k)-\gamma_{\mathrm E}-\alpha_0)$, with $\gamma_{\mathrm E}$ Euler's constant, which tends to $1$ slowly as $k\to0$. A numerical solution of the radial equation for $k$ down to $10^{-6}$ agrees closely with this approximation (\texttt{checks/r0\_small\_k.py}). A bounded harmonic $h$ that vanishes on $\Sigma$, with $|h|\le M$, would then satisfy $|h|\le M(1-\mathcal P[f_\varepsilon])$ by the maximum principle, and letting $\varepsilon\to0$ would give $h\equiv0$. The comparison also needs $\mathcal P[f_\varepsilon]\to0$ at infinity, proved from the mode integral without (E1), and Theorem~\ref{thm:poisson}(a) would need the same treatment. In a later review Claude sketched how both gaps can be closed: the first from the bound in the proof of Lemma~\ref{lem:C10}, which is integrable in $k$ and controls the tail of the sum over modes uniformly, together with the decay of each term at infinity; the second by comparing $h-\varepsilon$ with $M(1-\mathcal P[f_\delta])$ in the same way, so that the superharmonic function $s$ is not needed. The route does not use $K\ge0$, so it could be placed before Theorem~\ref{thm:GD}(c) without circularity. If it holds, Section~\ref{sec:grounded} would no longer need thinness at infinity, Wiener's criterion or v10's Lemma~E.6. This is a proposal: we have not yet checked these arguments in detail, and Section~\ref{sec:grounded} as written does not use them.

\paragraph{The geometries tested.} Since every system with $b>c$ is, up to a shift and a change of scale, the system with $b-c=1$, the checks of the main theorem at $b=3$, $c=1$ cover all $b>c$ (Section~\ref{sec:numerics}). The grounded paraboloid has one genuine shape parameter, the electrode $\alpha_0$. Most of its numerical checks, and Figures~3 and~4, use the electrode $\sinh^2\alpha_0=3/2$. We also repeated the grounded-paraboloid checks, apart from those tied to v10's worked example, at a sharper electrode, $\sinh^2\alpha_0=0.1$, and a flatter one, $\sinh^2\alpha_0=20$, with the results reported in Section~\ref{sec:numerics}; at the sharper electrode a few of the longer runs did not finish. The theorems of Section~\ref{sec:grounded} are stated, and proved, for every $\alpha_0>0$.

\paragraph{Comparison with the literature.} Of Miller~\cite{Miller1977} we compared our results with the front matter, the contents and Chapter~3 (pp.~160--222, with p.~223); results overlapping with ours could be in the other chapters. A detailed comparison with Levinson, Bogert and Redheffer~\cite{LBR1949} is left for later work.

\section*{Acknowledgements}
Parts of this work were drafted and checked with the help of an AI assistant, Grok, which helped draft the text and the numerical check scripts, ran the checks, and checked formulas against the DLMF. The working notes behind this paper were refereed in several rounds by Claude, an AI model made by Anthropic, at the author's request. Claude independently reproduced several of our numerical checks, found errors that we have corrected, and suggested the arguments now used in Theorem~\ref{thm:charge} (the total induced charge) and Proposition~\ref{prop:C13} (regularity at the electrode). Claude also reviewed an earlier draft of the present version, and this version makes changes in response to that review: the notation, the table of the functions in Theorem~\ref{thm:main}, the form in Arscott's angle $\beta$, and the presentation of Section~\ref{sec:grounded}. A review by Claude of a later draft supplied the argument of Corollary~\ref{cor:single-layer}, including its extension to points of $\Sigma$, the precise matching with the operators of Boyer, Kalnins and Miller in Remark~\ref{rem:bkm}, and the route to (E1) described in Section~\ref{sec:open}, and pointed out several corrections, among them that Theorem~\ref{thm:charge} is not an independent check of the kernel, the precise use of Gilbarg and Trudinger's Lemma~6.18, and a misstated ratio in Section~\ref{sec:proofs}. These reviews are not an independent check of Theorem~\ref{thm:charge}, Proposition~\ref{prop:C13} and Corollary~\ref{cor:single-layer}, whose arguments Claude itself suggested. We thank Howard S. Cohl for suggesting that we say where the symbols in the expansion are defined, that we link the DLMF references directly to the DLMF, that we state the main result at the start of the paper, and that we write the expansion entirely in uniquely defined standard functions instead of auxiliary ones; the explicit form of Theorem~\ref{thm:main} and Proposition~\ref{prop:explicit} follow his suggestion. All remaining errors are the author's.

\appendix
\section{Textbook facts and DLMF equations used}\label{app:facts}
The proofs of Section~\ref{sec:proofs} use the following standard facts without proof. References are to the copies listed in the bibliography at the end; every theorem number and page below was checked against that copy (author-posted editions, see the bibliography for which printing). Our Fourier transform has no prefactor, $\hat g(\kappa)=\int_{\R^2}g(\xi)\e^{-\ii\kappa\cdot\xi}\dd\xi$; in two dimensions it is $2\pi$ times the transform of~\cite{TeQM}, which carries $(2\pi)^{-n/2}$.
\begin{fact}[transform of an $L^1$ function]\label{F:planch} If $g\in L^1(\R^2)$, then $\hat g$ is continuous, $|\hat g(\kappa)|\le\int|g|\dd\xi$ for all $\kappa$, and $\hat g(\kappa)\to0$ as $|\kappa|\to\infty$ (Riemann--Lebesgue). \cite[Lemma~7.6, p.~165]{TeQM} (\S7.1, ``The Fourier transform'').\end{fact}
\begin{fact}[Plancherel]\label{F:inv} The map $g\mapsto\hat g$ on $L^1\cap L^2(\R^2)$ extends uniquely to a bijection of $L^2(\R^2)$ onto itself with $\int\hat g\,\overline{\hat h}\dd\kappa=(2\pi)^2\int g\,\bar h\dd\xi$. If $g\in L^2$ and $\hat g\in L^1\cap L^2$, then $g(\xi)=(2\pi)^{-2}\int\hat g(\kappa)\e^{\ii\kappa\cdot\xi}\dd\kappa$ for almost every $\xi$. \cite[Theorem~7.5, p.~164 (\S7.1, Plancherel theorem), and the remark before it: for $f\in L^1\cap L^2$ the extension is still given by the integral (7.3); applied to $\mathcal F$ and to $\mathcal F^{-1}$]{TeQM}.\end{fact}
\begin{fact}[Schwartz space]\label{F:deriv} The Fourier transform maps the Schwartz space $\mathcal S(\R^2)$ (smooth functions which, with all their derivatives, decay faster than any power) one-to-one onto itself, with inverse $g\mapsto(2\pi)^{-2}\int\hat g\,\e^{\ii\kappa\cdot\xi}\dd\kappa$, and $\widehat{\Delta g}=-|\kappa|^2\hat g$ for $g\in\mathcal S$. \cite[Lemma~7.1, p.~161; Theorem~7.4, p.~163]{TeQM} (\S7.1).\end{fact}
\begin{fact}[du Bois-Reymond]\label{F:ae} If $h$ is locally integrable on $\R^n$ and $\int h\phi=0$ for every smooth $\phi$ of bounded support, then $h=0$ almost everywhere. \cite[Lemma~0.37, p.~31]{TeQM} (\S0.6, ``Lebesgue $L^p$ spaces'').\end{fact}
\begin{fact}[inverse function theorem]\label{F:ift} If $f$ is continuously differentiable on an open set of $\R^n$ and $Df(p)$ is invertible, then $f$ maps an open neighbourhood $V$ of $p$ one-to-one onto an open set $W$, and the inverse is continuously differentiable. \cite[Theorem~8.5.1, p.~51]{Lebl}. (Continuous differentiability of $\Phi^{-1}$ is all that the change of variables in Lemma~\ref{lem:source} needs.)\end{fact}
\begin{fact}[Fourier basis]\label{F:trig} The functions $\e^{\ii n\theta}/\sqrt{2\pi}$, $n\in\mathbb Z$, form an orthonormal basis of $L^2(0,2\pi)$; in particular trigonometric polynomials are dense. \cite[Example after (1.23), p.~41]{TeQM} (\S1.2, ``Orthonormal bases'': the exponentials form an orthonormal basis of $L^2(0,2\pi)$). (Used only in the Remark after Lemma~\ref{lem:spectral}.)\end{fact}
\begin{fact}[density]\label{F:dense} Continuous functions with compact support are dense in $L^2$ of an interval. \cite[Theorem~0.34, p.~29]{TeQM} (\S0.6).\end{fact}
\begin{fact}[regular Sturm--Liouville problems]\label{F:SL} Let $q$ be continuous and real on $[a,b]$ and impose at each end one of the conditions $w=0$ or $w'=0$ (cases of the separated conditions (5.55) of~\cite{TeODE}). Then $-w''+qw=Ew$ with these conditions has countably many eigenvalues, all real and simple, accumulating only at $+\infty$; the eigenfunctions can be chosen real, and, normalised, they form an orthonormal basis of the continuous functions on $[a,b]$ with the $L^2$ inner product. \cite[Theorem~5.11, p.~160, in \S5.4 ``Regular Sturm--Liouville problems''; it rests on Lemma~5.10, p.~159 (the resolvent is a compact symmetric operator) and on the spectral theorem for compact symmetric operators, Theorem~5.6, p.~151, \S5.2]{TeODE}. If the numbering differs in another edition, look for these names and sections.\end{fact}

\paragraph{DLMF equations used} (all verified by fetching \url{https://dlmf.nist.gov}, 14 Dec 2026): (\dlmf{28.2.E23}{28.2.23}) $a_n(0)=n^2$; (\dlmf{28.2.E24}{28.2.24}) $b_n(0)=n^2$; (\dlmf{28.2.E25}{28.2.25}) for $q>0$, $a_0<b_1<a_1<b_2<a_2<\cdots$; \dlmf{28.2.T2}{Table 28.2.2} (periodicity and parity of the four classes); (\dlmf{28.2.E29}{28.2.29})--(\dlmf{28.2.E31}{28.2.31}) (values at $q=0$, normalisation, orthogonality); \dlmf{28.7}{\S28.7} (``All real values of $q$ are normal values''; $a_n,b_n$ analytic in $q$ away from the exceptional values); (\dlmf{28.11.E1}{28.11.1})--(\dlmf{28.11.E2}{28.11.2}) (expansion of periodic functions analytic in a strip). For the explicit form of the theorem (Proposition~\ref{prop:explicit}): (\dlmf{28.2.E26}{28.2.26})--(\dlmf{28.2.E28}{28.2.28}) (characteristic values at $-q$); the sentence after (\dlmf{28.2.E30}{28.2.30}) (sign fixed by continuity from $q=0$); (\dlmf{28.20.E1}{28.20.1}) (modified Mathieu equation); (\dlmf{28.20.E9}{28.20.9}), (\dlmf{28.20.E11}{28.20.11}) (behaviour of $\mathrm M^{(3)}_\nu$, $\mathrm M^{(1)}_\nu$ for large $\Re z$); (\dlmf{28.20.E15}{28.20.15})--(\dlmf{28.20.E20}{28.20.20}) (radial Mathieu functions and $\mathrm{Ie}_n,\mathrm{Io}_n,\mathrm{Ke}_n,\mathrm{Ko}_n$); (\dlmf{28.20.E21}{28.20.21}) (Wronskians); (\dlmf{28.20.E23}{28.20.23})--(\dlmf{28.20.E24}{28.20.24}) (shift of variable); (\dlmf{28.22.E1}{28.22.1})--(\dlmf{28.22.E2}{28.22.2}) ($\mathrm{Mc}^{(1)}_n$, $\mathrm{Ms}^{(1)}_n$ through $\mathrm{Ce}_n$, $\mathrm{Se}_n$); (\dlmf{28.24.E2}{28.24.2})--(\dlmf{28.24.E13}{28.24.13}) (series of products of Bessel functions); (\dlmf{28.28.E1}{28.28.1})--(\dlmf{28.28.E3}{28.28.3}) (plane-wave integrals); (\dlmf{10.27.E8}{10.27.8}) ($K_\nu$ through $H^{(1)}_\nu$).

\end{document}